\pdfoutput=1
\PassOptionsToPackage{unicode}{hyperref}
\PassOptionsToPackage{hyphens}{url}
\PassOptionsToPackage{dvipsnames,svgnames,x11names}{xcolor}
\documentclass[
  12pt]{article}

\usepackage{amsmath,amssymb}
\usepackage{iftex}
\ifPDFTeX
  \usepackage[T1]{fontenc}
  \usepackage[utf8]{inputenc}
  \usepackage{textcomp} %
\else %
  \usepackage{unicode-math}
  \defaultfontfeatures{Scale=MatchLowercase}
  \defaultfontfeatures[\rmfamily]{Ligatures=TeX,Scale=1}
\fi
\usepackage{lmodern}
\ifPDFTeX\else  
\fi
\IfFileExists{upquote.sty}{\usepackage{upquote}}{}
\IfFileExists{microtype.sty}{%
  \usepackage[]{microtype}
  \UseMicrotypeSet[protrusion]{basicmath} %
}{}
\makeatletter
\@ifundefined{KOMAClassName}{%
  \IfFileExists{parskip.sty}{%
    \usepackage{parskip}
  }{%
    \setlength{\parindent}{0pt}
    \setlength{\parskip}{6pt plus 2pt minus 1pt}}
}{%
  \KOMAoptions{parskip=half}}
\makeatother
\usepackage{xcolor}
\makeatletter
\ifx\paragraph\undefined\else
  \let\oldparagraph\paragraph
  \renewcommand{\paragraph}{
    \@ifstar
      \xxxParagraphStar
      \xxxParagraphNoStar
  }
  \newcommand{\xxxParagraphStar}[1]{\oldparagraph*{#1}\mbox{}}
  \newcommand{\xxxParagraphNoStar}[1]{\oldparagraph{#1}\mbox{}}
\fi
\ifx\subparagraph\undefined\else
  \let\oldsubparagraph\subparagraph
  \renewcommand{\subparagraph}{
    \@ifstar
      \xxxSubParagraphStar
      \xxxSubParagraphNoStar
  }
  \newcommand{\xxxSubParagraphStar}[1]{\oldsubparagraph*{#1}\mbox{}}
  \newcommand{\xxxSubParagraphNoStar}[1]{\oldsubparagraph{#1}\mbox{}}
\fi
\makeatother

\usepackage{longtable,booktabs,array}
\usepackage{calc} %
\usepackage{etoolbox}
\makeatletter
\patchcmd\longtable{\par}{\if@noskipsec\mbox{}\fi\par}{}{}
\makeatother
\IfFileExists{footnotehyper.sty}{\usepackage{footnotehyper}}{\usepackage{footnote}}
\makesavenoteenv{longtable}
\usepackage{graphicx}
\makeatletter
\def\maxwidth{\ifdim\Gin@nat@width>\linewidth\linewidth\else\Gin@nat@width\fi}
\def\maxheight{\ifdim\Gin@nat@height>\textheight\textheight\else\Gin@nat@height\fi}
\makeatother
\setkeys{Gin}{width=\maxwidth,height=\maxheight,keepaspectratio}
\makeatletter
\def\fps@figure{htbp}
\makeatother

\usepackage{algorithm}
\usepackage{algpseudocode}
\usepackage{amsthm}
\usepackage{bm}
\usepackage{mathrsfs}
\usepackage{comment}
\usepackage{setspace}
\usepackage{subcaption}

\newtheorem{assumption}{Assumption}
\newtheorem{theorem}{Theorem}

\newtheorem{lemma}{Lemma}

\theoremstyle{remark}

\theoremstyle{plain}

\graphicspath{ {./figures/} }

\makeatletter
\@ifpackageloaded{caption}{}{\usepackage{caption}}
\AtBeginDocument{%
\ifdefined\contentsname
  \renewcommand*\contentsname{Table of contents}
\else
  \newcommand\contentsname{Table of contents}
\fi
\ifdefined\listfigurename
  \renewcommand*\listfigurename{List of Figures}
\else
  \newcommand\listfigurename{List of Figures}
\fi
\ifdefined\listtablename
  \renewcommand*\listtablename{List of Tables}
\else
  \newcommand\listtablename{List of Tables}
\fi
\ifdefined\figurename
  \renewcommand*\figurename{Figure}
\else
  \newcommand\figurename{Figure}
\fi
\ifdefined\tablename
  \renewcommand*\tablename{Table}
\else
  \newcommand\tablename{Table}
\fi
}
\@ifpackageloaded{float}{}{\usepackage{float}}
\floatstyle{ruled}
\@ifundefined{c@chapter}{\newfloat{codelisting}{h}{lop}}{\newfloat{codelisting}{h}{lop}[chapter]}
\floatname{codelisting}{Listing}

\makeatother
\makeatletter
\@ifpackageloaded{caption}{}{\usepackage{caption}}
\makeatother

\ifLuaTeX
  \usepackage{selnolig}  %
\fi
\usepackage[]{natbib}
\usepackage{bookmark}

\IfFileExists{xurl.sty}{\usepackage{xurl}}{} %
\providecommand{\anon}{1}
\hypersetup{
  pdftitle={Integrative Analysis of Plasma Proteomics and Magnetic Resonance Imaging for Alzheimer's Disease and Cognitive Function},
  pdfauthor={\if1\anon Borui Tang; Yue Yang; Ting Li; Zehui Sun; Tengfei Li; Hongtu Zhu\fi},
  pdfkeywords={Block-wise missingness, Double machine learning, Multimodal data integration, Neyman orthogonality, Neuroimaging, UK Biobank},
  colorlinks=true,
  linkcolor={blue},
  filecolor={Maroon},
  citecolor={Blue},
  urlcolor={Blue},
  pdfcreator={LaTeX via pandoc}}

\usepackage{xr}

\usepackage{mathtools}

\newcommand{\ind}{\perp\!\!\!\!\perp} 
 
\renewcommand{\P}{\mathbb{P}} 
\DeclareMathOperator*{\E}{\mathbb{E}}

\DeclareMathOperator{\argmin}{argmin}

\newcolumntype{Y}{>{\centering\arraybackslash}X}

\ifdefined\pdfsuppressptexinfo\pdfsuppressptexinfo=-1\relax\fi
\begin{document}

\def\spacingset#1{\renewcommand{\baselinestretch}%
{#1}\small\normalsize} \spacingset{1}

\if1\anon
{
  \title{\bf Integrative Analysis of Plasma Proteomics and Magnetic Resonance Imaging for Alzheimer's Disease and Cognitive Function}
  \author{%
    Borui Tang$^{1,*}$,
    Yue Yang$^{1,*}$,
    Ting Li$^{2}$,
    Zehui Sun$^{1}$,
    Tengfei Li$^{1}$,
    Hongtu Zhu$^{1,\dagger}$\\[6pt]
    $^{1}$University of North Carolina at Chapel Hill, Chapel Hill, USA\\
    $^{2}$Shanghai University of Finance and Economics, Shanghai, China%
  }
  \maketitle
  \let\svthefootnote\thefootnote
  \renewcommand{\thefootnote}{}
  \footnotetext{$^{*}$Contributed equally. \quad $^{\dagger}$Corresponding author.}
  \let\thefootnote\svthefootnote
} \fi

\if0\anon
{
  \bigskip
  \bigskip
  \bigskip
  \begin{center}
    {\LARGE\bf Integrative Analysis of Plasma Proteomics and Magnetic Resonance Imaging for Alzheimer's Disease and Cognitive Function}
\end{center}
  \medskip
} \fi

\bigskip
\begin{abstract}
Alzheimer's disease (AD) lacks curative treatments, making it essential to identify biomarkers that explain both AD risk and variation in cognitive performance. Plasma proteins, brain imaging and cardiac imaging have each been linked to AD and cognitive decline, but biobank studies often measure them on different subsets of participants, resulting in block-wise missingness. Complete-case analysis discards most of the sample, and imputing whole modalities can {introduce bias}. We propose a double machine learning framework for block-wise missing data (DML-BM), built from a Neyman-orthogonal score that uses every subject with at least one observed modality. Applied to {$97{,}070$} UK Biobank participants, it relates {$402$} biomarker features to {an} AD-proxy score and {$11$} cognitive traits. Plasma GFAP, {NEFL and SYT1} show the most significant positive associations with the AD-proxy and plasma {VGF} the most significant negative one. {Visual-network connectivity} is the imaging signal most widely shared {across} the cognitive traits. The complete cases alone yield {two} AD-proxy {discoveries}, while DML-BM {yields} {six}. Moreover, we investigate the variance in outcomes explained by each modality. Plasma proteomics accounts for the largest share {for the AD-proxy, while brain volumes and diffusion metrics explain a similar share for the cognitive traits}.
\end{abstract}

\noindent%
{\it Keywords:} Block-wise missingness; Double machine learning; Multimodal data integration; {Neyman orthogonality}; Neuroimaging; UK Biobank.
\vfill

\newpage
\spacingset{1.8} %

\section{Introduction}\label{sec-intro}

Understanding the biological processes underlying Alzheimer’s disease (AD) and age-related cognitive decline remains a major challenge in precision medicine. AD is the leading cause of dementia, and despite decades of investigation, effective treatments remain limited {\citep{cummings2021drug}}. Beyond AD diagnosis, cognitive traits such as fluid intelligence, processing speed, working memory, and executive function capture important variation in cognitive performance across the population. These traits may reflect molecular and structural processes that overlap with those underlying AD. Identifying biological signals associated with both AD and cognitive performance may therefore reveal shared mechanisms linking variation in cognitive function to neurodegenerative disease {\citep{livingston2017dementia}}.

Advances in proteomic, neuroimaging, and cardiac imaging technologies have identified a broad range of candidate biomarkers associated with AD and these cognitive traits.
Plasma proteins such as neurofilament light chain, tau, and amyloid-$\beta$ have been linked to both AD and domain-specific cognitive performance in older adults {\citep{preische2019serum, nakamura2018high}}. Neuroimaging features, such as hippocampal atrophy, cortical thinning, white-matter hyperintensities, and microstructural alterations, have been associated with AD diagnosis and a range of cognitive phenotypes {\citep{frisoni2010clinical, provenzano2013white}}, and cardiac imaging measures have been connected to cognitive decline and dementia risk~\citep{zhao2023heart}.
Together, these findings motivate an integrative analysis of multiple biological modalities to characterize their joint associations with AD and cognitive function while accounting for potential confounding factors.

\begin{figure}[htbp]
    \centering
    \includegraphics[width=\textwidth]{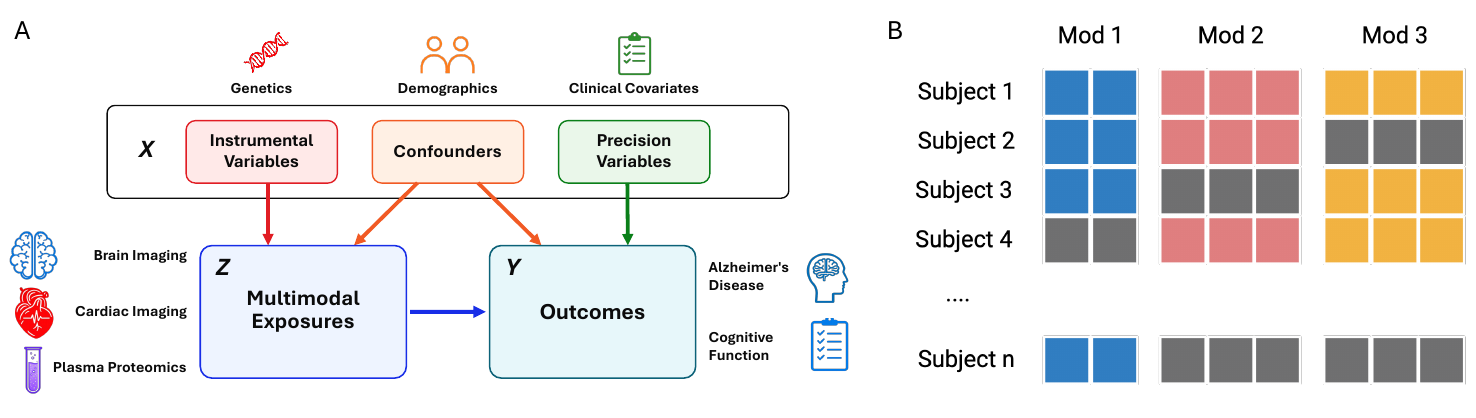}
    \caption{\textbf{(A)} Directed acyclic graph relating the observed covariates $X$, the {multimodal} exposures $Z$ and the outcomes $Y$; the confounders of the exposure--outcome relation are assumed to be among the observed covariates. \textbf{(B)} Block-wise missing pattern. Rows are subjects, columns are {features grouped into} modalities, colored cells are observed, {gray} cells are missing.}
    \label{fig:study_design}
\end{figure}

Figure~\ref{fig:study_design}(A) illustrates the pathway linking genetic variation, multimodal endophenotypes, and clinical outcomes. In this paper, genetic and demographic variables serve as adjustment covariates, multimodal endophenotypes as intermediate exposures, and the AD-proxy score or a cognitive trait as the outcome. Related work has examined Genetics-Imaging-Clinical pathways \citep{yu2022mapping, li2024integrative} and developed causal inference methods for functional imaging exposures within this framework \citep{li2026causal}. Here, we jointly model exposures from multiple biological modalities to estimate the association of each exposure with the outcome while adjusting for the other exposures and a potentially high-dimensional set of covariates.

A major challenge, however, is that these modalities are rarely measured jointly in the same participants. In large-scale biobanks, different assays and imaging procedures are often administered to different subsets of participants because of their substantial cost and logistical burden. The resulting block-wise missing data pattern, illustrated in Figure~\ref{fig:study_design}(B), poses substantial challenges for statistical estimation and inference. Complete-case analysis uses only participants with all modalities observed and can therefore discard most of the available sample, with increasingly severe losses in power as the number of modalities grows \citep{jakobsen2017when}. Imputation methods retain more observations by replacing missing measurements with model-based predictions {\citep{enders2010applied}}. Importantly, in multimodal studies with block-wise missingness, both the choice of imputation strategy and the validity of downstream estimation and inference need to be carefully considered. 
Methods designed for block-wise missing data have been developed for disease classification \citep{yuan2012multisource}, matrix completion \citep{cai2016structured}, sparse linear prediction from pairwise available-case covariances \citep{yu2020optimal}, and model selection and inference based on block-wise imputation \citep{xue2021integrating, xue2025statistical}. 
In \citet{yu2020optimal}, \citet{xue2021integrating} and \citet{xue2025statistical}, the block-wise missing variables are the predictors of a single outcome regression, whereas our setting has an additional layer, that is, the missing modalities are intermediate exposures that themselves depend on high-dimensional covariates, which may also affect the outcome. {Our goal is therefore} inference on the exposure {coefficients} after adjustment for these covariates.

A second challenge arises from the high-dimensional covariates needed to account for potential confounding in biobank-scale studies. Adjustment for large sets of genetic and demographic variables often requires regularized or machine-learning methods. Directly plugging such nuisance estimates into conventional estimators can introduce regularization bias and complicate valid statistical inference. Double machine learning (DML; \citealp{chernozhukov_doubledebiased_2018}) is the natural tool for the adjustment design above under high-dimensional covariates. It combines a Neyman-orthogonal score with cross-fitting, allowing flexible high-dimensional nuisance learners to be plugged in without inheriting their bias. These developments provide a natural foundation for extending DML to accommodate block-wise missing multimodal exposures, motivating the framework developed in this paper.

We propose DML-BM (\textbf{D}ouble \textbf{M}achine \textbf{L}earning for \textbf{B}lock-\textbf{M}issing data), a framework that extends double machine learning to block-wise missing data through a Neyman-orthogonal score tailored to modality-level observation patterns. The orthogonal score we propose incorporates the observation indicators, normalized by the observed and pairwise-observed rates, and estimates the cross-modality terms on the participants with both modalities observed. This construction allows every participant with at least one observed modality to contribute, without requiring residuals across modalities to be uncorrelated. Combined with $K$-fold cross-fitting and penalized estimation of the high-dimensional nuisance components, the score yields a $\sqrt{n}$-consistent and asymptotically normal estimator, enabling valid inference across different modalities.

{Our contributions are twofold. Methodologically, we formulate the {multimodal} biomarker--outcome problem as a linear structural equation model, and introduce a cross-fitted available-case orthogonal score that incorporates block-wise missingness into the DML framework. Our approach allows arbitrary dependence across modalities, provided that the residual covariance does not vary with the covariates. We establish Neyman orthogonality, $\sqrt{n}$-consistency, and asymptotic normality of the estimator, enabling valid statistical inference. Scientifically, we pose four questions about the {multimodal} biomarker architecture of Alzheimer's disease and cognitive function (Section~\ref{sec:questions}) and answer them on {$97{,}070$} UK Biobank participants (Section~\ref{sec:ukb}). Specifically, we investigate which biomarkers carry signals for an AD-proxy score and {11} cognitive traits; how these signals are shared across the outcomes; how incorporating partially observed participants improves discovery relative to complete-case analysis; and how the explained variation distributes across modalities.}

The rest of the article is organized as follows. Section~\ref{sec:data} presents the UK Biobank data and states the scientific questions. Section~\ref{sec:estimation} presents the model, develops the orthogonal estimating equations and the cross-fitting procedure, and summarizes the resulting inference. Section~\ref{sec:ukb} answers the scientific questions through the UK Biobank analysis, and Section~\ref{sec-conc} concludes. The Supplementary Material contains the technical conditions and proofs of the theoretical results (Section~S1), and simulation studies comparing DML-BM with complete-case, imputation and oracle benchmarks (Section~S2).

\subsection{Notation}
Throughout this paper, $i=1,\dots,n$ indexes subjects and $m=1,\dots,M$ indexes data modalities. For any vector or matrix, $(\cdot)^\top$ denotes transpose and $\|\cdot\|_2$ the Euclidean norm. We write $|A|$ for the cardinality of a set $A$, use boldface such as $\bm{\theta}$ for stacked parameter vectors, and let $\eta=(\bm{\Phi},\gamma)$ denote the nuisance parameter of Section~\ref{sec:estimation}, with $\eta^*$ and $\widehat{\eta}$ its population value and estimator. The observation indicator $I_i=(I_{i1},\dots,I_{iM})^\top\in\{0,1\}^{M}$ has one entry per modality, while the stacked exposure $Z_i\in\mathbb{R}^d$ with $d=\sum_{m=1}^M d_m$ has one entry per feature, and $m(j)\in\{1,\dots,M\}$ denotes the modality containing feature $j$. For the stacked coefficient $\bm\theta\in\mathbb{R}^d$, $\theta_m\in\mathbb{R}^{d_m}$ ($m=1,\dots,M$) denotes its block for modality $m$ and $\theta_k$ ($k=1,\dots,d$) its $k$th coordinate. The notations $o_P(\cdot)$ and $O_P(\cdot)$ denote stochastic orders in probability. $\widehat b$ and $\widehat S$ denote the vector and matrix of averages in the sample estimating equation~\eqref{eq:sample-ee}, the empirical cross-moment of the residuals with the outcome residual and the empirical second-moment matrix of the residuals, so that \eqref{eq:sample-ee} reads $\widehat b-\widehat S\bm\theta=\mathbf 0$; $\bar\Sigma_\zeta$ is the population counterpart of $\widehat S$.

\section{Data and Scientific Questions}\label{sec:data}

\subsection{The UK Biobank {multimodal} cohort}\label{sec:cohort}

The UK Biobank is a biomedical database of approximately half a million UK participants with linked genetic, phenotypic, and health-record information \citep{bycroft_uk_2018}. A subset of UK Biobank participants underwent multi-organ imaging, including brain, cardiac, and abdominal {magnetic resonance imaging (MRI)} \citep{littlejohns2020uk}, and a partly overlapping subset was selected for plasma proteomic profiling \citep{sun_plasma_2023}.  
In this study, we include the {$97{,}070$} participants of European ancestry with data in at least one of the six modalities summarized in Table~\ref{tab:modalities} {and at least one analyzed outcome, $91{,}683$ of whom have an AD-proxy score}. Plasma proteomics consists of normalized protein abundances assayed by the Olink platform.  We include four modalities of brain MRI-derived phenotypes, consisting of $100$ regional volumes estimated from T1-weighted images with Advanced Normalization Tools (ANTs) \citep{avants2011reproducible, zhao2019genome}, 88 surface-based shape measures of the hippocampus, averaged within its subfields \citep{zhao_genetic_2022}, 110 diffusion tensor imaging (DTI) metrics (fractional anisotropy, mean, axial and radial diffusivity, and mode of anisotropy for 21 white-matter tracts and the whole white-matter skeleton) derived using the ENIGMA-DTI pipeline {\citep{jahanshad2013multi, zhao2021common}}, and 78 functional connectivity traits derived from resting-state functional MRI (rsfMRI) \citep{dickie2019ciftify}, which are calculated based on the $360$ cortical regions of \citet{glasser2016multi} and summarized within and between the $12$ functional networks of \citet{ji2019mapping}. In addition to the brain phenotypes, $82$ traits of cardiac structure and function derived from cardiac MRI (CMR) are included {\citep{bai2018automated, zhao2023heart}}. For details on data processing and quality control, we refer to the references cited above. For each participant, we also have imputed SNP genotypes~\citep{bycroft_uk_2018} and demographic variables. Table~\ref{tab:modalities} reports the demographics of each modality subsample {of these $91{,}683$ participants}.

\begin{table}[t]
\centering
\small
\setlength{\tabcolsep}{4pt}
\renewcommand{\arraystretch}{1.8}
\caption{The six biomarker modalities and the demographics of their subsamples. For each modality, $d_m$ is the number of features after quality control ($3{,}381$ in total) and $n_m$ the number of participants with the modality observed. Age {at baseline} and the AD-proxy are mean (SD). Any modality: participants with at least one modality observed {and an AD-proxy score}. Complete cases: participants observed on all six modalities.}
\label{tab:modalities}
\begin{tabular*}{\textwidth}{@{\extracolsep{\fill}}llrrccc@{}}
\hline
\textbf{Modality} & \textbf{Content} & $d_m$ & $n_m$ & \textbf{Age} & \textbf{Female} & \textbf{AD-proxy} \\
\hline
Any modality & ---                         & ---       & {$91{,}683$} & {$55.8$} ({$7.8$}) & {$53.9\%$} & {$0.58$} ({$0.31$}) \\
\hline
Proteomics  & Olink plasma proteins        & $2{,}923$ & {$42{,}310$}  & {$56.9$} ($8.1$) & {$55.2\%$} & {$0.59$} ({$0.33$}) \\
Volume      & Regional brain volumes       & $100$     & {$52{,}293$}  & $54.6$ ({$7.4$}) & {$53.6\%$} & {$0.57$} ({$0.29$}) \\
Hippocampus & {Hippocampal subfield shape} & $88$      & {$28{,}750$}  & {$54.9$} ({$7.3$}) & {$53.9\%$} & {$0.57$} ({$0.29$}) \\
DTI         & Diffusion-tensor metrics     & $110$     & {$50{,}604$}  & {$54.5$} ({$7.4$}) & {$53.6\%$} & {$0.57$} ({$0.29$}) \\
rsfMRI      & Resting-state connectivity   & $78$      & {$48{,}212$}  & {$54.5$} ({$7.4$}) & {$53.8\%$} & {$0.57$} ({$0.29$}) \\
CMR         & {Cardiac structure and function} & $82$      & {$35{,}367$}  & {$55.1$} ($7.5$) & {$52.5\%$} & {$0.57$} ({$0.29$}) \\
\hline
Complete cases & ---                       & ---       & {$2{,}861$}   & $53.9$ ({$7.5$}) & {$54.5\%$} & {$0.58$} ({$0.29$}) \\
\hline
\end{tabular*}
\end{table}

\subsection{Outcomes}\label{sec:outcomes}

The primary outcome is a continuous AD-proxy score derived from the participant’s own and parental Alzheimer’s disease history {\citep{marioni_gwas_2018, jansen_genome-wide_2019}}. {The detailed definition is given in Section~S5 of the Supplementary Material.} Clinically diagnosed AD is rare at the age range of the cohort, so the proxy score borrows information from family history to measure liability to AD on a continuous scale. Alongside the AD-proxy, we analyze {$11$} cognitive traits spanning a range of cognitive domains, including reasoning, memory, processing speed, and executive function. Detailed information on the cognitive traits is provided in Table~S2 of the Supplementary Material.

\subsection{The block-wise missing pattern}\label{sec:missing-pattern}

\begin{figure}[!t]
	\centering
	\includegraphics[width=0.97\textwidth]{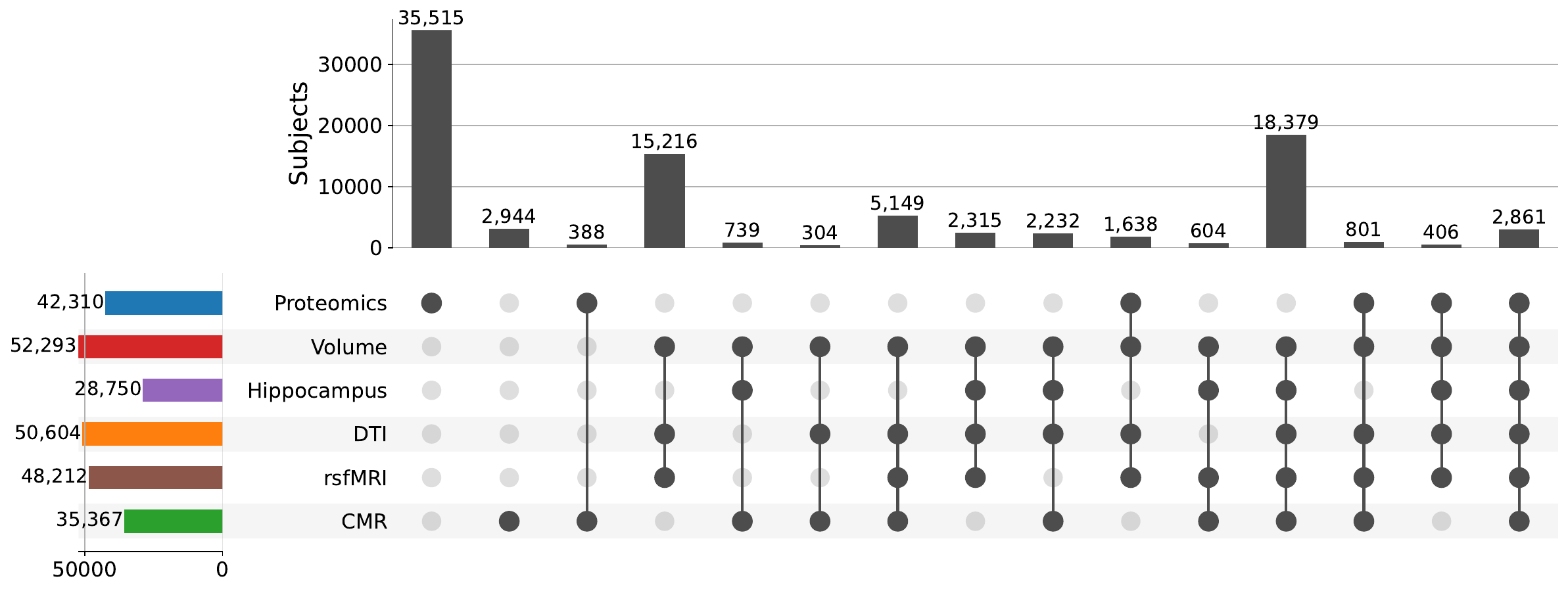}
	\caption{{Observed modality combinations among the {$91{,}683$} UK Biobank participants with {an AD-proxy score and} data in at least one of the six modalities. Horizontal bars give each modality's sample size, and vertical bars give the sizes of the observed modality combinations. Intersection columns containing fewer than $300$ participants are omitted.}}
	\label{fig:missing-pattern}
\end{figure}

The six modalities were measured on different, partially overlapping subsets of the cohort, resulting in block-wise missingness at the modality level. Figure~\ref{fig:missing-pattern} summarizes the observed combinations of modalities. Although each modality is available for tens of thousands of participants (Table~\ref{tab:modalities}), only {$2{,}861$} participants {with an AD-proxy score} have data in all six modalities. Consequently, a complete-case analysis would exclude the vast majority of the available sample. Moreover, the modality-level observation indicators are not independent. For example, some of the brain MRI modalities are derived from the same imaging scans and therefore have correlated observation patterns.

{The missing data pattern is systematic. Participation in imaging and selection for proteomic profiling depend on participant characteristics, motivating an analysis that allows modality observation patterns to depend on measured covariates. Moreover, UK Biobank participants are, on average, healthier and less socioeconomically deprived than the general UK population \citep{fry2017comparison}, with additional selection among participants undergoing imaging \citep{littlejohns2020uk}. This selection is also reflected in Table~\ref{tab:modalities}: the proteomic subsample is older than the overall study population, whereas the imaging subsamples are younger. Since our study population is further restricted to participants of European ancestry, the estimated associations may not generalize to other ancestry groups or clinical populations.}

Beyond block-wise missingness, some individual values are also missing within a measured modality. For the features analyzed in Section~\ref{sec:ukb} and the AD-proxy sample, {$8.2\%$} of the protein values and at most {$1.2\%$} of the values of each imaging modality are missing. These values are filled with the feature mean before the analysis. Throughout the paper, we focus on the block-wise missingness of whole modalities.

\subsection{Scientific questions}\label{sec:questions}

{
In this paper, we target the following four scientific questions.
\begin{itemize}
\item[\textbf{(Q1)}] Which plasma proteins and imaging phenotypes are associated with the AD-proxy after adjusting for other multimodal exposures and genetic and demographic covariates?
\item[\textbf{(Q2)}] How are the biomarker signals shared across the AD-proxy and the {$11$} cognitive traits?
\item[\textbf{(Q3)}] How many discoveries are gained by using every partially observed participant rather than only the complete cases?
\item[\textbf{(Q4)}] How is the explained outcome variation distributed across the six modalities?
\end{itemize}
Answering these questions requires jointly modeling six modalities in a cohort where only a few thousand participants have complete data, while adjusting for potential confounding using millions of genetic variants. Section~\ref{sec:estimation} develops an estimator for this setting, and Section~\ref{sec:ukb} answers the four questions in order.
}

\section{Statistical Methodology}\label{sec:estimation}

\subsection{Model}\label{model}

Let $\{(X_i,Z_i,Y_i)\}_{i=1}^{n}$ be independent and identically distributed, with $Z_i$ subject to block-wise missingness. The exposure vector $Z_i=(Z_{i1}^\top,\ldots,Z_{iM}^\top)^\top\in\mathbb{R}^{d}$ stacks the feature vectors from $M$ modalities, where $Z_{im}\in\mathbb{R}^{d_m}$ contains the $d_m$ features of modality $m$ and $d=\sum_{m=1}^M d_m$. The covariate vector $X_i\in\mathbb{R}^{s+1}$ consists of a leading entry of $1$ for the intercept, followed by $s$ genetic and demographic covariates, with {$s$ possibly larger than $n$}. The outcome $Y_i\in\mathbb{R}$ is the AD-proxy score or a cognitive trait. We assume the linear structural equation model
\begin{eqnarray}
\label{outcome}
Y_i &=& \sum_{m=1}^M Z_{im}^\top \theta_m + X_i^\top \beta + \xi_i,\\
\label{exposure}
Z_{im} &=& \Phi_m^\top X_i + \zeta_{im}, \quad m=1,\ldots,M,
\end{eqnarray}
with $\E[\zeta_i\mid X_i]=0$ and $\E[\xi_i\mid X_i,Z_i]=0$. The exposure coefficients $\theta_m\in\mathbb{R}^{d_m}$ are the parameters of interest, and the coefficients $\beta\in\mathbb{R}^{s+1}$ and $\Phi_m\in\mathbb{R}^{(s+1)\times d_m}$ are nuisance parameters. Write $\zeta_i=(\zeta_{i1}^\top,\dots,\zeta_{iM}^\top)^\top\in\mathbb{R}^d$ for the stacked residual and $\bar\Sigma_\zeta:=\E[\zeta_i\zeta_i^\top]$ for its second-order moment matrix.

The observation indicator vector $I_i=(I_{i1},\ldots,I_{iM})^\top$ records which modalities are observed for participant $i$, with $I_{im}=1$ if modality $m$ is observed and $I_{im}=0$ otherwise. These indicators may be dependent across modalities within a participant, whereas the vectors $(X_i,Z_i,Y_i,I_i)$ are independent and identically distributed across participants. We make the following assumptions.

\begin{assumption}[Second-order moments]\label{assump:moments}
There exist constants $0<c_0\le c_1<\infty$ and $0<c\le C<\infty$ such that, almost surely, all eigenvalues of $\mathbb{E}[\zeta_i\zeta_i^\top\mid X_i]$ lie in $[c_0,c_1]$ and $c^2\le\mathbb{E}[\xi_i^2\mid X_i,Z_i]\le C^2$.
\end{assumption}

\begin{assumption}[Conditional homoskedasticity]\label{assump:homosked}
$\E[\zeta_i\zeta_i^\top\mid X_i]=\bar\Sigma_\zeta$ almost surely.
\end{assumption}

\begin{assumption}[Missing at random given covariates]\label{assump:mar}
Given the covariates, the observation pattern is independent of the exposures and the outcome, that is, $\P(I_i=e\mid X_i,Z_i,Y_i)=\P(I_i=e\mid X_i)$ for every pattern $e\in\{0,1\}^M$. Missingness completely at random, where the pattern is also independent of $X_i$, is a special case.
\end{assumption}

\begin{assumption}[Pairwise positivity]\label{assump:positivity}
For every pair of modalities $m\le m'$, the joint observation probability $p^*_{mm'}:=\P(I_{im}=I_{im'}=1)$ is bounded below by a constant $c_\pi>0$. We write ${p^*_m}:=p^*_{mm}$ for the marginal observation probability of modality $m$.
\end{assumption}

\subsection{Estimating Equation}
\label{sec:estimating-equations}
We estimate $\bm{\theta}=(\theta_1^\top,\dots,\theta_M^\top)^\top\in\mathbb{R}^d$, with population value $\bm\theta^*$. The nuisance parameter is $\eta=(\bm\Phi,\gamma)$, where $\bm{\Phi}=[\Phi_1,\dots,\Phi_M]$ and $\gamma=\beta+\bm{\Phi}\bm{\theta}$ is the reduced-form regression coefficient of $Y_i$ on $X_i$. Thus, $Y_i-X_i^\top\gamma=\zeta_i^\top\bm\theta+\xi_i$. We denote the population value of $\eta$ by $\eta^*=(\bm\Phi^*,\gamma^*)$ and let $W_i=(X_i,Z_i,Y_i,I_i)$ collect the variables for participant $i$. When there is no missingness, the double machine learning score for the partially linear model \citep{chernozhukov_doubledebiased_2018} takes the residual-on-residual form
\begin{equation}
\label{eq:full-ee}
\begin{aligned}
\psi_0(W_i;\bm\theta,\eta)&=\big(Z_i-\bm\Phi^\top X_i\big)\Big\{Y_i-X_i^\top\gamma-\big(Z_i-\bm\Phi^\top X_i\big)^\top\bm\theta\Big\}\\
&=\zeta_i\big(Y_i-X_i^\top\gamma\big)-\zeta_i\zeta_i^\top\bm\theta,
\end{aligned}
\end{equation}
where the second equality holds when $\bm\Phi=\bm\Phi^*$. The population parameter $\bm\theta^*$ solves $\E[\psi_0(W_i;\bm\theta,\eta^*)]=\mathbf 0$, a system of $d$ moment equations. The $j$th equation involves the residual cross-moments $\E[\zeta_{ij}(Y_i-X_i^\top\gamma^*)]$ and $\E[\zeta_{ij}\zeta_{ik}]$, $k=1,\dots,d$.

Under block-wise missingness, $\zeta_{ij}$ is observed only when $I_{i,m(j)}=1$, and $\zeta_{ij}\zeta_{ik}$ is observed only when $I_{i,m(j)}=I_{i,m(k)}=1$. Under Assumptions~\ref{assump:moments}--\ref{assump:positivity}, however, Theorem~\ref{thm:orthogonality} below shows that these moments are the same among the participants who observe them as in the population, that is,
\begin{equation}
\label{eq:moment-equalities}
\begin{aligned}
&\E\big[\zeta_{ij}\big(Y_i-X_i^\top\gamma^*\big)\bigm| I_{i,m(j)}=1\big]=\E\big[\zeta_{ij}\big(Y_i-X_i^\top\gamma^*\big)\big],\\
&\E\big[\zeta_{ij}\zeta_{ik}\bigm| I_{i,m(j)}=I_{i,m(k)}=1\big]=\E\big[\zeta_{ij}\zeta_{ik}\big],
\end{aligned}
\end{equation}
so each moment can be taken over the participants who observe the modalities it involves, which gives the estimating equations
\begin{equation}
\label{eq:moment-map}
\begin{aligned}
\mathcal M_j(\bm\theta;\eta^*):={}&\E\big[\zeta_{ij}\big(Y_i-X_i^\top\gamma^*\big)\bigm| I_{i,m(j)}=1\big]\\
&-\sum_{k=1}^{d}\E\big[\zeta_{ij}\zeta_{ik}\bigm| I_{i,m(j)}=I_{i,m(k)}=1\big]\theta_k=0,\qquad j=1,\dots,d.
\end{aligned}
\end{equation}

Let $\widehat\eta=(\widehat{\bm\Phi},\widehat\gamma)$ denote the cross-fitted estimate of $\eta^*$ described in Section~\ref{sec:nuisance-cf}. The corresponding residuals are $\widehat\zeta_i=Z_i-\widehat{\bm\Phi}^\top X_i$ and $\widehat u_i=Y_i-X_i^\top\widehat\gamma$, with $\widehat\zeta_i$ computed only on observed modalities. Let $n_m=\sum_iI_{im}$ and $n_{mm'}=\sum_iI_{im}I_{im'}$ denote the numbers of participants with modality $m$ observed and with both modalities $m$ and $m'$ observed, respectively. Replacing each conditional expectation in~\eqref{eq:moment-map} by the corresponding sample average gives

\begin{equation}
\label{eq:sample-ee}
\frac{1}{n_{m(j)}}\sum_{i:\,I_{i,m(j)}=1}\widehat\zeta_{ij}\,\widehat u_i-\sum_{k=1}^{d}\theta_k\,\frac{1}{n_{m(j)m(k)}}\sum_{i:\,I_{i,m(j)}I_{i,m(k)}=1}\widehat\zeta_{ij}\widehat\zeta_{ik}=0,\qquad j=1,\dots,d.
\end{equation}
Define $\widehat b=(\widehat b_1,\dots,\widehat b_d)^\top$ and $\widehat S=(\widehat S_{jk})_{j,k=1}^d$, with entries
\[
\widehat b_j=\frac{1}{n_{m(j)}}\sum_{i:\,I_{i,m(j)}=1}\widehat\zeta_{ij}\,\widehat u_i,\qquad
\widehat S_{jk}=\frac{1}{n_{m(j)m(k)}}\sum_{i:\,I_{i,m(j)}I_{i,m(k)}=1}\widehat\zeta_{ij}\widehat\zeta_{ik},\qquad j,k=1,\dots,d.
\]
Then~\eqref{eq:sample-ee} can be written as $\widehat b-\widehat S\bm\theta=\mathbf 0$. When $\widehat S$ is invertible, the resulting estimator is $\widehat{\bm\theta}=\widehat S^{-1}\widehat b$.

The following theorem formally establishes identification of $\bm\theta^*$ and Neyman orthogonality of the population moment equations~\eqref{eq:moment-map}. The proof is given in Section~S1 of the Supplementary Material.

\begin{theorem}[Identification and Neyman orthogonality]\label{thm:orthogonality}
Suppose Assumptions~\ref{assump:moments}--\ref{assump:positivity} hold, and let $\mathcal M(\bm\theta;\eta)=(\mathcal M_j(\bm\theta;\eta))_{j=1}^d$ denote the estimating equations~\eqref{eq:moment-map} at a general nuisance value $\eta=(\bm\Phi,\gamma)$, with $\zeta_i$ replaced by $Z_i-\bm\Phi^\top X_i$ and $Y_i-X_i^\top\gamma^*$ by $Y_i-X_i^\top\gamma$.
\begin{enumerate}
\item[(i)] \emph{Identification.} The moment equalities~\eqref{eq:moment-equalities} hold, and for every $\bm\theta$,
\[
\mathcal M(\bm\theta;\eta^*)=\bar\Sigma_\zeta\,(\bm\theta^*-\bm\theta),
\]
so $\bm\theta^*$ is the unique solution of~\eqref{eq:moment-map}.
\item[(ii)] \emph{Neyman orthogonality.} For every direction $H=(H_{\bm\Phi},H_\gamma)$ with $\E[(X_i^\top H_\gamma)^2]<\infty$ and $\E[\|H_{\bm\Phi,m}^\top X_i\|_2^2\mid I_{im}=1]<\infty$ for each block $H_{\bm\Phi,m}$, $m=1,\dots,M$, the map $t\mapsto\mathcal M(\bm\theta^*;\eta^*+tH)$ is twice continuously differentiable near $t=0$ and
\[
\frac{\mathrm d}{\mathrm dt}\,\mathcal M(\bm\theta^*;\eta^*+tH)\Big|_{t=0}=\mathbf 0 .
\]
\end{enumerate}
\end{theorem}

We conclude this subsection by discussing DML-BM as an extension of available-case methods for missing data. Like classic available-case analysis {\citep{little2019statistical}} and its high-dimensional versions for covariance estimation and sparse regression \citep{cai2016minimax, yu2020optimal, wang2024multiresponse}, DML-BM estimates each moment from the participants who observe the variables it involves without imputation. Unlike these methods, DML-BM accounts for high-dimensional covariates by constructing the pairwise moments $\widehat b$ and $\widehat S$ from cross-fitted residuals rather than raw variables, following the residual-on-residual score~\eqref{eq:full-ee} in double machine learning.

\subsection{Screening of Genetic Covariates}
\label{sec:screening}

The covariate vector contains millions of genetic variants, far more than the nuisance regressions can use, and only a small fraction of them are relevant to the outcome or an exposure. We therefore perform a two-stage variant screening before fitting. First, we conduct a genome-wide association study (GWAS) for the outcome $Y$ and for each exposure modality $Z_m$, $m=1,\dots,M$, regressing each phenotype on each genetic variant marginally while adjusting for demographic covariates and genetic principal components. This marginal screening identifies variants {that reach genome-wide significance ($p<5\times10^{-8}$) for at least one phenotype}. Second, because nearby variants are correlated due to linkage disequilibrium (LD), we apply LD clumping \citep{purcell2007plink} to the set of genome-wide significant variants. Clumping retains one lead SNP per LD block, using a correlation threshold $r^2<0.1$ and a physical window of 500\,kb. The union of lead SNPs across all phenotype-specific GWAS analyses defines the screened covariate set ${\widehat{\mathscr{G}}}\subset\{1,\dots,s\}$, whose cardinality $|{\widehat{\mathscr{G}}}|$ is typically of order {$10^4$} and hence much smaller than $s$. {Every locus that is genome-wide significant for the outcome or for an exposure feature is therefore represented by its lead variant.} {The outcome regression uses all screened variants $X_{\widehat{\mathscr{G}}}$, whereas the regression of each exposure feature uses the lead variants of its own GWAS and of the outcome GWAS. Non-genetic covariates (age, sex, etc.) enter every regression.} Throughout the remainder of this section, we use $X_i$ to denote the screened covariate vector for notational simplicity.

\subsection{Nuisance Estimation and Cross-Fitting Algorithm}\label{sec:nuisance-cf}
\label{sec:nuisance}

We estimate the nuisance parameter $\eta^*$ using regularized regressions with cross-fitting \citep{chernozhukov_doubledebiased_2018}. Neyman orthogonality (Theorem~\ref{thm:orthogonality}(ii)) makes the population moment equations insensitive to first-order nuisance perturbations at $(\bm\theta^*,\eta^*)$. However, fitting the nuisance regressions and constructing $\widehat b$ and $\widehat S$ on the same participants can introduce overfitting bias, because each participant influences the estimates used to compute their own residuals. Cross-fitting addresses this dependence by computing each participant's residuals using nuisance estimates fitted on the other folds, then pooling the available residuals to form the estimating equations.

Specifically, we randomly partition the index set $\{1,\dots,n\}$ into $K$ folds $J_1,\dots,J_K$ of approximately equal size. For each $k$, we obtain $\widehat\eta^{(k)}=(\widehat{\bm\Phi}^{(k)},\widehat\gamma^{(k)})$ by fitting the nuisance regressions on the complement $J_k^c=\{1,\dots,n\}\setminus J_k$. Each exposure regression uses only participants in $J_k^c$ with the corresponding modality observed, whereas the outcome regression uses all participants in $J_k^c$. The estimates are given by
\begin{equation}
\label{eq:nuisance-phi}
\widehat{\Phi}^{(k)}_m = \argmin_{\Phi_m}\;\frac{1}{|\{i\in J_k^c: I_{im}=1\}|}\sum_{\substack{i\in J_k^c \\ I_{im}=1}}\|Z_{im}-\Phi_m^\top X_i\|^2 + \mathcal{R}_m(\Phi_m),
\end{equation}
\begin{equation}
\label{eq:nuisance-gamma}
\widehat{\gamma}^{(k)} = \argmin_{\gamma}\;\frac{1}{|J_k^c|}\sum_{i\in J_k^c}(Y_i-X_i^\top\gamma)^2 + \mathcal{R}_Y(\gamma).
\end{equation}
Common choices for $\mathcal{R}_m$ and $\mathcal{R}_Y$ include the ridge penalty $\lambda\|\cdot\|_F^2$ \citep{hoerl1970ridge}, the LASSO penalty $\lambda\|\cdot\|_1$ \citep{tibshirani1996regression}, the elastic net \citep{zou2005regularization}, and the SCAD penalty \citep{fan2001variable}. More generally, {the penalized regressions~\eqref{eq:nuisance-phi}--\eqref{eq:nuisance-gamma}} can be replaced by any learner that achieves the convergence rate of Assumption~S2 of the Supplementary Material. 

For a participant $i$ in fold $J_{k(i)}$, the residuals in~\eqref{eq:sample-ee} are $\widehat\zeta_i=Z_i-\widehat{\bm\Phi}^{(k(i))\top}X_i$ and $\widehat u_i=Y_i-X_i^\top\widehat\gamma^{(k(i))}$, with $\widehat\zeta_i$ computed only on observed modalities. We pool these out-of-fold residuals across all folds to construct $\widehat b$ and $\widehat S$. The estimator $\widehat{\bm\theta}=\widehat S^{-1}\widehat b$ then solves a single system of estimating equations on the full sample, following the DML2 paradigm of \citet{chernozhukov_doubledebiased_2018}. Algorithm~\ref{al:DML2} summarizes the procedure.

\begin{algorithm}
\caption{Double machine learning for block-missing data (DML-BM)}
\label{al:DML2}
\begin{algorithmic}[1]
    \State \textbf{Input:} Data $(W_i)_{i=1}^n = {(X_i, Z_i, Y_i, I_i)}_{i=1}^n$; number of folds $K$.
    \State \textbf{Output:} Estimator $\widehat{\bm{\theta}}$ and its variance estimate.
    \State Randomly partition $\{1, \ldots, n\}$ into $K$ folds $(J_k)_{k=1}^K$ of sizes $\lfloor n/K\rfloor$ or $\lceil n/K\rceil$.
    \For{$k = 1, \ldots, K$}
        \State Fit the regularized regressions~\eqref{eq:nuisance-phi}--\eqref{eq:nuisance-gamma} on $J_k^c$ to obtain $\widehat{\bm{\Phi}}^{(k)}, \widehat{\gamma}^{(k)}$.
    \EndFor
    \State For every $i$, form $\widehat\zeta_i$ and $\widehat u_i$ at the nuisances of the fold $k(i)$ containing $i$.
    \State Compute the counts $n_m,n_{mm'}$ and the moments $\widehat b,\widehat S$ by~\eqref{eq:sample-ee}.
    \State \textbf{Return} $\widehat{\bm\theta}=\widehat S^{-1}\widehat b$ and $\widehat V=\widehat S^{-1}\widehat\Omega\,\widehat S^{-\top}$ with $\widehat\Omega=n^{-1}\sum_i\widehat\varphi_i\widehat\varphi_i^\top$ from~\eqref{eq:phi-hat}.
\end{algorithmic}
\end{algorithm}
\subsection{Inference}\label{sec:theoretical}
We next derive the limiting distribution of $\widehat{\bm\theta}$ and construct confidence intervals. As $n\to\infty$, we hold the number of modalities $M$ and the modality dimensions $\{d_m\}_{m=1}^M$ fixed while allowing the covariate dimension $s$ to diverge. In addition to Assumptions~\ref{assump:moments}--\ref{assump:positivity}, we require bounded moments of order {greater} {than} {$4$} for the exposure residuals and outcome error, together with moment and convergence-rate conditions on the cross-fitted nuisance estimates. The full set of additional conditions, including the product-rate requirement of double machine learning, is stated in Assumptions~S1--S2 of the Supplementary Material.

\begin{theorem}[Asymptotic properties]\label{thm:aug}
Suppose Assumptions~\ref{assump:moments}--\ref{assump:positivity} and Assumptions~S1--S2 of the Supplementary Material hold. Let
\[
\varphi_j(W_i) \;=\; \frac{I_{i,m(j)}}{p^*_{m(j)}}\Big\{\zeta_{ij}\big(Y_i-X_i^\top\gamma^*\big) - (\bar\Sigma_\zeta\bm\theta^*)_j\Big\}
- \sum_{k}\frac{I_{i,m(j)}I_{i,m(k)}}{p^*_{m(j)m(k)}}\Big\{\zeta_{ij}\zeta_{ik} - (\bar\Sigma_\zeta)_{jk}\Big\}\theta^*_k
\]
and $V:=\bar\Sigma_\zeta^{-1}\,\E[\varphi\varphi^\top]\,\bar\Sigma_\zeta^{-1}$. Then, uniformly over the class of distributions of Section~S1.1 of the Supplementary Material,
\[
\sqrt{n}\,\big(\widehat{\bm\theta} - \bm\theta^*\big)
= \bar\Sigma_\zeta^{-1}\,\frac{1}{\sqrt n}\sum_{i=1}^n \varphi(W_i) + o_P(1),
\]
and $a^\top V^{-1/2}\sqrt n\,(\widehat{\bm\theta}-\bm\theta^*)$ converges in distribution to $N(0,1)$ for every unit vector $a\in\mathbb{R}^d$. Moreover, with $\widehat p_{mm'}=n_{mm'}/n$, $\widehat p_m:=\widehat p_{mm}$ and
\begin{equation}
\label{eq:phi-hat}
\widehat\varphi_{ij}=\frac{I_{i,m(j)}}{\widehat p_{m(j)}}\Big\{\widehat\zeta_{ij}\widehat u_i-\widehat b_j\Big\}-\sum_{k}\frac{I_{i,m(j)}I_{i,m(k)}}{\widehat p_{m(j)m(k)}}\Big\{\widehat\zeta_{ij}\widehat\zeta_{ik}-\widehat S_{jk}\Big\}\widehat\theta_k ,
\end{equation}
the variance estimator $\widehat V:=\widehat S^{-1}\big(n^{-1}\sum_i\widehat\varphi_i\widehat\varphi_i^\top\big)\widehat S^{-\top}$ satisfies $\widehat V-V=o_P(1)$, and the convergence above holds with $\widehat V$ in place of $V$.
\end{theorem}

For $\ell\in\mathbb{R}^d\setminus\{\mathbf 0\}$ and $\alpha\in(0,1)$, the interval $\ell^\top\widehat{\bm\theta}\pm z_{1-\alpha/2}\,(\ell^\top\widehat V\ell/n)^{1/2}$, with $z_{1-\alpha/2}$ the standard normal quantile, has asymptotic level $1-\alpha$. The proof of Theorem~\ref{thm:aug} is given in Section~S1 of the Supplementary Material.

\section{{Multimodal} Biomarkers of Alzheimer's Disease and Cognitive Function in the UK Biobank}\label{sec:ukb}

We now apply DML-BM to the UK Biobank data to answer the four questions of Section~\ref{sec:questions}. Section~\ref{sec:marginal-screening} screens the candidate features across the six modalities, Section~\ref{sec:gwas} constructs the genetic adjustment set, and Sections~\ref{sec:ukb-q1}--\ref{sec:ukb-variance} answer Q1--Q4 in order. All fits use $5$-fold cross-fitting with cross-validated {LASSO} nuisance learners, with the outcome{,} the features {and the covariates} standardized. {Section~S4 of the Supplementary Material reports model diagnostics and a sensitivity analysis for Assumption~\ref{assump:homosked}.}

\subsection{Screening the candidate features}\label{sec:marginal-screening}
\begin{figure}[p]
	\centering
	\includegraphics[width=\textwidth,height=0.76\textheight,keepaspectratio]{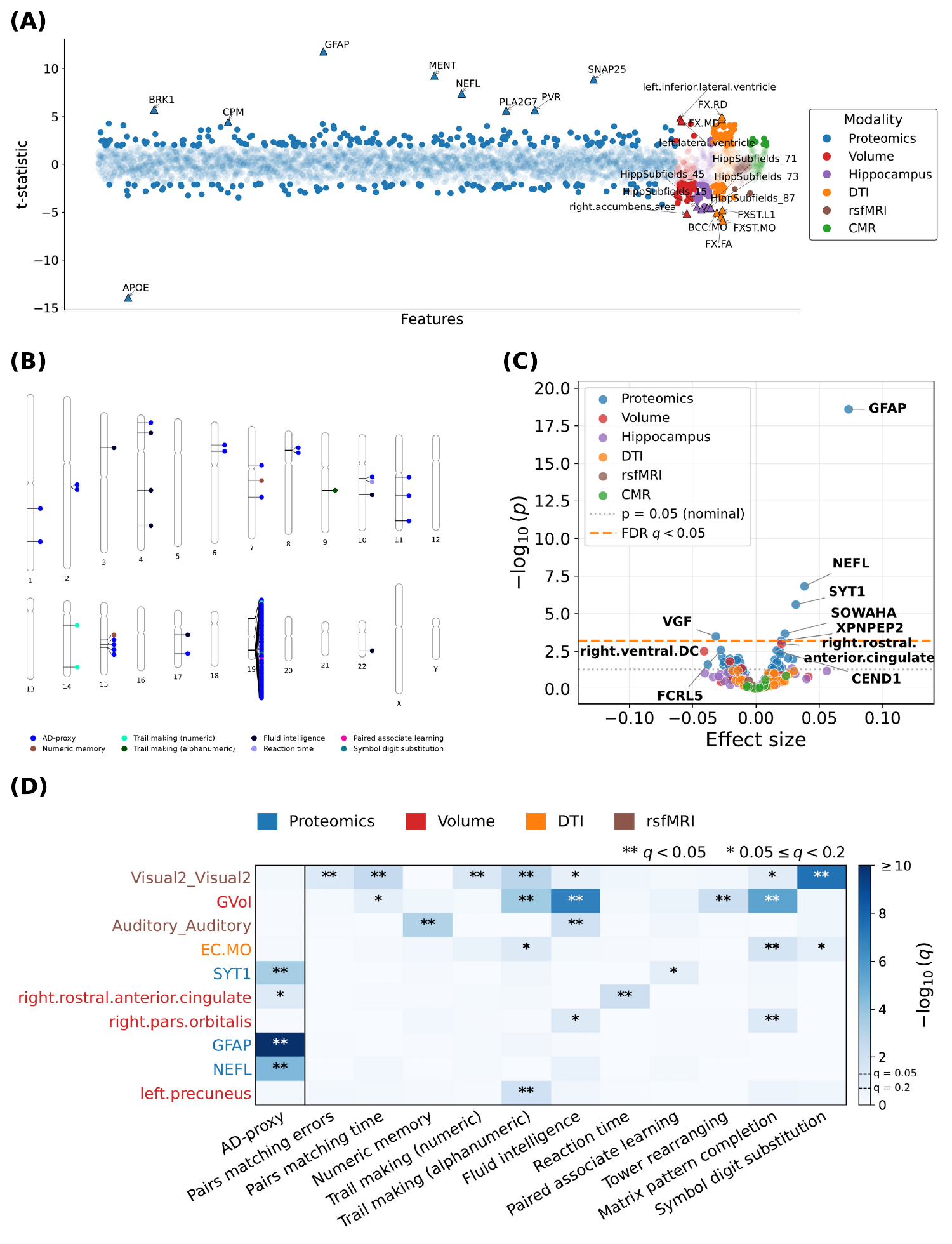}
	\caption{{Multimodal} associations with the AD-proxy and cognitive traits. \textbf{(A)} Marginal-screening association $t$-statistics of the candidate features for the AD-proxy, colored by modality. {Features with marginal $p<10^{-5}$ are labeled and drawn as triangles.} \textbf{(B)} Genomic positions of the {$103$} genome-wide significant lead SNPs from the AD-proxy GWAS and the cognitive-trait GWAS. \textbf{(C)} Volcano plot of the DML-BM estimates for the AD-proxy. {Dotted and dashed} lines mark the nominal $p=0.05$ threshold and the Benjamini--Hochberg FDR ($q<0.05$) cutoff{, respectively}. The strongest features are labeled. {\textbf{(D)} The ten most widely shared features across the $12$ outcomes, ranked by the number of outcomes for which they are significant at BH-FDR $q<0.05$, with ties broken by the number at $q<0.2${, then by summed $-\log_{10}q$ over all $12$ outcomes}. Columns show the outcomes, and the vertical rule separates the AD-proxy.}}
	\label{fig:overview}
\end{figure}

We first perform a marginal association analysis that establishes which features across the multiple modalities carry a signal for Alzheimer's disease. The AD-proxy score is regressed on each standardized feature separately{, among the participants with an AD-proxy score and that modality observed,} while controlling for a fixed set of demographic and genetic covariates: age, sex, age$^2$, the age$\times$sex and age$^2\times$sex interactions, {the genotyping array, the assessment center,} educational attainment, {the age at the imaging visit and its square,} and 40 genetic principal components. Features with a marginal $p$-value below $0.05$ are retained, yielding {$423$} features in total: {$270$} of $2{,}923$ plasma proteins, {$39$} of $88$ hippocampal-subfield {shape} measures, {$40$} of $100$ volumetric features, {$59$} of $110$ DTI metrics, {$2$} of $78$ rsfMRI features, and {$13$} of $82$ cardiac magnetic-resonance imaging traits. To reduce within-modality collinearity, we apply pivoted Cholesky factorization \citep{higham1990analysis} to each modality's residual second-moment matrix, estimated from participants with that modality observed and scaled to unit diagonal. We retain features until the largest remaining pivot falls below $\tau=0.05$, indicating that more than $95\%$ of each remaining feature's residual variation is explained by the selected features, or equivalently, a sequential variance inflation factor exceeding $20$. The prune leaves the {$d=402$} exposures analyzed below:{$270$} proteins, {$40$} volumetric, {$56$} DTI, {$21$} hippocampal, {$2$} rsfMRI and {$13$} cardiac features. {Section~S4.3 of the Supplementary Material reports the conditioning of $\widehat S$ with and without the prune.} All the following {feature-level} Benjamini--Hochberg adjustments in this section are applied over these {$402$} features.
Figure~\ref{fig:overview}(A) shows the marginal association $t$-statistics for each feature. Plasma proteomics shows the strongest marginal associations with the AD-proxy, followed by {diffusion-MRI, volumetric, and hippocampal-subfield} measures. Details of the top-20 marginal associations are listed in Table~S3 of the Supplementary Material. This screening {suggests} that each modality {except rsfMRI} carries a marginal AD signal on its own, and the strongest signals recapitulate well-established Alzheimer's biology.

\subsection{Constructing the genetic adjustment set}\label{sec:gwas}
The joint DML-BM analysis requires a compact set of genetic variants rich enough to capture the confounders of the biomarker--outcome relationship, but small enough for the nuisance regressions in Section~\ref{sec:estimation} to fit. We construct this set by applying the screening procedure of Section~\ref{sec:screening}. Specifically, GWAS is run separately for the AD-proxy outcome, for each cognitive trait and for each plasma protein, volumetric, diffusion and functional-connectivity feature retained in Section~\ref{sec:marginal-screening}, using REGENIE {\citep{mbatchou2021computationally}}, over the full imputed UK Biobank genetic data, which include approximately 9 million variants after quality control, see~\citet{zhao2023heart} for the preprocessing details. The cardiac and hippocampal-subfield GWAS results are those of \citet{zhao2023heart} and \citet{zhao_genetic_2022}. Taking the union of lead SNPs across the {AD-proxy, cognitive-trait, and modality-feature} GWAS yields {$21{,}002$} lead variants. Together with age, sex, age$^2$, age$\times$sex, age$^2\times$sex, the genotyping array, the assessment center, educational attainment{, the age at the imaging visit and its square} and the 40 genetic principal components, they form the covariate set of {the outcome regression} in the joint analysis. {Each exposure regression uses the same non-genetic covariates and a subset of these variants, selected as described in Section~\ref{sec:screening}.} {Detailed information on educational attainment {and the age at measurement} is provided in Section~S5 of the Supplementary Material.}

{To be specific, {Figure~\ref{fig:overview}(B) plots the genomic positions of the {$103$} genome-wide significant lead SNPs from the outcome GWAS, with {$87$} for the AD-proxy and {$16$} for the cognitive traits with at least one significant locus. These lead SNPs} cluster around known AD- and cognition-associated loci, most prominently on chromosome 19 where APOE and TOMM40 reside, {suggesting} that the screening captures biologically relevant genetic variation. {The pairwise genetic correlations among the cognitive traits, estimated from these GWAS summary statistics and reported in {Figure~S9} of the Supplementary Material, show a substantial shared genetic architecture across the cognitive traits.}}

\subsection{The {multimodal} signature of Alzheimer's disease (Q1)}\label{sec:ukb-q1}
{The first question asks which plasma proteins and imaging phenotypes are associated with the AD-proxy after adjusting for the other multimodal exposures and the genetic and demographic covariates.} Figure~\ref{fig:overview}(C) reports the jointly estimated {associations} across all six modalities, and Table~\ref{tab:dml_ad_top20} lists the top-20 features by DML-BM $p$-value with their coefficients and Benjamini--Hochberg FDR-adjusted $q$-values~\citep{benjamini1995controlling}, where {6} features reach $q<0.05$ and {12} reach the more lenient $q<0.2$, a threshold commonly used in FDR-based discovery analyses \citep{weinstein2020selective, li2022asynchronous}. {The most significant signals are dominated by plasma proteins. GFAP, a marker of reactive astrocytic activation~\citep{escartin_reactive_2021}, has the most significant positive association with the AD-proxy, followed by NEFL, a marker of axonal damage and neurodegeneration~\citep{preische2019serum}. {VGF}{, a neurosecretory protein,} has the most significant negative association (Table~\ref{tab:dml_ad_top20}).
Another protein in the significant set, SYT1, implicates synaptic-vesicle function. The right rostral anterior cingulate volume ($q=0.057$)} is the {most significant} imaging signal.

We now provide a comparison of the marginal screening results and the joint analysis. The screen of Section~\ref{sec:marginal-screening} measures the association of each feature with the AD-proxy on its own, whereas the joint estimates measure what a feature adds once the other {$401$} features and the genetic covariates are held fixed. The two analyses disagree on plasma APOE, the most significant marginal signal, and on MENT, SNAP25 and PLA2G7. These are the four analyzed proteins whose levels depend most on the APOE $\varepsilon4$ and $\varepsilon2$ alleles~\citep[Supplementary Tables~9 and~18]{sun_plasma_2023}, and DML-BM adjusts for these alleles whereas the screen does not. {In single-feature DML-BM fits, which adjust for the genetic and demographic covariates but not for the other features, the four have $|z|$ of $0.7$--$2.3$, against marginal $|t|$ of $5.6$--$13.9$. In a least-squares check (Section~S5), adjusting for the two alleles removes $85\%$ of the plasma APOE association, while adding plasma APOE reduces the $\varepsilon4$ association only by $2.5\%$. Conditional on the alleles, plasma APOE concentration carries little further information.} The joint analysis does not retain marginal signals that repeat others. The hippocampal-subfield {shape measures} and {fornix} diffusion metrics {of Table~S3} are among many overlapping measures of the same structures. As a consequence, none of them is significant jointly. Similarly, GDF15, one of the strongest plasma predictors of incident dementia in the UK Biobank~\citep{guo2024plasma} but also a general marker of mortality~\citep{wiklund2010macrophage}, is not significant jointly, whereas GFAP, which \citet{guo2024plasma} found highly specific for dementia, remains the strongest joint signal. 

\begin{table}[!t]
	\centering
	\begin{tabular}{llrrrr}
		\hline
		\textbf{Feature} & \textbf{Modality} & \textbf{Coef} & \textbf{SE} & $\bm{p}$ & $\bm{q}$ \\
		\hline
		GFAP                   & Proteomics & $0.0730$ & $0.0081$ & $2.5\!\times\!10^{-19}$ & $1.0\!\times\!10^{-16}$ \\
		NEFL                   & Proteomics & $0.0382$ & $0.0073$ & $1.5\!\times\!10^{-7}$ & $3.0\!\times\!10^{-5}$ \\
		SYT1                   & Proteomics & $0.0314$ & $0.0067$ & $2.5\!\times\!10^{-6}$ & $3.3\!\times\!10^{-4}$ \\
		SOWAHA            & Proteomics & $0.0227$ & $0.0061$ & $2.1\!\times\!10^{-4}$ & $2.1\!\times\!10^{-2}$ \\
		VGF                    & Proteomics & $-0.0318$ & $0.0088$ & $3.2\!\times\!10^{-4}$ & $2.6\!\times\!10^{-2}$ \\
		XPNPEP2           & Proteomics & $0.0198$ & $0.0058$ & $6.2\!\times\!10^{-4}$ & $4.1\!\times\!10^{-2}$ \\
		\hline
		right.rostral.anterior.cingulate & Volume & $0.0201$ & $0.0061$ & $9.9\!\times\!10^{-4}$ & $5.7\!\times\!10^{-2}$ \\
		FCRL5             & Proteomics & $-0.0279$ & $0.0093$ & $2.7\!\times\!10^{-3}$ & $1.2\!\times\!10^{-1}$ \\
		CEND1             & Proteomics & $0.0163$ & $0.0055$ & $2.8\!\times\!10^{-3}$ & $1.2\!\times\!10^{-1}$ \\
		right.ventral.DC$^{1}$  & Volume & $-0.0410$ & $0.0139$ & $3.1\!\times\!10^{-3}$ & $1.2\!\times\!10^{-1}$ \\
		ADAMTSL4          & Proteomics & $0.0189$ & $0.0064$ & $3.2\!\times\!10^{-3}$ & $1.2\!\times\!10^{-1}$ \\
		FGF23             & Proteomics & $0.0192$ & $0.0068$ & $4.9\!\times\!10^{-3}$ & $1.6\!\times\!10^{-1}$ \\
		CD200R1           & Proteomics & $-0.0269$ & $0.0101$ & $7.9\!\times\!10^{-3}$ & $2.4\!\times\!10^{-1}$ \\
		LTO1              & Proteomics & $-0.0138$ & $0.0053$ & $8.8\!\times\!10^{-3}$ & $2.4\!\times\!10^{-1}$ \\
		FCAR              & Proteomics & $0.0253$ & $0.0097$ & $9.0\!\times\!10^{-3}$ & $2.4\!\times\!10^{-1}$ \\
		IGFBP3            & Proteomics & $-0.0207$ & $0.0080$ & $1.0\!\times\!10^{-2}$ & $2.5\!\times\!10^{-1}$ \\
		DCXR              & Proteomics & $0.0292$ & $0.0114$ & $1.0\!\times\!10^{-2}$ & $2.5\!\times\!10^{-1}$ \\
		ENPEP             & Proteomics & $0.0149$ & $0.0059$ & $1.1\!\times\!10^{-2}$ & $2.5\!\times\!10^{-1}$ \\
		TMPRSS11D         & Proteomics & $-0.0153$ & $0.0060$ & $1.2\!\times\!10^{-2}$ & $2.5\!\times\!10^{-1}$ \\
		GH1               & Proteomics & $-0.0154$ & $0.0062$ & $1.3\!\times\!10^{-2}$ & $2.7\!\times\!10^{-1}$ \\
		\hline
	\end{tabular}
	
	\caption{{Top 20 features by DML-BM $p$-value in the joint analysis of the AD-proxy outcome, from the estimator of Algorithm~\ref{al:DML2} on the $d=402$ exposure set; the horizontal rule marks the per-outcome Benjamini--Hochberg $q<0.05$ boundary. $^{1}$Right ventral diencephalon.}}
	\label{tab:dml_ad_top20}
\end{table}

\subsection{Sharing of the signals across outcomes (Q2)}\label{sec:ukb-shared}

\looseness=-1 The second question asks how the identified signals are shared across outcomes. Figure~\ref{fig:overview}(D) shows the ten features significant for the most outcomes: features are ranked by the number of the {$12$} outcomes for which they reach $q<0.05$, with ties broken by the number for which they reach the more lenient $q<0.2${, then by the summed $-\log_{10}q$}. {Visual-network connectivity} is associated with the largest number of outcomes, reaching significance ($q < 0.05$) for {5} of the 12 outcomes. The next most widely shared features are {total gray-matter volume (GVol, $4$ outcomes at $q<0.05$)} and {auditory-network connectivity} ({$2$}). {The remaining {seven} rows are each significant at $q<0.05$ for one outcome. {Three are volumetric features, left precuneus volume for trail making (alphanumeric), right rostral anterior cingulate volume for reaction time and right pars orbitalis volume for matrix pattern completion, the last two of which also reach $q<0.2$ for the AD-proxy and fluid intelligence, respectively.} The other {four} are {the external-capsule DTI feature EC.MO for matrix pattern completion and} the AD-proxy proteins {GFAP,} NEFL and {SYT1}, with {EC.MO} also reaching $q<0.2$ for {trail making (alphanumeric) and symbol digit substitution, and SYT1 for paired associate learning}.}

Across the {$402$} features, {$10$} are significant at $q<0.05$ for at least one cognitive trait. Volcano plots for each cognitive trait are provided in {Figure~S10} of the Supplementary Material. The direction of the gray-matter signal is consistent across the cognitive traits, with larger volume associated with better performance. Of the {$6$} AD-proxy discoveries, {none is significant at $q<0.05$ for a cognitive trait, while SYT1} reaches $q<0.2$ for {paired associate learning}.

\subsection{The gain from partially observed participants (Q3)}\label{sec:ukb-gain}
\begin{figure}[!tph]
	\centering
	\includegraphics[width=\textwidth]{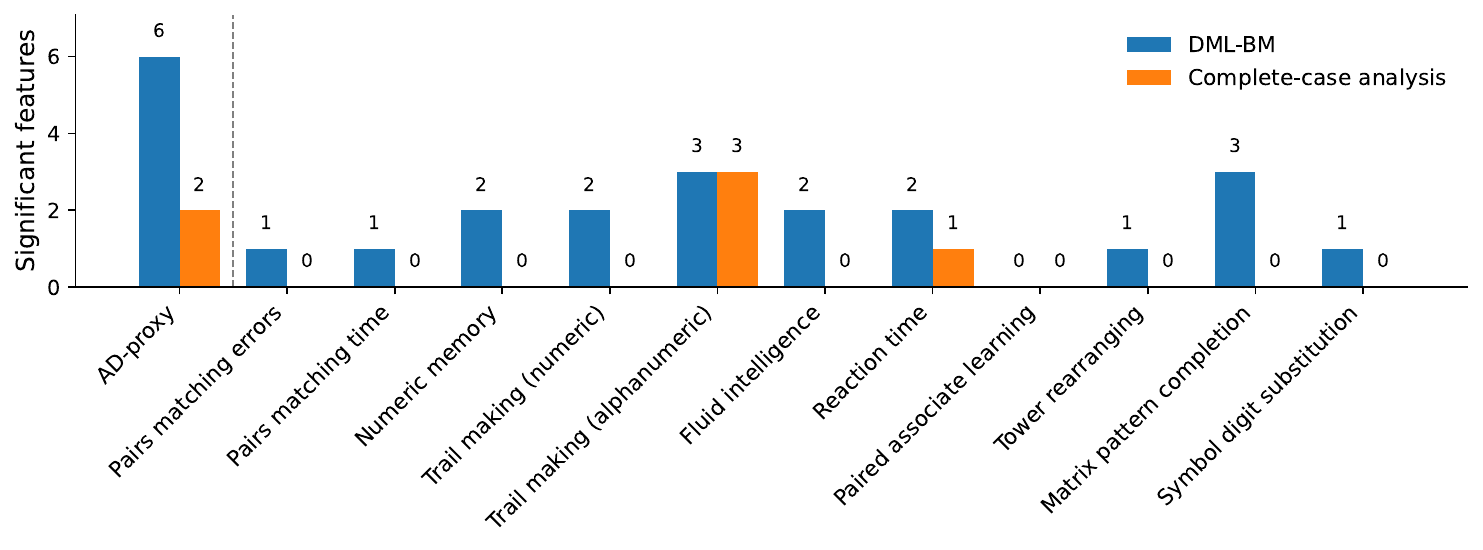}
	\caption{{Discovery gain from estimating on partially observed participants. Number of associations at $q<0.05$ under DML-BM versus complete-case DML, for the AD-proxy and the 11 cognitive traits.}}
	\label{fig:gain}
\end{figure}
{The third question asks how many discoveries are gained by estimating on every partially observed participant rather than only the complete cases.} Figure~\ref{fig:gain} compares the discovery counts of DML-BM and the complete-case DML analysis, using FDR control across the $402$ tested features for each outcome. Complete-case DML is the standard double machine learning estimator fitted to the participants observed in all six modalities {(excluding $6$--$16$ participants without any analyzed connectivity feature)}. The complete-case samples contain $1{,}989$--$3{,}006$ participants across the $12$ outcomes, between $3.1\%$ and $6.0\%$ of the corresponding DML-BM samples, and at $d=402$ this leads to a feature-to-sample ratio of $0.13$--$0.20$. For the AD-proxy, DML-BM returns $6$ discoveries at $q<0.05$ and complete-case DML returns $2$. Across the $11$ cognitive traits the average is $1.6$ discoveries per trait for DML-BM against $0.4$ for complete-case DML, and the totals over all $12$ outcomes are $24$ (listed in Table~S4 of the Supplementary Material) against $6$. Moreover, in the simulations of Section~S2 of the Supplementary Material, DML-BM keeps coverage close to or above the nominal $95\%$ across the designs, whereas complete-case DML is close to nominal only when the complete-case subset is relatively large.

\subsection{Distribution of the explained variation across modalities (Q4)}\label{sec:ukb-variance}
\begin{figure}[!t]
	\centering
	\begin{minipage}[t]{0.49\textwidth}
		{\footnotesize\textbf{(A)}}\par\vspace{1pt}
		\centering\includegraphics[width=\textwidth]{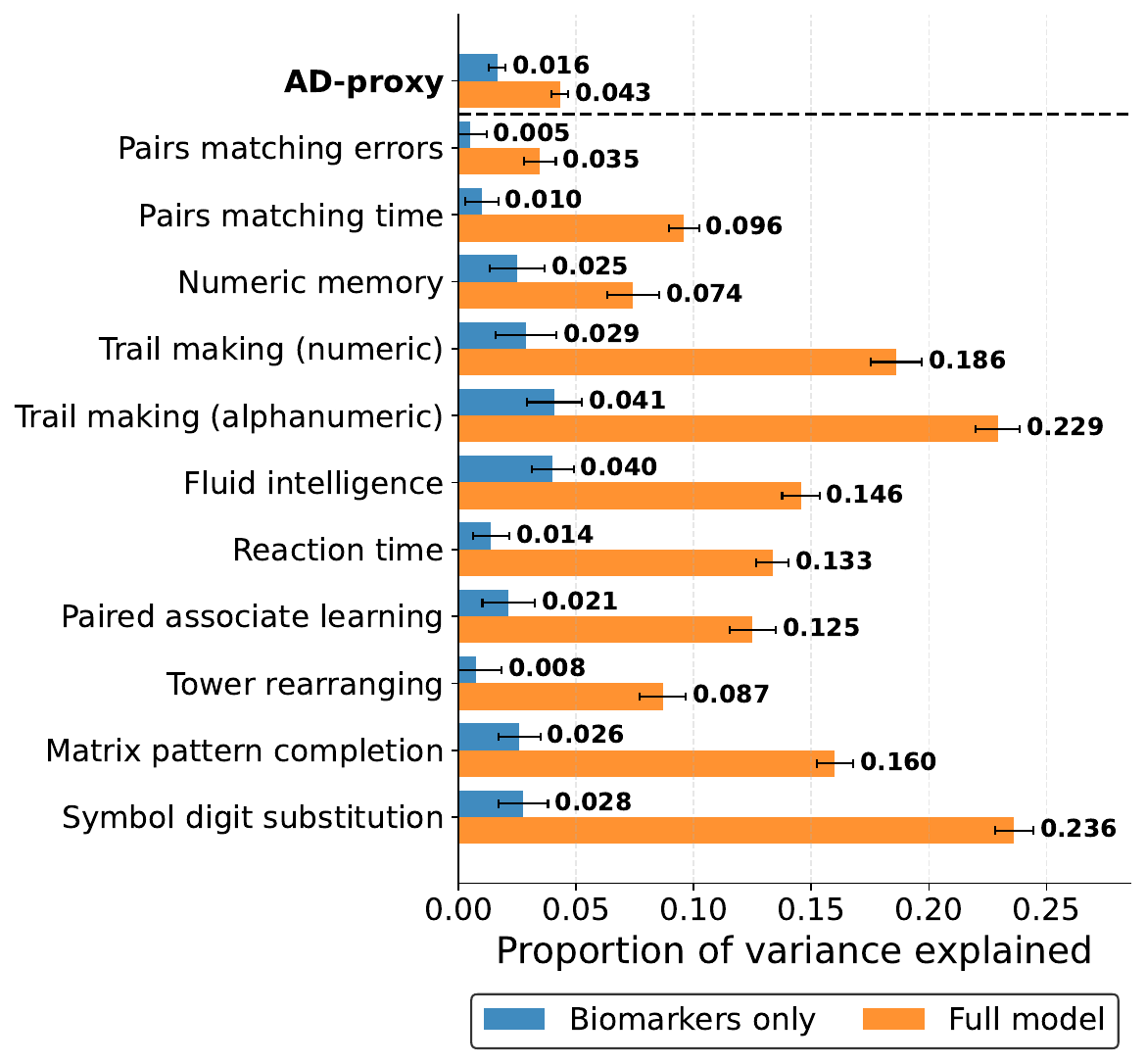}
	\end{minipage}\hfill
	\begin{minipage}[t]{0.49\textwidth}
		{\footnotesize\textbf{(B)}}\par\vspace{1pt}
		\centering\includegraphics[width=\textwidth]{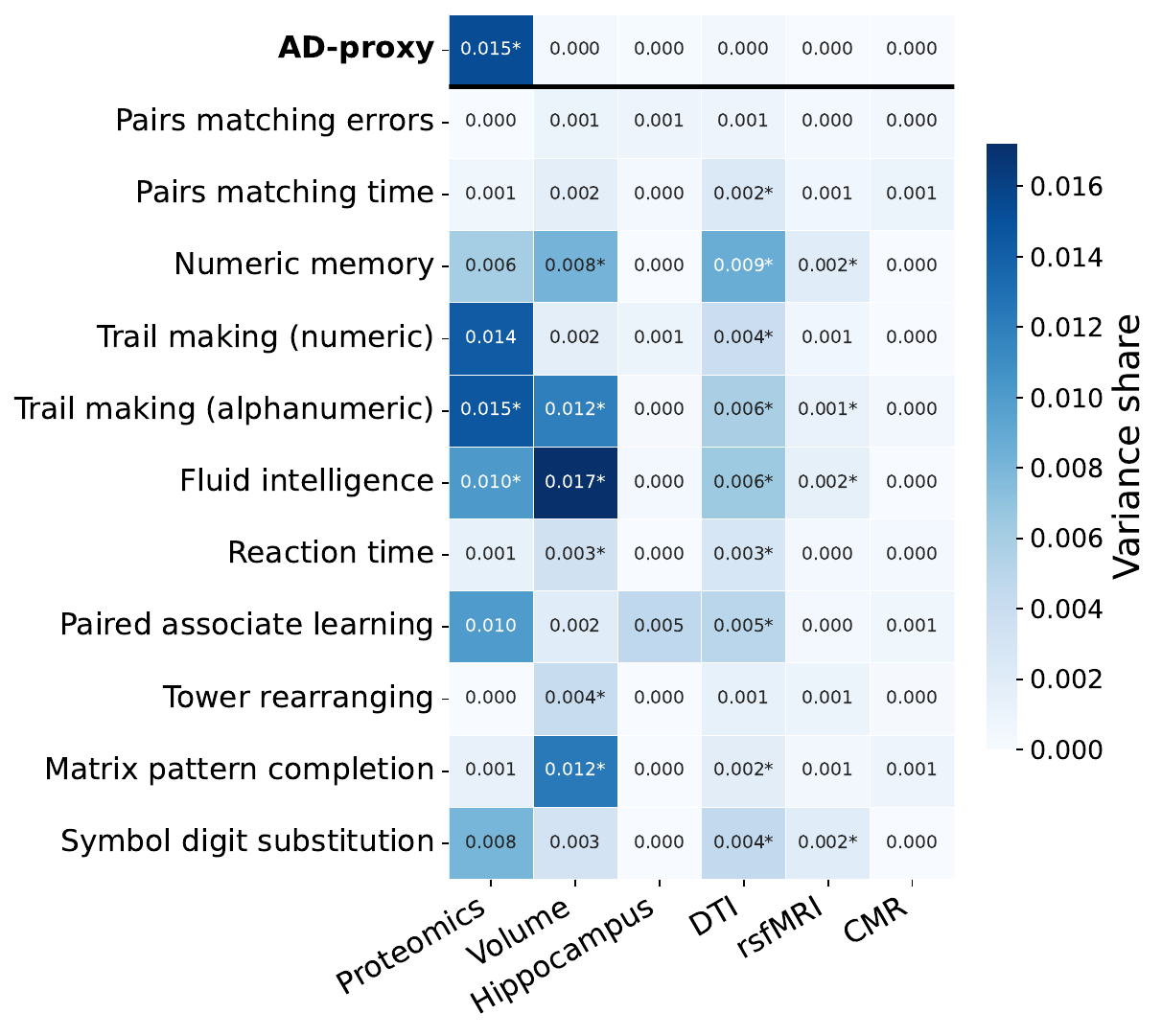}
	\end{minipage}
	\caption{{{Proportion of outcome variance explained by the multimodal biomarkers.} \textbf{(A)} Variance explained by the multimodal biomarkers alone versus the full model, for the AD-proxy and the 11 cognitive phenotypes, with $95\%$ confidence intervals truncated at zero. \textbf{(B)} Proportion of the covariate-adjusted outcome variance explained by each modality. Negative estimates are shown as zero, and $^{\ast}$ marks a share significantly above zero (one-sided test, BH $q<0.05$ across the $72$ cells).}}
	\label{fig:variance}
\end{figure}

{The fourth question asks how the explained outcome variation is distributed across the six modalities.} For each outcome, we estimate the proportions of variance explained by the biomarkers, by each modality and by the full model that also includes the covariates, using all participants {and correcting for the estimation error of the coefficients} (Section~S3 of the Supplementary Material).  The biomarkers explain $0.016$ ($95\%$ CI $0.013$--$0.020$) of the covariate-adjusted variance of the AD-proxy and $0.005$--$0.041$ across the cognitive traits, significantly above zero for every outcome except pairs matching errors and tower rearranging. The full model explains $0.043$ and $0.035$--$0.236$ of the raw outcome variance, respectively (Figure~\ref{fig:variance}(A)). For the AD-proxy, proteomics is the dominant modality, explaining $0.015$ of the covariate-adjusted variance, against $0.0004$ for volumetric imaging and at most $0.0005$ for each other imaging modality (Figure~\ref{fig:variance}(B)). For the cognitive traits, proteomics and volumetric imaging explain shares of similar size, $-0.002$--$0.015$ and $0.001$--$0.017$. Proteomics has the larger share for $4$ of the $11$ traits and volumetric imaging for pairs matching errors, pairs matching time, numeric memory, fluid intelligence, reaction time, tower rearranging and matrix pattern completion, and the volumetric share is significantly above zero for $6$ traits against $2$ for the proteomic share. The DTI share is at most $0.009$ but significant for $9$ traits, and the remaining imaging modalities contribute at most $0.002$ (rsfMRI), $0.005$ (hippocampal subfields) and $0.001$ (cardiac). Plasma proteomics thus explains the largest share of the AD-proxy variance, whereas for the cognitive traits brain volumes, diffusion metrics and plasma proteomics explain shares of similar size, and the imaging shares are significant for most traits.

\section{{Discussion}}
\label{sec-conc}

The UK Biobank analysis answers the four questions posed in Section~\ref{sec:questions}. After joint adjustment for six modalities and $21{,}002$ {lead} variants, the most significant correlates of the AD-proxy are plasma proteins, with positive associations for GFAP, NEFL and SYT1 and a negative association for VGF, and plasma APOE, the most significant marginal signal, adds little once the lead variants are adjusted for (Q1). Visual-network connectivity is associated with $5$ of the $12$ outcomes. Total gray-matter volume and auditory-network connectivity are also shared across two to four outcomes (Q2). Using all partially observed participants substantially improves discovery power. For the AD-proxy, complete-case analysis identifies $2$ significant associations, whereas DML-BM identifies $6$. DML-BM also yields additional discoveries for cognitive traits (Q3). At the modality level, plasma proteomics accounts for the largest share of explained variation for the AD-proxy, while brain volumes and diffusion metrics explain a similar share for the cognitive traits (Q4). Methodologically, we introduced DML-BM, a double machine learning framework for block-wise missing multimodal data. Every participant with at least one observed modality enters its Neyman-orthogonal estimating equation. Under the conditions of Theorem~\ref{thm:aug}, the estimator is $\sqrt{n}$-consistent and asymptotically normal, and the simulations confirm its finite-sample performance under both MCAR and MAR.

This study has several limitations. First, the $423$ features from which the analyzed $402$ are drawn were selected by a marginal screen on the same data used for inference, so the reported $q$-values do not account for that selection. Similarly, the covariate screen of Section~\ref{sec:screening} is computed once on the full sample, and this selection is not accounted for in our framework either. Second, the AD outcome is a proxy for disease liability based on family history and own diagnoses rather than a clinical assessment, which limits the clinical interpretation of the identified associations. Third, the coefficients are associations conditional on the covariates, including the lead variants, and on the other analyzed features. The causal interpretation of these associations remains uncertain due to potential unmeasured confounding and reverse causation, as markers such as NEFL and GFAP may themselves reflect preclinical neurodegeneration.

Several extensions are worth pursuing. The current framework focuses on continuous outcomes and could be extended to binary outcomes, including clinically diagnosed AD. It could also incorporate binary instrumental variables for causal inference on biomarker effects~\citep{li2026causal, fang2025multivariate}. Further directions include accommodating functional imaging exposures alongside scalar biomarkers~\citep{li2024integrative} and developing causal mediation analysis for biomarker--outcome pathways~\citep{yang2024causal}. Moreover, the current estimating equation is not fully efficient in general, and incorporating ideas from block-wise imputation \citep{robins1994estimation, xue2021integrating} is a potential direction for improving the efficiency while keeping Neyman orthogonality.

\bigskip

\if1\anon
\subsection*{Acknowledgments}
This work was supported in part by the National Institute on Aging (NIA) of the National Institutes of Health (NIH) under grants R01AG085581, RF1AG082938 and RF1AG098697 (to T.L. and H.Z.) and K01AG095286 (to T.L.), and by NIH grants R01MH136055 (to H.Z. and T.L.), OT2OD038045 and R01AR082684 (to H.Z.), and R01DE024450 and R21HD120911 (to T.L.). The funders had no role in study design, data collection and analysis, the decision to publish or the preparation of the manuscript. This research has been conducted using the UK Biobank Resource under Application Number 22783. We thank the individuals represented in the UK Biobank study for their participation and the research teams for their work in collecting, processing and disseminating these datasets for analysis.\fi

\subsection*{Disclosure Statement}
The authors have no conflicts of interest.

\subsection*{Data Availability Statement}
The data were obtained from the UK Biobank\if1\anon{ under Application Number 22783}\fi\ and are available to approved researchers upon application (\url{https://www.ukbiobank.ac.uk}). {Section~S5 of the Supplementary Material lists the software and implementation details.}
\bibliography{ref}

\clearpage
\setcounter{section}{0}
\setcounter{figure}{0}
\setcounter{table}{0}
\setcounter{equation}{0}
\setcounter{footnote}{0}
\setcounter{theorem}{0}
\setcounter{lemma}{0}
\setcounter{proposition}{0}
\setcounter{assumption}{0}
\setcounter{definition}{0}
\setcounter{corollary}{0}
\setcounter{remark}{0}
\def\theHsection{S\arabic{section}}
\def\theHfigure{S\arabic{figure}}
\def\theHtable{S\arabic{table}}
\def\theHequation{S.\arabic{equation}}
\def\theHtheorem{S\arabic{theorem}}
\def\theHlemma{S\arabic{lemma}}
\def\theHproposition{S\arabic{proposition}}
\def\theHassumption{S\arabic{assumption}}
\def\theHdefinition{S\arabic{definition}}
\def\theHcorollary{S\arabic{corollary}}
\def\theHremark{S\arabic{remark}}

\def\spacingset#1{\renewcommand{\baselinestretch}%
{#1}\small\normalsize} \spacingset{1}

\begin{center}

{\LARGE\bf Supplementary Material for\\ ``Integrative Analysis of Plasma Proteomics and Magnetic Resonance Imaging for Alzheimer's Disease and Cognitive Function''\par}

\end{center}

\bigskip
\spacingset{1.8} %

\setcounter{section}{0}
\renewcommand{\thesection}{S\arabic{section}}
\renewcommand{\thetable}{S\arabic{table}}
\renewcommand{\thefigure}{S\arabic{figure}}
\renewcommand{\theequation}{S.\arabic{equation}}
\renewcommand{\thetheorem}{S\arabic{theorem}}
\renewcommand{\thelemma}{S\arabic{lemma}}
\renewcommand{\theproposition}{S\arabic{proposition}}
\renewcommand{\theassumption}{S\arabic{assumption}}

\section{Theoretical results}\label{sec:supp-proofs}

{This section proves Theorems~1 and~2.} Throughout, the number of modalities $M$ and the modality dimensions $\{d_m\}_{m=1}^M$ are held fixed as $n\to\infty$, while the covariate dimension $s$ may diverge with $n$.

\textbf{Notation.} For a random quantity ${U}$, $\|{U}\|_{P,{\kappa}}=(\E|{U}|^{\kappa})^{1/{\kappa}}$ denotes the $L_{\kappa}(P)$ norm, with the convention that $|{U}|$ is replaced by the Euclidean norm $\|{U}\|_2$ when ${U}$ is vector-valued and by the spectral norm when ${U}$ is matrix-valued; for the nuisance parameter $\eta=(\bm{\Phi},\gamma)$ viewed as a pair of functions of $X$, $\|\gamma\|_{P,{\kappa}}:=(\E|X^\top\gamma|^{\kappa})^{1/{\kappa}}$, and the norms of $\Phi_m$ are defined in Assumption~\ref{assump:nuisance}. $\odot$ denotes the entrywise (Hadamard) product of vectors or matrices of the same size.

\subsection{Technical conditions}\label{sec:supp-statements}

{Theorem~2 also uses the following conditions.}

\begin{assumption}[Moment conditions]
	\label{assump:moment}
	Let ${\kappa}>4$ be a fixed constant and $C$ the constant of Assumption~1. The exposure residuals $\{\zeta_m\}_{m=1}^M$ and the outcome error $\xi$ admit moments of order ${\kappa}$,
	\begin{equation*}
		\max_{1\le m\le M}\|\zeta_m\|_{P,{\kappa}} + \|\xi\|_{P,{\kappa}} \le C,
	\end{equation*}
	and $\|\bm\theta^*\|_2\le C$.
\end{assumption}

\begin{assumption}[Nuisance estimation quality]
	\label{assump:nuisance}
	Let $\varepsilon_n\to 0$, $\rho_n\to 0$, and $\Delta_n\to 0$ be sequences of positive constants. For $m=1,\dots,M$ let $\|\Phi_m\|_{P_m,{\kappa}}:=(\E[\|\Phi_m^\top X_i\|_2^{\kappa}\mid I_{im}=1])^{1/{\kappa}}$ denote the norm under the distribution of $X_i$ among the participants who observe modality $m$, on which equation~(7) of the main text is fitted, and $\|\gamma\|_{P,{\kappa}}=(\E|X_i^\top\gamma|^{\kappa})^{1/{\kappa}}$ the norm under the distribution of $X_i$, on which equation~(8) of the main text is fitted. Probabilities are computed under the joint law of the sample, the fold partition and any auxiliary randomization used by the learners, the last two being independent of the data. For each fold $k$, on an event of probability at least $1-\Delta_n$ that is determined by the realized $(\widehat{\bm{\Phi}}^{(k)},\widehat{\gamma}^{(k)})$, and with the norms below taken with $(\widehat{\bm{\Phi}}^{(k)},\widehat{\gamma}^{(k)})$ held fixed:
	\begin{enumerate}
		\item[(i)]  $\|\widehat{\Phi}^{(k)}_m-\Phi^*_m\|_{P_m,{\kappa}}\le C$ and $\|\widehat{\Phi}^{(k)}_m-\Phi^*_m\|_{P_m,2}\le \varepsilon_n$ for $m=1,\dots,M$, and $\|\widehat{\gamma}^{(k)}-\gamma^*\|_{P,{\kappa}}\le C$ and $\|\widehat{\gamma}^{(k)}-\gamma^*\|_{P,2}\le \varepsilon_n$, with ${\kappa}$ the constant of Assumption~\ref{assump:moment};
		\item[(ii)]   $\max_m\|\widehat{\Phi}^{(k)}_m-\Phi^*_m\|_{P_m,2}\big(\max_{m'}\|\widehat{\Phi}^{(k)}_{m'}-\Phi^*_{m'}\|_{P_{m'},2}+\|\widehat{\gamma}^{(k)}-\gamma^*\|_{P,2}\big)\le \rho_n\,n^{-1/2}$.
	\end{enumerate}
\end{assumption}

Assumption~\ref{assump:nuisance} is the analogue of the double machine learning condition on the learned regressions \citep[Assumption~4.1]{chernozhukov_doubledebiased_2018}, a moment bound together with the product-rate requirement, imposed on each regression under the distribution of the sample on which it is fitted. 
As in \citet{chernozhukov_doubledebiased_2018}, the distribution $P$ of $W_i$ may change with $n$: Theorem~2 holds uniformly over the class $\mathcal P_n$ of distributions that satisfy Assumptions~1--4 and~\ref{assump:moment}--\ref{assump:nuisance} with constants $(c,c_0,c_1,c_\pi,C,{\kappa})$ that do not depend on $n$ and with the sequences of Assumption~\ref{assump:nuisance}, for the fixed learners of Section~3.4 of the main text and the fixed number of folds $K$, so that $s$, the population values $\bm\theta^*$ and $\eta^*$, the observation rates and the residual moments may all vary with $n$.

{Theorem~2 is proved in this uniform form, with $\widehat{\bm\theta}:=\mathbf 0$ and $\widehat V:=I_d$ whenever some $n_{mm'}=0$ or $\widehat S$ is singular, and $\widehat V^{-1/2}:=I_d$ whenever $\widehat V$ is not positive definite; these conventions apply only on events whose probability tends to zero uniformly over $\mathcal P_n$. The $o_P(1)$ terms are uniform in the sense that $\sup_{P\in\mathcal P_n}\P_P(\|\cdot\|_2>\epsilon)\to0$ for every $\epsilon>0$, and the normal approximation holds in the form
\[
\sup_{P\in\mathcal P_n}\;\sup_{t\in\mathbb{R}}\;\Big|\P_P\Big\{a^\top \widehat V^{-1/2}\sqrt n\,\big(\widehat{\bm\theta}-\bm\theta^*\big)\le t\Big\}-\Phi_{\mathcal N}(t)\Big|\;\longrightarrow\;0
\]
for every unit vector $a\in\mathbb{R}^d$, which may depend on $n$ and $P$, and likewise with $V$ in place of $\widehat V$, where $\Phi_{\mathcal N}$ is the standard normal distribution function. The proof also shows that $\lambda_{\min}(V)\ge c^2c_0/c_1^2$ and that the interval of Section~3.5 of the main text has asymptotic level $1-\alpha$ uniformly over $\mathcal P_n$.}

\subsection{Preliminaries and notation}\label{sec:supp-prelim}

In the proofs, $C$ denotes a generic positive constant that depends only on the constants of Assumptions~1--4 and~\ref{assump:moment}--\ref{assump:nuisance} (including those also written $C$ there) and on the fixed target dimensions $M$ and $d=\sum_{m=1}^M d_m$, and whose value may change from line to line; in particular it absorbs the fixed stacking factor $M$ and $d$. The lower-case constants $c,c_0,c_1,c_\pi$ retain the specific meanings assigned in the assumptions. Indicators are always indexed by modality: $I_m$ is the indicator of modality $m$, and the indicator relevant to feature $j$ is $I_{m(j)}$.

Throughout this section we drop the subject index $i$, write $\zeta=(\zeta_1^\top,\dots,\zeta_M^\top)^\top\in\mathbb{R}^{d}$, $d=\sum_{m}d_m$, and $m(j)$ for the modality containing entry $j$. The model gives
\begin{equation*}
Z=\bm\Phi^{*\top}X+\zeta,\qquad Y=X^\top\gamma^*+\zeta^\top\bm\theta^*+\xi,\qquad \gamma^*={\beta}+\bm\Phi^*\bm\theta^*.
\end{equation*}
Under Assumption~3, $I\ind(Z,Y)\mid X$, equivalently $I\ind(\zeta,\xi)\mid X$, and with the exogeneity conditions of model~(1)--(2) of the main text,
\begin{equation}\label{eq:supp-condmoments}
\E[\zeta\mid X,I]=0,\qquad \E[\xi\mid X,I,\zeta]=0,\qquad \E[Y-X^\top\gamma^*\mid X,I]=0 .
\end{equation}
Write $\pi_{m}(X)=\P(I_m=1\mid X)$, $\pi_{mm'}(X)=\P(I_m=I_{m'}=1\mid X)$, $p^*_m=\E[\pi_m(X)]$ and $p^*_{mm'}=\E[\pi_{mm'}(X)]$. Because $I\ind(\zeta,\xi)\mid X$, for every integrable $g$,
\begin{equation}\label{eq:supp-rate}
\E\big[I_{m}\,g(\zeta,\xi,X)\bigm| X\big]=\pi_{m}(X)\,\E[g\mid X],\qquad
\E\big[I_{m}I_{m'}\,g(\zeta,\xi,X)\bigm| X\big]=\pi_{mm'}(X)\,\E[g\mid X].
\end{equation}
For $m=1,\dots,M$ write $P_m$ for the conditional distribution of $X$ given $I_m=1$ and $\|f\|_{P_m,{\kappa}}:=(\E[|f(X)|^{\kappa}\mid I_m=1])^{1/{\kappa}}$, as in Assumption~\ref{assump:nuisance}, so that for every integrable $f$
\begin{equation}\label{eq:supp-Pm}
\begin{aligned}
\E[I_mf(X)]&=\E[\pi_m(X)f(X)]=p^*_m\,\E[f(X)\mid I_m=1],\\ \E[\pi_m(X)|f(X)|^{\kappa}]&=p^*_m\|f\|_{P_m,{\kappa}}^{\kappa}\le\|f\|_{P_m,{\kappa}}^{\kappa} ,
\end{aligned}
\end{equation}
and $\pi_{mm'}(X)\le\min\{\pi_m(X),\pi_{m'}(X)\}\le1$. Write $\sigma_{jk}(X):=\E[\zeta_j\zeta_k\mid X]$ for the entries of $\Sigma_\zeta(X)$. Under these exogeneity conditions and Assumption~2, with $u:=Y-X^\top\gamma^*=\zeta^\top\bm\theta^*+\xi$,
\begin{equation}\label{eq:supp-moments}
\E[\zeta_ju\mid X]=\sum_k\E[\zeta_j\zeta_k\mid X]\theta^*_k=(\bar\Sigma_\zeta\bm\theta^*)_j=b_j,\qquad \E[\zeta_j\zeta_k\mid X]=(\bar\Sigma_\zeta)_{jk},
\end{equation}
both constants. All moments below are finite by Assumptions~1 and~\ref{assump:moment}, and every rate weight $1/p^*_{mm'}$ is bounded by $1/c_\pi$ (Assumption~4).

\textbf{Uniformity.} As in Section~\ref{sec:supp-statements}, $\mathcal P_n$ denotes the set of distributions of $W$ that satisfy Assumptions~1--4 and~\ref{assump:moment}--\ref{assump:nuisance} with constants $(c,c_0,c_1,c_\pi,C,{\kappa})$ not depending on $n$ and with the sequences $(\varepsilon_n,\rho_n,\Delta_n)$ of Assumption~\ref{assump:nuisance}. A result holds uniformly over $\mathcal P_n$ if it holds along every sequence $P_n\in\mathcal P_n$; for instance $R_n=o_P(1)$ uniformly means $\sup_{P\in\mathcal P_n}\P_P(\|R_n\|>\epsilon)\to0$ for every $\epsilon>0$. The two formulations are equivalent, since if the supremum did not tend to zero a sequence $P_n\in\mathcal P_n$ violating the result along a subsequence could be chosen. Accordingly, every proof below is written for an arbitrary but fixed sequence $P_n\in\mathcal P_n$, with $\P$ and $\E$ referring to $P_n$; under $P_n$ the data $W_1,\dots,W_n$ are i.i.d., the population quantities $\bm\theta^*,\eta^*,p^*,\bar\Sigma_\zeta,b$ and $\varphi$ are those of $P_n$ and may change with $n$, and every bound depends only on the constants of the assumptions, so that nothing depends on the particular sequence.

\subsection{Proof of Theorem 1}\label{sec:supp-proof-thm1}

\begin{proof}
\textbf{Step 1: identification.} By \eqref{eq:supp-rate} and \eqref{eq:supp-moments}, $\E[I_{m(j)}\zeta_ju]=\E[\pi_{m(j)}(X)\,b_j]=p^*_{m(j)}b_j$, so $\E[\zeta_ju\mid I_{m(j)}=1]=b_j$; likewise $\E[I_{m(j)}I_{m(k)}\zeta_j\zeta_k]=p^*_{m(j)m(k)}(\bar\Sigma_\zeta)_{jk}$, so $\E[\zeta_j\zeta_k\mid I_{m(j)}=I_{m(k)}=1]=(\bar\Sigma_\zeta)_{jk}$: these are the moment equalities~(4) of the main text. Hence $\mathcal M(\bm\theta;\eta^*)=b-\bar\Sigma_\zeta\bm\theta=\bar\Sigma_\zeta(\bm\theta^*-\bm\theta)$, and $\bm\theta^*$ is the unique zero because $\lambda_{\min}(\bar\Sigma_\zeta)\ge c_0>0$ (Assumption~1). Without Assumption~2 the same computation gives $\E[I_{m(j)}\zeta_ju]=\sum_k\E[\pi_{m(j)}(X)\sigma_{jk}(X)]\theta^*_k$ and $\E[I_{m(j)}I_{m(k)}\zeta_j\zeta_k]=\E[\pi_{m(j)m(k)}(X)\sigma_{jk}(X)]$; dividing by $p^*_{m(j)}$ and $p^*_{m(j)m(k)}$ and writing $w_j(X)=\pi_{m(j)}(X)/p^*_{m(j)}$ and $v_{jk}(X)=\pi_{m(j)m(k)}(X)/p^*_{m(j)m(k)}$,
\begin{equation}\label{eq:supp-bias}
\mathcal M_j(\bm\theta^*;\eta^*)=\sum_k\E\big[\{w_j(X)-v_{jk}(X)\}\sigma_{jk}(X)\big]\theta^*_k ,
\end{equation}
which vanishes under MCAR, where $w_j\equiv v_{jk}\equiv1$, but not in general. {The terms with $m(k)=m(j)$ vanish identically, because then $\pi_{m(j)m(k)}=\pi_{m(j)}$, so that $v_{jk}=w_j$: a dependence of the within-modality second moments on $X$ does not bias the estimating equations, and only the covariances between modalities enter~\eqref{eq:supp-bias}.}

\textbf{Step 2: Neyman orthogonality.} Fix a direction $H=(H_{\bm\Phi},H_\gamma)$ as in Theorem~1(ii) and put $h_j(X)=(H_{\bm\Phi}^\top X)_j$, $h_Y(X)=X^\top H_\gamma$, $\bm\Phi_t=\bm\Phi^*+tH_{\bm\Phi}$, $\gamma_t=\gamma^*+tH_\gamma$. Then the residuals at $(\bm\Phi_t,\gamma_t)$ are $\zeta_j-th_j$ and $u-th_Y$, and
\begin{align*}
(\zeta_j-th_j)(u-th_Y)&=\zeta_ju-t\{h_ju+\zeta_jh_Y\}+t^2h_jh_Y,\\
(\zeta_j-th_j)(\zeta_k-th_k)&=\zeta_j\zeta_k-t\{h_j\zeta_k+\zeta_jh_k\}+t^2h_jh_k .
\end{align*}
Each linear term is an $X$-measurable function times a residual with conditional mean zero given $(X,I)$ by \eqref{eq:supp-condmoments}, so its conditional expectation given $I_{m(j)}=1$, or given $I_{m(j)}=I_{m(k)}=1$, is zero. Hence
\begin{equation*}
\mathcal M_j(\bm\theta^*;\eta^*+tH)=\mathcal M_j(\bm\theta^*;\eta^*)+t^2\Big\{\E[h_jh_Y\mid I_{m(j)}=1]-\sum_k\theta^*_k\,\E[h_jh_k\mid I_{m(j)}=I_{m(k)}=1]\Big\},
\end{equation*}
a quadratic polynomial in $t$ whose coefficients are finite by Assumptions~1 and~4 and the Cauchy--Schwarz inequality, since each $h_j$ is square-integrable under $P_{m(j)}$, $h_Y$ under $P$ and hence, by Assumption~4, under every $P_m$, and $\pi_{m(j)m(k)}\le(\pi_{m(j)}\pi_{m(k)})^{1/2}$. It is twice continuously differentiable and its derivative at $t=0$ is zero.
\end{proof}

\subsection{Residual substitution}\label{sec:supp-sigma}

\begin{lemma}\label{lem:sigma-rate}
Under Assumptions~1--4 and~\ref{assump:moment}--\ref{assump:nuisance}, uniformly over $\mathcal P_n$, $\sqrt n\,\|\widehat b-\widetilde b\|=o_P(1)$ and $\sqrt n\,\|\widehat S-\widetilde S\|=o_P(1)$, where $\widetilde b$ and $\widetilde S$ are the moments $\widehat b$ and $\widehat S$ of equation~(6) of the main text evaluated at the true residuals $\zeta_i$ and $u_i=Y_i-X_i^\top\gamma^*$, all four being set to zero on the event that some $n_{mm'}=0$, whose probability is at most $M^2/(c_\pi^2n)$ (Step~2 below).
\end{lemma}

\begin{proof}
\textbf{Step 1: decomposition.} Write $\widehat\zeta_{ij}=\zeta_{ij}-\delta_{ij}$ and $\widehat u_i=u_i-\delta_i$ with $\delta_{ij}:=\{(\widehat{\bm\Phi}^{(k(i))}-\bm\Phi^*)^\top X_i\}_j$ and $\delta_i:=X_i^\top(\widehat\gamma^{(k(i))}-\gamma^*)$. Then
\begin{equation*}
\widehat\zeta_{ij}\widehat u_i-\zeta_{ij}u_i=-\delta_{ij}u_i-\zeta_{ij}\delta_i+\delta_{ij}\delta_i,\qquad
\widehat\zeta_{ij}\widehat\zeta_{il}-\zeta_{ij}\zeta_{il}=-\delta_{ij}\zeta_{il}-\zeta_{ij}\delta_{il}+\delta_{ij}\delta_{il},
\end{equation*}
and therefore
\begin{equation*}
\begin{aligned}
\widehat b_j-\widetilde b_j&=\frac{n}{n_{m(j)}}\cdot\frac1n\sum_{i=1}^nI_{i,m(j)}\big(-\delta_{ij}u_i-\zeta_{ij}\delta_i+\delta_{ij}\delta_i\big),\\
\widehat S_{jl}-\widetilde S_{jl}&=\frac{n}{n_{m(j)m(l)}}\cdot\frac1n\sum_{i=1}^nI_{i,m(j)}I_{i,m(l)}\big(-\delta_{ij}\zeta_{il}-\zeta_{ij}\delta_{il}+\delta_{ij}\delta_{il}\big).
\end{aligned}
\end{equation*}

\textbf{Step 2: denominators.} $n_{mm'}=\sum_iI_{im}I_{im'}$ is Binomial$(n,p^*_{mm'})$, so $\operatorname{Var}(n_{mm'}/n)\le1/(4n)$ and Chebyshev's inequality gives $\P(n_{mm'}<c_\pi n/2)\le\P(|n_{mm'}/n-p^*_{mm'}|>c_\pi/2)\le1/(c_\pi^2n)$ by Assumption~4. Hence, with probability at least $1-M^2/(c_\pi^2n)$, every factor $n/n_{m(j)}$ and $n/n_{m(j)m(l)}$ above is at most $2/c_\pi$, and it suffices to show that
\begin{equation*}
T_n:=\frac1n\sum_{i=1}^nI_{i,m(j)}\tau_i=o_P(n^{-1/2})
\end{equation*}
for each of the six products $\tau_i\in\{\delta_{ij}u_i,\ \zeta_{ij}\delta_i,\ \delta_{ij}\delta_i,\ \delta_{ij}\zeta_{il},\ \zeta_{ij}\delta_{il},\ \delta_{ij}\delta_{il}\}$ (with $I_{i,m(j)}I_{i,m(l)}$ in place of $I_{i,m(j)}$ for the last three).

\textbf{Step 3: conditioning on the auxiliary folds.} Fix a fold $k$ and write $T_{n,k}:=n^{-1}\sum_{i\in J_k}I_{i,m(j)}\tau_i$, so that $T_n=\sum_{k=1}^KT_{n,k}$ with $K$ fixed. Let $\mathcal G_k$ be the $\sigma$-field generated by $\{W_i:i\notin J_k\}$, by the fold partition and by any auxiliary randomization of the learners, both independent of the data; $(\widehat{\bm\Phi}^{(k)},\widehat\gamma^{(k)})$ is $\mathcal G_k$-measurable and, conditionally on $\mathcal G_k$, the nuisances $\widehat{\bm\Phi}^{(k)},\widehat\gamma^{(k)}$ are fixed, so for $i\in J_k$ the quantities $\delta_{ij}=\delta_j(X_i)$ and $\delta_i=\delta(X_i)$ are fixed functions of $X_i$, while $(W_i)_{i\in J_k}$ are i.i.d.\ from $P_n$. Let $E_k$ be the event of Assumption~\ref{assump:nuisance} for fold $k$; it is determined by the realized $(\widehat{\bm\Phi}^{(k)},\widehat\gamma^{(k)})$, so $E_k\in\mathcal G_k$, $\P(E_k)\ge1-\Delta_n$, and the bounds of Assumption~\ref{assump:nuisance} hold for the fixed functions $\delta_j,\delta$ on $E_k$. For any real random variable $T$ and $t>0$, the law of total probability gives
\begin{equation}\label{eq:supp-fold}
\P(|T|>t)\le\E\big[\P(|T|>t\mid\mathcal G_k)\mathbf 1_{E_k}\big]+\Delta_n ,
\end{equation}
so that a conditional bound valid on $E_k$ transfers to the unconditional probability up to $\Delta_n\to0$ \citep[cf.\ Lemma~6.1]{chernozhukov_doubledebiased_2018}.

\textbf{Step 4: quadratic terms.} For $\tau_i=\delta_{ij}\delta_i$, on $E_k$, by \eqref{eq:supp-Pm}, the Cauchy--Schwarz inequality, $\pi_{m(j)}\le1$ and Assumption~\ref{assump:nuisance}(ii),
\begin{equation*}
\begin{aligned}
\E\big[|T_{n,k}|\bigm|\mathcal G_k\big]&\le\frac1n\sum_{i\in J_k}\E\big[I_{i,m(j)}|\delta_j(X_i)\delta(X_i)|\bigm|\mathcal G_k\big]=\frac{|J_k|}{n}\,\E\big[\pi_{m(j)}(X)|\delta_j(X)\delta(X)|\big]\\&\le\|\delta_j\|_{P_{m(j)},2}\|\delta\|_{P,2}\le\rho_nn^{-1/2}.
\end{aligned}
\end{equation*}
Markov's inequality gives $\P(|T_{n,k}|>tn^{-1/2}\mid\mathcal G_k)\le\rho_n/t$ on $E_k$, and \eqref{eq:supp-fold} gives $\P(|T_{n,k}|>tn^{-1/2})\le\rho_n/t+\Delta_n\to0$ for every $t>0$, that is, $T_{n,k}=o_P(n^{-1/2})$. The term $\delta_{ij}\delta_{il}$, which carries $I_{i,m(j)}I_{i,m(l)}$, is handled in the same way: since $\pi_{m(j)m(l)}\le\min\{\pi_{m(j)},\pi_{m(l)}\}\le(\pi_{m(j)}\pi_{m(l)})^{1/2}$, Assumption~\ref{assump:nuisance}(ii) gives
\begin{equation*}
\begin{aligned}
\E[\pi_{m(j)m(l)}(X)|\delta_j(X)\delta_l(X)|]&\le\{\E[\pi_{m(j)}(X)\delta_j(X)^2]\}^{1/2}\{\E[\pi_{m(l)}(X)\delta_l(X)^2]\}^{1/2}\\&\le\|\delta_j\|_{P_{m(j)},2}\|\delta_l\|_{P_{m(l)},2}\le\rho_nn^{-1/2}.
\end{aligned}
\end{equation*} The dependence between the indicators and the covariates enters only through $\pi_{m(j)}(X)\le1$ and $\pi_{m(j)m(l)}(X)\le1$.

\textbf{Step 5: linear terms.} For $\tau_i=\delta_{ij}u_i$, conditionally on $\mathcal G_k$ the summands $I_{i,m(j)}\delta_j(X_i)u_i$, $i\in J_k$, are independent with
\begin{equation*}
\E\big[I_{i,m(j)}\delta_j(X_i)u_i\bigm|\mathcal G_k\big]=\E\big[\delta_j(X_i)\,I_{i,m(j)}\,\E[u_i\mid X_i,I_i]\bigm|\mathcal G_k\big]=0
\end{equation*}
by \eqref{eq:supp-condmoments}, and, by \eqref{eq:supp-rate} with $g=u^2$ and \eqref{eq:supp-Pm}, with conditional second moment
\begin{equation*}
\begin{aligned}
\E\big[I_{i,m(j)}\delta_j(X_i)^2u_i^2\bigm|\mathcal G_k\big]&=\E\big[\delta_j(X)^2\,\pi_{m(j)}(X)\,\E[u^2\mid X]\big]\\&\le C\,\E\big[\pi_{m(j)}(X)\delta_j(X)^2\big]\le C\|\delta_j\|_{P_{m(j)},2}^2\le C\varepsilon_n^2
\end{aligned}
\end{equation*}
on $E_k$ by Assumption~\ref{assump:nuisance}(i), where $\E[u^2\mid X]=\bm\theta^{*\top}\Sigma_\zeta(X)\bm\theta^*+\E[\xi^2\mid X]\le c_1\|\bm\theta^*\|_2^2+C^2\le C$ by Assumptions~1 and~\ref{assump:moment}, the cross term vanishing by \eqref{eq:supp-condmoments}. Chebyshev's inequality then gives, on $E_k$,
\begin{equation*}
\P\big(|T_{n,k}|>tn^{-1/2}\bigm|\mathcal G_k\big)\le\frac{n}{t^2}\cdot\frac{1}{n^2}\sum_{i\in J_k}\E\big[I_{i,m(j)}\delta_j(X_i)^2u_i^2\bigm|\mathcal G_k\big]\le\frac{C\varepsilon_n^{2}}{t^2},
\end{equation*}
and \eqref{eq:supp-fold} turns this into $\P(|T_{n,k}|>tn^{-1/2})\le C\varepsilon_n^{2}/t^2+\Delta_n\to0$. The terms $\zeta_{ij}\delta_i$, $\delta_{ij}\zeta_{il}$ and $\zeta_{ij}\delta_{il}$ are handled identically, using $\E[\zeta_i\mid X_i,I_i]=0$ from \eqref{eq:supp-condmoments} for the conditional mean and $\E[\zeta_j^2\mid X]=\sigma_{jj}(X)\le c_1$ (Assumption~1) for the second moment: $\E[I_{i,m(j)}\zeta_{ij}^2\delta(X_i)^2\mid\mathcal G_k]=\E[\delta(X)^2\pi_{m(j)}(X)\sigma_{jj}(X)]\le c_1\|\delta\|_{P,2}^2$, $\E[I_{i,m(j)}I_{i,m(l)}\delta_j(X_i)^2\zeta_{il}^2\mid\mathcal G_k]\le c_1\E[\pi_{m(j)}(X)\delta_j(X)^2]\le c_1\|\delta_j\|_{P_{m(j)},2}^2$ and $\E[I_{i,m(j)}I_{i,m(l)}\zeta_{ij}^2\delta_l(X_i)^2\mid\mathcal G_k]\le c_1\|\delta_l\|_{P_{m(l)},2}^2$, since $\pi_{m(j)m(l)}\le\min\{\pi_{m(j)},\pi_{m(l)}\}$. As in Step~4, the indicators enter only through the conditional observation probabilities, which multiply conditional means that vanish and conditional second moments that are bounded; Assumption~3 is used for \eqref{eq:supp-condmoments} and \eqref{eq:supp-rate}, and nothing beyond it is required of the dependence between $I_i$ and $X_i$.

\textbf{Step 6: conclusion.} Summing over the $K$ folds, the six products and the $d$ (respectively $d^2$) coordinates, all fixed in number, each of the six terms $\sqrt nT_n$ is $o_P(1)$, so by Step~1 $\sqrt n(\widehat b_j-\widetilde b_j)=(n/n_{m(j)})\times o_P(1)=o_P(1)$, and likewise $\sqrt n(\widehat S_{jl}-\widetilde S_{jl})=o_P(1)$. Every bound depends only on the constants of the assumptions and on $(\varepsilon_n,\rho_n,\Delta_n)$, so the lemma holds uniformly over $\mathcal P_n$.
\end{proof}

\subsection{Proof of Theorem 2}\label{sec:supp-proof-thm2main}

\begin{proof}
Fix an arbitrary sequence $P_n\in\mathcal P_n$ as in Section~\ref{sec:supp-prelim}; all probabilities and expectations are under $P_n$, and $C$ depends only on the constants of the assumptions.

\textbf{(a) Observation counts.} For $m\le m'$, $n_{mm'}=\sum_iI_{im}I_{im'}$ is Binomial$(n,p^*_{mm'})$, so $\E[n_{mm'}/n]=p^*_{mm'}$ and $\operatorname{Var}(n_{mm'}/n)\le1/(4n)$. By Chebyshev's inequality,
\begin{equation*}
\P\big(|n_{mm'}/n-p^*_{mm'}|>c_\pi/2\big)\le\frac{1}{c_\pi^2n},\qquad \sqrt n\,(n_{mm'}/n-p^*_{mm'})=O_P(1).
\end{equation*}
On the event $\mathcal A_n:=\{|n_{mm'}/n-p^*_{mm'}|\le c_\pi/2\ \text{for all }m\le m'\}$, whose probability is at least $1-M^2/(c_\pi^2n)$ by Assumption~4, every count satisfies $n_{mm'}\ge c_\pi n/2$, and
\begin{equation}\label{eq:supp-ratio}
\Big|\frac{n}{n_{mm'}}-\frac{1}{p^*_{mm'}}\Big|=\frac{|p^*_{mm'}-n_{mm'}/n|}{p^*_{mm'}\,(n_{mm'}/n)}\le\frac{2}{c_\pi^2}\Big|\frac{n_{mm'}}{n}-p^*_{mm'}\Big|=O_P(n^{-1/2}).
\end{equation}

\textbf{(b) Ratio expansion of the true-residual moments.} Let $\widetilde b,\widetilde S$ be as in Lemma~\ref{lem:sigma-rate} and recall $b=\bar\Sigma_\zeta\bm\theta^*$ from \eqref{eq:supp-moments}. Since $\sum_iI_{i,m(j)}b_j=n_{m(j)}b_j$ and $\sum_iI_{i,m(j)}I_{i,m(k)}(\bar\Sigma_\zeta)_{jk}=n_{m(j)m(k)}(\bar\Sigma_\zeta)_{jk}$, the identities
\begin{equation*}
\begin{aligned}
\widetilde b_j-b_j&=\frac{n}{n_{m(j)}}\cdot\frac1n\sum_{i=1}^nI_{i,m(j)}(\zeta_{ij}u_i-b_j),\\
\widetilde S_{jk}-(\bar\Sigma_\zeta)_{jk}&=\frac{n}{n_{m(j)m(k)}}\cdot\frac1n\sum_{i=1}^nI_{i,m(j)}I_{i,m(k)}\{\zeta_{ij}\zeta_{ik}-(\bar\Sigma_\zeta)_{jk}\}
\end{aligned}
\end{equation*}
hold exactly. Define
\begin{equation*}
A_{nj}:=\frac{1}{\sqrt n}\sum_{i=1}^nI_{i,m(j)}(\zeta_{ij}u_i-b_j),\qquad
B_{njk}:=\frac{1}{\sqrt n}\sum_{i=1}^nI_{i,m(j)}I_{i,m(k)}\{\zeta_{ij}\zeta_{ik}-(\bar\Sigma_\zeta)_{jk}\}.
\end{equation*}
Their summands are i.i.d.\ with mean zero, because $\E[I_{m(j)}\zeta_ju]=p^*_{m(j)}b_j$ and $\E[I_{m(j)}I_{m(k)}\zeta_j\zeta_k]=p^*_{m(j)m(k)}(\bar\Sigma_\zeta)_{jk}$ by Step~1 of the proof of Theorem~1, and their variances are at most $\E[(\zeta_ju)^2]\le\|\zeta_j\|_{P,4}^2\|u\|_{P,4}^2\le C$ and $\E[(\zeta_j\zeta_k)^2]\le\|\zeta_j\|_{P,4}^2\|\zeta_k\|_{P,4}^2\le C$ by the Cauchy--Schwarz inequality and Assumption~\ref{assump:moment} (with $\|u\|_{P,4}\le\|\zeta\|_{P,4}\|\bm\theta^*\|_2+\|\xi\|_{P,4}\le C$). Hence $A_{nj}=O_P(1)$ and $B_{njk}=O_P(1)$ by Chebyshev's inequality, and \eqref{eq:supp-ratio} gives
\begin{equation}\label{eq:supp-expansion}
\begin{aligned}
\sqrt n(\widetilde b_j-b_j)&=\frac{A_{nj}}{p^*_{m(j)}}+A_{nj}\Big(\frac{n}{n_{m(j)}}-\frac{1}{p^*_{m(j)}}\Big)=\frac{A_{nj}}{p^*_{m(j)}}+O_P(n^{-1/2}),\\
\sqrt n\{\widetilde S_{jk}-(\bar\Sigma_\zeta)_{jk}\}&=\frac{B_{njk}}{p^*_{m(j)m(k)}}+B_{njk}\Big(\frac{n}{n_{m(j)m(k)}}-\frac{1}{p^*_{m(j)m(k)}}\Big)=\frac{B_{njk}}{p^*_{m(j)m(k)}}+O_P(n^{-1/2}).
\end{aligned}
\end{equation}

\textbf{(c) Estimated residuals.} By Lemma~\ref{lem:sigma-rate} and \eqref{eq:supp-expansion},
\begin{equation}\label{eq:supp-expansion-hat}
\sqrt n(\widehat b_j-b_j)=\frac{A_{nj}}{p^*_{m(j)}}+o_P(1),\qquad \sqrt n\{\widehat S_{jk}-(\bar\Sigma_\zeta)_{jk}\}=\frac{B_{njk}}{p^*_{m(j)m(k)}}+o_P(1),
\end{equation}
so that $\widehat b-b=O_P(n^{-1/2})$ and, $d$ being fixed, $\|\widehat S-\bar\Sigma_\zeta\|=O_P(n^{-1/2})$ in the Frobenius and hence in the spectral norm.

\textbf{(d) Invertibility of $\widehat S$.} The matrix $\widehat S$ is symmetric, since $n_{mm'}=n_{m'm}$. By Weyl's inequality and Assumption~1, $\lambda_{\min}(\widehat S)\ge\lambda_{\min}(\bar\Sigma_\zeta)-\|\widehat S-\bar\Sigma_\zeta\|\ge c_0-\|\widehat S-\bar\Sigma_\zeta\|$. On the event $\mathcal B_n:=\mathcal A_n\cap\{\|\widehat S-\bar\Sigma_\zeta\|\le c_0/2\}$, on which $\widehat S$ is defined and whose probability tends to one by (a) and (c), $\widehat S$ is therefore invertible with $\|\widehat S^{-1}\|\le2/c_0$, and
\begin{equation}\label{eq:supp-inverse}
\widehat S^{-1}-\bar\Sigma_\zeta^{-1}=\widehat S^{-1}(\bar\Sigma_\zeta-\widehat S)\bar\Sigma_\zeta^{-1},\qquad
\|\widehat S^{-1}-\bar\Sigma_\zeta^{-1}\|\le\frac{2}{c_0^2}\,\|\widehat S-\bar\Sigma_\zeta\|=O_P(n^{-1/2}).
\end{equation}
The events $\{\text{some }n_{mm'}=0\}\subset\mathcal A_n^c$ and $\{\widehat S\text{ singular}\}\subset\mathcal B_n^c$ on which the convention $\widehat{\bm\theta}:=\mathbf 0$ of Section~\ref{sec:supp-statements} applies have probability at most $M^2/(c_\pi^2n)+\P(\mathcal B_n^c)\to0$ uniformly over $\mathcal P_n$, so the convention affects the estimator only on an event of vanishing probability; the same holds for the convention on $\widehat V$ in (i) below.

\textbf{(e) Asymptotic linearity.} On $\mathcal B_n$, from $\widehat S\widehat{\bm\theta}=\widehat b$ and $b=\bar\Sigma_\zeta\bm\theta^*$,
\begin{equation*}
\widehat{\bm\theta}-\bm\theta^*=\widehat S^{-1}\big(\widehat b-\widehat S\bm\theta^*\big)=\widehat S^{-1}\big\{(\widehat b-b)-(\widehat S-\bar\Sigma_\zeta)\bm\theta^*\big\}.
\end{equation*}
Put $G_n:=\sqrt n\{(\widehat b-b)-(\widehat S-\bar\Sigma_\zeta)\bm\theta^*\}$. By \eqref{eq:supp-expansion-hat},
\begin{equation*}
\begin{aligned}
G_{nj}&=\frac{A_{nj}}{p^*_{m(j)}}-\sum_{k=1}^d\frac{B_{njk}}{p^*_{m(j)m(k)}}\theta^*_k+o_P(1)\\&=\frac{1}{\sqrt n}\sum_{i=1}^n\Big[\frac{I_{i,m(j)}}{p^*_{m(j)}}(\zeta_{ij}u_i-b_j)-\sum_{k=1}^d\frac{I_{i,m(j)}I_{i,m(k)}}{p^*_{m(j)m(k)}}\{\zeta_{ij}\zeta_{ik}-(\bar\Sigma_\zeta)_{jk}\}\theta^*_k\Big]+o_P(1)\\&=\frac{1}{\sqrt n}\sum_{i=1}^n\varphi_j(W_i)+o_P(1),
\end{aligned}
\end{equation*}
with $\varphi$ as in Section~3.5 of the main text, and $G_n=O_P(1)$. Hence
\begin{equation}\label{eq:supp-linear}
\begin{aligned}
\sqrt n(\widehat{\bm\theta}-\bm\theta^*)&=\bar\Sigma_\zeta^{-1}G_n+(\widehat S^{-1}-\bar\Sigma_\zeta^{-1})G_n\\&=\bar\Sigma_\zeta^{-1}\frac{1}{\sqrt n}\sum_{i=1}^n\varphi(W_i)+R_n,\qquad R_n=o_P(1),
\end{aligned}
\end{equation}
where $\|(\widehat S^{-1}-\bar\Sigma_\zeta^{-1})G_n\|=O_P(n^{-1/2})$ by \eqref{eq:supp-inverse} and $\|\bar\Sigma_\zeta^{-1}\|\le1/c_0$. Every bound depends only on the constants of the assumptions and on $(\varepsilon_n,\rho_n,\Delta_n)$, so $R_n=o_P(1)$ uniformly over $\mathcal P_n$.

\textbf{(f) Moments of the influence function.} Each coordinate $\varphi_j$ is a sum of $d+1$ terms, each a weight of absolute value at most $1/c_\pi$ times $\zeta_ju-b_j$ or times $\{\zeta_j\zeta_k-(\bar\Sigma_\zeta)_{jk}\}\theta^*_k$. Put $\delta_{\kappa}:=\min\{1,\,{\kappa}/2-2\}>0$, so that $4+2\delta_{\kappa}\le {\kappa}$. By Minkowski's and H\"older's inequalities, $\|\zeta_ju\|_{P,2+\delta_{\kappa}}\le\|\zeta_j\|_{P,4+2\delta_{\kappa}}\|u\|_{P,4+2\delta_{\kappa}}\le C$ and $\|\zeta_j\zeta_k\|_{P,2+\delta_{\kappa}}\le C$, while $|b_j|\le\|\zeta_j\|_{P,2}\|u\|_{P,2}\le C$, $|(\bar\Sigma_\zeta)_{jk}|\le c_1$ and $\|\bm\theta^*\|_2\le C$. Hence
\begin{equation}\label{eq:supp-phimoments}
\E[\varphi(W)]=\mathbf 0,\qquad \E\|\varphi(W)\|_2^{2+\delta_{\kappa}}\le C .
\end{equation}

\textbf{(g) Nondegeneracy.} Write $u=\zeta^\top\bm\theta^*+\xi$ and $D_j:=I_{m(j)}/p^*_{m(j)}$. Then $\varphi=\varphi_0+(D\odot\zeta)\xi$, where $\varphi_0$ is a function of $(X,I,\zeta)$ only. Under Assumption~3, $I\ind(\zeta,\xi)\mid X$ implies $I\ind\xi\mid(X,\zeta)$, so $\E[\xi\mid X,I,\zeta]=\E[\xi\mid X,\zeta]=\E[\xi\mid X,Z]=0$ and $\E[\xi^2\mid X,I,\zeta]=\E[\xi^2\mid X,Z]\ge c^2$ by Assumption~1, $Z$ being a function of $(X,\zeta)$. The cross term $\E[\varphi_0\xi(D\odot\zeta)^\top]=\E[\varphi_0(D\odot\zeta)^\top\E[\xi\mid X,I,\zeta]]$ vanishes, so
\begin{equation*}
\begin{aligned}
\Omega:=\operatorname{Var}(\varphi)&=\E[\varphi_0\varphi_0^\top]+\E\big[(D\odot\zeta)(D\odot\zeta)^\top\E[\xi^2\mid X,I,\zeta]\big]\\&\succeq c^2\,\E\big[(D\odot\zeta)(D\odot\zeta)^\top\big]=c^2\,\E[DD^\top]\odot\bar\Sigma_\zeta ,
\end{aligned}
\end{equation*}
the last equality because $\E[D_jD_k\zeta_j\zeta_k]=\E[D_jD_k\,\E[\zeta_j\zeta_k\mid X,I]]=(\bar\Sigma_\zeta)_{jk}\E[D_jD_k]$ by \eqref{eq:supp-rate} and Assumption~2. Both $\E[DD^\top]$ and $\bar\Sigma_\zeta-c_0I_d$ are positive semidefinite, so their Hadamard product is positive semidefinite by the Schur product theorem \citep[Theorem~7.5.3]{horn2013matrix}; since $\E[DD^\top]\odot c_0I_d=c_0\operatorname{diag}(\E[D_1^2],\dots,\E[D_d^2])$ and $\E[D_j^2]=1/p^*_{m(j)}\ge1$, this gives $\E[DD^\top]\odot\bar\Sigma_\zeta\succeq c_0\operatorname{diag}(\E[D_1^2],\dots,\E[D_d^2])\succeq c_0I_d$. Hence $\Omega\succeq c^2c_0I_d$; also $\|\Omega\|\le\E\|\varphi\|_2^2\le C$ by \eqref{eq:supp-phimoments}. Consequently $V=\bar\Sigma_\zeta^{-1}\Omega\bar\Sigma_\zeta^{-1}$ satisfies $\lambda_{\min}(V)\ge c^2c_0\lambda_{\min}(\bar\Sigma_\zeta^{-1})^2=c^2c_0/\lambda_{\max}(\bar\Sigma_\zeta)^2\ge c^2c_0/c_1^2$ and $\|V\|\le C/c_0^2$, the bound on $\lambda_{\min}(V)$ stated in Section~\ref{sec:supp-statements}.

\textbf{(h) Central limit theorem.} Let $a\in\mathbb R^d$ be a unit vector, possibly depending on $n$ and $P_n$, and put $\nu_i:=a^\top V^{-1/2}\bar\Sigma_\zeta^{-1}\varphi(W_i)$. The $\nu_i$ are i.i.d.\ with $\E[\nu_i]=0$,
\begin{equation*}
\operatorname{Var}(\nu_i)=a^\top V^{-1/2}\bar\Sigma_\zeta^{-1}\Omega\bar\Sigma_\zeta^{-1}V^{-1/2}a=a^\top V^{-1/2}VV^{-1/2}a=1,
\end{equation*}
and $\E|\nu_i|^{2+\delta_{\kappa}}\le\|V^{-1/2}\|^{2+\delta_{\kappa}}\|\bar\Sigma_\zeta^{-1}\|^{2+\delta_{\kappa}}\E\|\varphi\|_2^{2+\delta_{\kappa}}\le C$ by (f) and (g). The Lyapunov ratio is $\sum_{i\le n}\E|\nu_i|^{2+\delta_{\kappa}}/(\sum_{i\le n}\operatorname{Var}\nu_i)^{1+\delta_{\kappa}/2}=n^{-\delta_{\kappa}/2}\E|\nu_1|^{2+\delta_{\kappa}}\le Cn^{-\delta_{\kappa}/2}\to0$, so Lyapunov's central limit theorem for triangular arrays \citep[Theorem~27.3]{billingsley1995probability} gives $n^{-1/2}\sum_{i=1}^n\nu_i\to_dN(0,1)$. By \eqref{eq:supp-linear},
\begin{equation*}
a^\top V^{-1/2}\sqrt n(\widehat{\bm\theta}-\bm\theta^*)=\frac{1}{\sqrt n}\sum_{i=1}^n\nu_i+a^\top V^{-1/2}R_n,\quad |a^\top V^{-1/2}R_n|\le\frac{c_1}{c\sqrt{c_0}}\|R_n\|=o_P(1),
\end{equation*}
so Slutsky's lemma gives $a^\top V^{-1/2}\sqrt n(\widehat{\bm\theta}-\bm\theta^*)\to_dN(0,1)$; the limit distribution function being continuous, the convergence of distribution functions is uniform in $t$ (P\'olya's theorem). The sequence $P_n$ was arbitrary, so the convergence holds uniformly over $\mathcal P_n$ (Section~\ref{sec:supp-prelim}).

\textbf{(i) Variance estimation.} Write $\varphi_i:=\varphi(W_i)$, $\widehat\Omega:=n^{-1}\sum_i\widehat\varphi_i\widehat\varphi_i^\top$ and $\widetilde\Omega:=n^{-1}\sum_i\varphi_i\varphi_i^\top$.

\emph{Step 1: $\widetilde\Omega-\Omega=o_P(1)$.} The summands $\varphi_i\varphi_i^\top-\Omega$ are i.i.d.\ with mean zero and $\E\|\varphi_i\varphi_i^\top\|^{1+\delta_{\kappa}/2}=\E\|\varphi_i\|_2^{2+\delta_{\kappa}}\le C$ by \eqref{eq:supp-phimoments}. Applying the von Bahr--Esseen inequality \citep{vonbahr1965inequalities} entrywise, with exponent $r=1+\delta_{\kappa}/2\in(1,2]$, $\E|\widetilde\Omega_{jk}-\Omega_{jk}|^{r}\le2n^{1-r}\,\E|\varphi_j\varphi_k-\Omega_{jk}|^{r}\le Cn^{-\delta_{\kappa}/2}$, so $\widetilde\Omega-\Omega=o_P(1)$ by Markov's inequality, $d$ being fixed.

\emph{Step 2: decomposition of $\widehat\varphi_i-\varphi_i$.} From equation~(9) of the main text and the definition of $\varphi$, the $j$th coordinate of $\widehat\varphi_i-\varphi_i$ equals $T^{(1)}_{ij}+T^{(2)}_{ij}+T^{(3)}_{ij}+T^{(4)}_{ij}$ with
\begin{align*}
T^{(1)}_{ij}&=\frac{I_{i,m(j)}}{\widehat p_{m(j)}}\big(\widehat\zeta_{ij}\widehat u_i-\zeta_{ij}u_i\big)-\sum_{k}\frac{I_{i,m(j)}I_{i,m(k)}}{\widehat p_{m(j)m(k)}}\big(\widehat\zeta_{ij}\widehat\zeta_{ik}-\zeta_{ij}\zeta_{ik}\big)\widehat\theta_k,\\
T^{(2)}_{ij}&=I_{i,m(j)}\Big(\frac{1}{\widehat p_{m(j)}}-\frac{1}{p^*_{m(j)}}\Big)(\zeta_{ij}u_i-b_j)\\&\qquad-\sum_{k}I_{i,m(j)}I_{i,m(k)}\Big(\frac{1}{\widehat p_{m(j)m(k)}}-\frac{1}{p^*_{m(j)m(k)}}\Big)\{\zeta_{ij}\zeta_{ik}-(\bar\Sigma_\zeta)_{jk}\}\theta^*_k,\\
T^{(3)}_{ij}&=-\frac{I_{i,m(j)}}{\widehat p_{m(j)}}\big(\widehat b_j-b_j\big)+\sum_{k}\frac{I_{i,m(j)}I_{i,m(k)}}{\widehat p_{m(j)m(k)}}\big\{\widehat S_{jk}-(\bar\Sigma_\zeta)_{jk}\big\}\widehat\theta_k,\\
T^{(4)}_{ij}&=-\sum_{k}\frac{I_{i,m(j)}I_{i,m(k)}}{\widehat p_{m(j)m(k)}}\{\zeta_{ij}\zeta_{ik}-(\bar\Sigma_\zeta)_{jk}\}\big(\widehat\theta_k-\theta^*_k\big),
\end{align*}
as one verifies by adding and subtracting, in the first term, $(I_{i,m(j)}/\widehat p_{m(j)})(\zeta_{ij}u_i-b_j)$ and, in each summand of the sum, $(I_{i,m(j)}I_{i,m(k)}/\widehat p_{m(j)m(k)})\{\zeta_{ij}\zeta_{ik}-(\bar\Sigma_\zeta)_{jk}\}\widehat\theta_k$. On $\mathcal A_n\cap\mathcal B_n$ every weight $I_{i,m(j)}/\widehat p_{m(j)}$ and $I_{i,m(j)}I_{i,m(k)}/\widehat p_{m(j)m(k)}$ is at most $2/c_\pi$, and $\|\widehat{\bm\theta}\|_2\le\|\bm\theta^*\|_2+\|\widehat{\bm\theta}-\bm\theta^*\|_2\le C$ with probability tending to one by (e).

\emph{Step 3: $n^{-1}\sum_i\|T^{(r)}_i\|_2^2=o_P(1)$ for $r=1,2,3,4$.} For $r=1$, by the identities of Step~1 of Lemma~\ref{lem:sigma-rate}, $(\widehat\zeta_{ij}\widehat u_i-\zeta_{ij}u_i)^2\le3(\delta_{ij}^2u_i^2+\zeta_{ij}^2\delta_i^2+\delta_{ij}^2\delta_i^2)$ and $(\widehat\zeta_{ij}\widehat\zeta_{il}-\zeta_{ij}\zeta_{il})^2\le3(\delta_{ij}^2\zeta_{il}^2+\zeta_{ij}^2\delta_{il}^2+\delta_{ij}^2\delta_{il}^2)$, each square being multiplied by $I_{i,m(j)}$, respectively $I_{i,m(j)}I_{i,m(l)}$. Since $2<4<{\kappa}$, H\"older's inequality gives the interpolation
\begin{equation}\label{eq:supp-interp}
\|\delta_j\|_{P_{m(j)},4}\le\|\delta_j\|_{P_{m(j)},2}^{\mu_{\kappa}}\,\|\delta_j\|_{P_{m(j)},{\kappa}}^{1-\mu_{\kappa}},\qquad \mu_{\kappa}:=\frac{{\kappa}-4}{2({\kappa}-2)}\in(0,\tfrac12),\quad\text{so that }\tfrac14=\tfrac{\mu_{\kappa}}{2}+\tfrac{1-\mu_{\kappa}}{{\kappa}},
\end{equation}
and likewise for $\|\delta\|_{P,4}$, so that by \eqref{eq:supp-interp} and Assumption~\ref{assump:nuisance}(i), $\|\delta_j\|_{P_{m(j)},4}\le C\varepsilon_n^{\mu_{\kappa}}$ and $\|\delta\|_{P,4}\le C\varepsilon_n^{\mu_{\kappa}}$ on $E_k$. Fold by fold, conditionally on $\mathcal G_k$ and on $E_k$ as in Lemma~\ref{lem:sigma-rate}, the Cauchy--Schwarz inequality gives
\begin{equation*}
n^{-1}\sum_{i\in J_k}I_{i,m(j)}\delta_{ij}^2u_i^2\le\Big\{n^{-1}\sum_{i\in J_k}I_{i,m(j)}\delta_{ij}^4\Big\}^{1/2}\Big\{n^{-1}\sum_{i\in J_k}u_i^4\Big\}^{1/2},
\end{equation*}
where $\E[n^{-1}\sum_{i\in J_k}I_{i,m(j)}\delta_{ij}^4\mid\mathcal G_k]\le\E[\pi_{m(j)}(X)\delta_j(X)^4]\le\|\delta_j\|_{P_{m(j)},4}^4\le C\varepsilon_n^{4\mu_{\kappa}}$ by \eqref{eq:supp-Pm} and $\E[n^{-1}\sum_{i\in J_k}u_i^4]\le\|u\|_{P,4}^4\le C$ by Assumption~\ref{assump:moment}; Markov's inequality and \eqref{eq:supp-fold} give $n^{-1}\sum_{i\in J_k}I_{i,m(j)}\delta_{ij}^2u_i^2=o_P(1)$. Each of the other five products is likewise the product of two squares, one carrying a nuisance-error factor $\delta_{ij}$, $\delta_i$ or $\delta_{il}$ whose fourth moment under its indicator is at most $C\varepsilon_n^{4\mu_{\kappa}}$ (for $\delta_{il}$ use $I_{i,m(j)}I_{i,m(l)}\le I_{i,m(l)}$), and the other a fourth moment at most $C$, and is $o_P(1)$ by the same argument. Summing over the $K$ folds and using the bounds on the weights and on $\|\widehat{\bm\theta}\|_2$ gives $n^{-1}\sum_i\|T^{(1)}_i\|_2^2=o_P(1)$. For $r=2$, $|1/\widehat p_{mm'}-1/p^*_{mm'}|=O_P(n^{-1/2})$ by \eqref{eq:supp-ratio}, and $n^{-1}\sum_i(\zeta_{ij}u_i-b_j)^2$ and $n^{-1}\sum_i\{\zeta_{ij}\zeta_{ik}-(\bar\Sigma_\zeta)_{jk}\}^2$ are $O_P(1)$ by Markov's inequality and the second-moment bounds of (b), so $n^{-1}\sum_i\|T^{(2)}_i\|_2^2=O_P(n^{-1})$. For $r=3$, $\widehat b-b=O_P(n^{-1/2})$ and $\widehat S-\bar\Sigma_\zeta=O_P(n^{-1/2})$ by (c), so $n^{-1}\sum_i\|T^{(3)}_i\|_2^2=O_P(n^{-1})$. For $r=4$, $\widehat{\bm\theta}-\bm\theta^*=O_P(n^{-1/2})$ by (e) and the same $O_P(1)$ averages give $n^{-1}\sum_i\|T^{(4)}_i\|_2^2=O_P(n^{-1})$.

\emph{Step 4: conclusion.} By the Cauchy--Schwarz inequality,
\begin{equation*}
\|\widehat\Omega-\widetilde\Omega\|\le\Big\{\frac1n\sum_{i=1}^n\|\widehat\varphi_i-\varphi_i\|_2^2\Big\}^{1/2}\Big\{\frac1n\sum_{i=1}^n\big(\|\widehat\varphi_i\|_2+\|\varphi_i\|_2\big)^2\Big\}^{1/2},
\end{equation*}
where the first factor is $o_P(1)$ by Step~3 and the second is $O_P(1)$, because $n^{-1}\sum_i\|\varphi_i\|_2^2=O_P(1)$ by Markov's inequality and \eqref{eq:supp-phimoments}, and $\|\widehat\varphi_i\|_2\le\|\varphi_i\|_2+\|\widehat\varphi_i-\varphi_i\|_2$. Together with Step~1, $\widehat\Omega-\Omega=o_P(1)$, and with \eqref{eq:supp-inverse},
\begin{equation*}
\widehat V-V=\widehat S^{-1}\widehat\Omega\widehat S^{-\top}-\bar\Sigma_\zeta^{-1}\Omega\bar\Sigma_\zeta^{-1}=o_P(1),
\end{equation*}
uniformly over $\mathcal P_n$. Put ${\lambda_0}:=c^2c_0/(2c_1^2)$. Since $\lambda_{\min}(V)\ge c^2c_0/c_1^2$ by (g) and $\widehat V=\widehat S^{-1}\widehat\Omega\widehat S^{-1}$ is symmetric, Weyl's inequality and $\widehat V-V=o_P(1)$ give $\P(\widehat V\succeq{\lambda_0} I_d)\to1$ uniformly over $\mathcal P_n$. For symmetric $A,B\succeq{\lambda_0} I_d$, $A^{-1/2}-B^{-1/2}=A^{-1/2}(B^{1/2}-A^{1/2})B^{-1/2}$ and $\|B^{1/2}-A^{1/2}\|\le\|A-B\|/(2\sqrt{\lambda_0})$ (for symmetric $A,B\succeq{\lambda_0} I_d$ the matrix $X:=B^{1/2}-A^{1/2}$ solves $A^{1/2}X+XB^{1/2}=B-A$, so $X=\int_0^\infty e^{-tA^{1/2}}(B-A)e^{-tB^{1/2}}\,dt$ and $\|X\|\le\|A-B\|/(2\sqrt{\lambda_0})$), so $\|A^{-1/2}-B^{-1/2}\|\le{\lambda_0}^{-3/2}\|A-B\|/2$. Hence $\widehat V^{-1/2}-V^{-1/2}=o_P(1)$ uniformly over $\mathcal P_n$ (the convention $\widehat V^{-1/2}:=I_d$ applies only off the event $\{\widehat V\succeq{\lambda_0} I_d\}$), and since $\sqrt n(\widehat{\bm\theta}-\bm\theta^*)=O_P(1)$ by \eqref{eq:supp-linear}, $a^\top\widehat V^{-1/2}\sqrt n(\widehat{\bm\theta}-\bm\theta^*)=a^\top V^{-1/2}\sqrt n(\widehat{\bm\theta}-\bm\theta^*)+o_P(1)$ and the conclusion of (h) holds with $\widehat V$ in place of $V$. In particular, fix $\ell\neq\mathbf 0$ and put $a:=V^{1/2}\ell/\|V^{1/2}\ell\|_2$, so that $a^\top V^{-1/2}=\ell^\top/(\ell^\top V\ell)^{1/2}$; by (h), $\ell^\top\sqrt n(\widehat{\bm\theta}-\bm\theta^*)/(\ell^\top V\ell)^{1/2}$ is asymptotically $N(0,1)$ uniformly over $\mathcal P_n$. Since $|\ell^\top\widehat V\ell/\ell^\top V\ell-1|\le\|\widehat V-V\|/\lambda_{\min}(V)\le(c_1^2/(c^2c_0))\|\widehat V-V\|=o_P(1)$ uniformly, the event $\{\ell^\top\widehat V\ell>0\}$ has probability tending to one and $(\ell^\top V\ell/\ell^\top\widehat V\ell)^{1/2}=1+o_P(1)$ on it. Along an arbitrary sequence $P_n\in\mathcal P_n$, Slutsky's lemma and P\'olya's theorem then give $\sup_t|\P\{\ell^\top\sqrt n(\widehat{\bm\theta}-\bm\theta^*)/(\ell^\top\widehat V\ell)^{1/2}\le t\}-\Phi_{\mathcal N}(t)|\to0$, hence $\P\{\ell^\top\bm\theta^*\in\ell^\top\widehat{\bm\theta}\pm z_{1-\alpha/2}(\ell^\top\widehat V\ell/n)^{1/2}\}\to1-\alpha$ uniformly over $\mathcal P_n$.
\end{proof}

\section{Simulation Studies}\label{sec:supp-sixmod}

We evaluate DML-BM with six modalities in four experiments, each varying one aspect of the data: the observation rates of the modalities (Experiment~1, Section~\ref{sec:v14-missingness}), the sample size (Experiment~2, Section~\ref{sec:v14-samplesize}), the strength of the cross-modality dependence of the residuals (Experiment~3, Section~\ref{sec:v14-dependence}) and the correlation of the covariates (Experiment~4, Section~\ref{sec:v14-ar1}). The comparators are \textbf{DML-Impute-Reg}, single regression imputation; \textbf{DML-Impute-Mean}, mean imputation; \textbf{DML-Impute-MICE}, multiple imputation by chained equations; \textbf{DML-Impute-MissForest}, random-forest imputation; \textbf{DML-CC}, standard double machine learning on the complete cases; and \textbf{DML-Oracle}, double machine learning on the fully observed exposures. Notation follows Section~\ref{sec:supp-prelim}.

\subsection{Design}\label{sec:supp-six-design}

Each replicate draws $n$ participants from equations~(1)--(2) of the main text with $X_i\sim N(0,I_{20})$, $M=6$ modalities of $d_m=10$ features ($d=60$), $Y_i=X_i^\top\beta+\sum_{m=1}^6Z_{im}^\top\theta^*_m+\xi_i$ with $\xi_i\sim N(0,1)$ and $Z_{im}=\bm\Phi_m^\top X_i+\zeta_{im}$. The coefficients are fixed across replicates: $\beta=(7,0,0,0,0,5.5,4,3.5,5,4.5,0,\ldots,0)^\top$; column $j$ ($j=0,\dots,9$) of $\bm\Phi_m$ has five unit entries in the cyclic window of five consecutive covariates starting at position $(3(m-1)+2j)\bmod 20$ (positions $0,\dots,19$);
\begin{align*}
\theta^*_1 &= (1.0,\ 0.5,\ -0.5,\ -1.0,\ 0.8,\ 0.6,\ -0.7,\ 0.9,\ -0.4,\ 0.5)^\top,\\
\theta^*_2 &= (0.3,\ -0.3,\ 0.5,\ 0.2,\ -0.4,\ 0.4,\ -0.2,\ 0.3,\ 0.1,\ -0.5)^\top,\\
\theta^*_3 &= (-0.2,\ 0.1,\ -0.1,\ 0.3,\ -0.15,\ 0.2,\ -0.25,\ 0.05,\ 0.15,\ -0.1)^\top,
\end{align*}
and $\theta^*_{m+3}=\theta^*_m/2$.

\textbf{Residual dependence.} The stacked residual is $\zeta_i\sim N(0,\bar\Sigma_\zeta)$, independent of $X_i$, so that $\Sigma_\zeta(X_i)=\bar\Sigma_\zeta$, with $\bar\Sigma_\zeta=\Gamma(\rho)\otimes R_w$, that is, within a modality the residuals have the autoregressive correlation $(R_w)_{jk}=0.5^{|j-k|}$, and across modalities the correlation between feature $j$ of modality $m$ and feature $k$ of modality $m'$ is $\Gamma_{mm'}(R_w)_{jk}$. The modality-level matrix $\Gamma(\rho)=I_6+\rho\,C$ mimics the real data: modality~1, which is always observed {in the simulations}, plays the role of the proteomic panel, modalities~2--5 of the four brain-imaging panels, and modality~6 of cardiac imaging. The off-diagonal entries of
\[
C=\begin{pmatrix}
0 & 0.25 & 0.25 & 0.25 & 0.25 & 0.25\\
0.25 & 0 & 1 & 1 & 1 & 0.5\\
0.25 & 1 & 0 & 1 & 1 & 0.5\\
0.25 & 1 & 1 & 0 & 1 & 0.5\\
0.25 & 1 & 1 & 1 & 0 & 0.5\\
0.25 & 0.5 & 0.5 & 0.5 & 0.5 & 0
\end{pmatrix}
\]
give the relative strength of the dependence between two modalities, so that matched features ($j=k$) have correlation $\rho$ between two brain-imaging modalities, $\rho/2$ between cardiac and brain imaging, and $\rho/4$ between proteomics and any imaging modality. Unless stated otherwise $\rho=0.5$. Cross-modality orthogonality, the condition under which DML-Impute-Reg is valid, holds only at $\rho=0$.

\textbf{Missingness.} Modality~1 is always observed. Under MCAR, $I_{im}\sim\mathrm{Bernoulli}(p_m)$ independently across modalities; under MAR, $\P(I_{im}=1\mid X_i)=\sigma(b_{0m}+X_i^\top\omega)$ with $\sigma(u)=(1+e^{-u})^{-1}$ and $\omega=(0.6/\sqrt{20})\mathbf 1_{20}$, so that the observation probabilities have a logit-scale standard deviation of $0.6$, and $b_{0m}$ is calibrated in each replicate so that the average observation probability over its $n$ participants equals the target $p_m$. Three patterns of target rates $(p_2,\dots,p_6)$ are used (Table~\ref{tab:supp-designs}): \emph{equal rates}, $p_2=\dots=p_6=p$, under which the complete-case set shrinks like $p^5$ while every pairwise overlap shrinks only like $p^2$; \emph{equal steps}, $p_m=1-(m-1)g$, the pattern of a biobank in which each additional panel was measured on a smaller subsample; and \emph{one rare modality}, $(0.9,0.8,0.7,0.6,q)$, in which a single panel is scarce while the others are common. The equal-steps pattern with $g=0.10$, rates $(1,0.9,0.8,0.7,0.6,0.5)$, is the reference design of the other experiments.

\textbf{Estimation and summaries.} All estimators use $K=5$ cross-fitting with cross-validated lasso for $\bm\Phi$ and $\gamma$. DML-Impute-MICE uses five imputations combined by Rubin's rules, and DML-Impute-MissForest a single random-forest imputation (ten trees of depth six, five iterations). Each design point is replicated $200$ times. For each coordinate $j$ we compute, over the $R=200$ replicates, the root mean squared error $\{R^{-1}\sum_r(\widehat\theta_{rj}-\theta^*_j)^2\}^{1/2}$, the absolute bias $|R^{-1}\sum_r(\widehat\theta_{rj}-\theta^*_j)|$ and the coverage of the nominal $95\%$ Wald interval for $\theta^*_j$, and the figures show their averages over the $60$ coordinates, labeled RMSE, $|$Bias$|$ and Coverage, with vertical bars of $\pm1.96$ Monte Carlo standard errors from a bootstrap over the replicates. DML-CC is not computed in a replicate with fewer than $60$ complete cases, where its $60\times60$ moment matrix is singular. A cross marks a design point at which this happens in more than half of the replicates, and elsewhere DML-CC is summarized over the replicates in which it is computed. Vertical axes for RMSE and $|$Bias$|$ are on a logarithmic scale.

\begin{table}[!ht]
\centering
\caption{Observation-rate patterns of the six-modality study. Modality~1 is always observed. For each design point the expected number of complete cases and {the smallest expected pairwise overlap} at $n=5{,}000$ are given under MCAR and MAR. Unless stated otherwise, the counts quoted in the text are medians over the replicates of the realized counts.}
\label{tab:supp-designs}
\footnotesize
\begin{tabular}{llcrrrr}
\hline
Pattern & Parameter & Rates $(p_1,\dots,p_6)$ & \multicolumn{2}{c}{Complete cases} & \multicolumn{2}{c}{Thinnest overlap}\\
 & & & MCAR & MAR & MCAR & MAR\\
\hline
Equal rates & $p=0.9$ & (1, 0.9, 0.9, 0.9, 0.9, 0.9) & 2,952 & 3,054 & 4,050 & 4,065\\
 & $p=0.8$ & (1, 0.8, 0.8, 0.8, 0.8, 0.8) & 1,638 & 1,842 & 3,200 & 3,243\\
 & $p=0.7$ & (1, 0.7, 0.7, 0.7, 0.7, 0.7) & 840 & 1,069 & 2,450 & 2,521\\
 & $p=0.6$ & (1, 0.6, 0.6, 0.6, 0.6, 0.6) & 389 & 583 & 1,800 & 1,890\\
 & $p=0.5$ & (1, 0.5, 0.5, 0.5, 0.5, 0.5) & 156 & 288 & 1,250 & 1,346\\
 & $p=0.4$ & (1, 0.4, 0.4, 0.4, 0.4, 0.4) & 51 & 123 & 800 & 890\\
 & $p=0.3$ & (1, 0.3, 0.3, 0.3, 0.3, 0.3) & 12 & 41 & 450 & 521\\
 & $p=0.2$ & (1, 0.2, 0.2, 0.2, 0.2, 0.2) & 2 & 8 & 200 & 243\\
\hline
Equal steps & $g=0.02$ & (1, 0.98, 0.96, 0.94, 0.92, 0.9) & 3,661 & 3,707 & 4,140 & 4,152\\
 & $g=0.05$ & (1, 0.95, 0.9, 0.85, 0.8, 0.75) & 2,180 & 2,329 & 3,000 & 3,050\\
 & $g=0.08$ & (1, 0.92, 0.84, 0.76, 0.68, 0.6) & 1,198 & 1,397 & 2,040 & 2,122\\
 & $g=0.1$ & (1, 0.9, 0.8, 0.7, 0.6, 0.5) & 756 & 951 & 1,500 & 1,593\\
 & $g=0.12$ & (1, 0.88, 0.76, 0.64, 0.52, 0.4) & 445 & 613 & 1,040 & 1,132\\
 & $g=0.15$ & (1, 0.85, 0.7, 0.55, 0.4, 0.25) & 164 & 267 & 500 & 571\\
 & $g=0.18$ & (1, 0.82, 0.64, 0.46, 0.28, 0.1) & 34 & 69 & 140 & 171\\
\hline
One rare modality & $q=0.5$ & (1, 0.9, 0.8, 0.7, 0.6, 0.5) & 756 & 951 & 1,500 & 1,593\\
 & $q=0.3$ & (1, 0.9, 0.8, 0.7, 0.6, 0.3) & 454 & 600 & 900 & 978\\
 & $q=0.2$ & (1, 0.9, 0.8, 0.7, 0.6, 0.2) & 302 & 411 & 600 & 659\\
 & $q=0.1$ & (1, 0.9, 0.8, 0.7, 0.6, 0.1) & 151 & 211 & 300 & 334\\
 & $q=0.05$ & (1, 0.9, 0.8, 0.7, 0.6, 0.05) & 76 & 107 & 150 & 168\\
\hline
\end{tabular}
\end{table}

\subsection[Experiment 1: observation rates]{Experiment 1: observation rates}\label{sec:v14-missingness}

\begin{figure}[!ht]
\centering
\includegraphics[width=\textwidth]{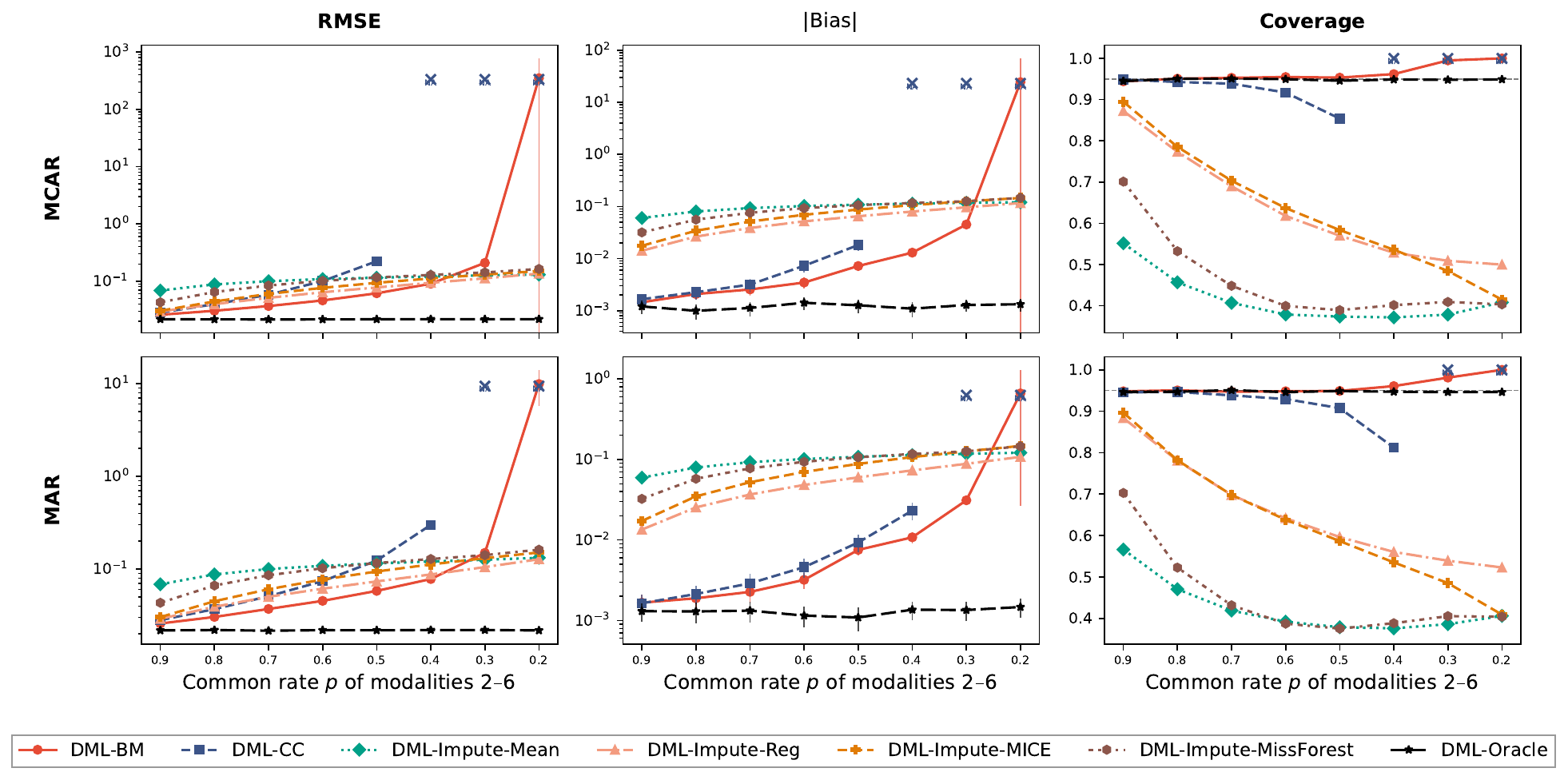}
\caption{Equal rates $p$ for modalities~2--6, $n=5{,}000$. Columns: RMSE, $|$Bias$|$ and coverage of nominal $95\%$ intervals, computed for each coordinate over the $200$ replicates and averaged over the $60$ coordinates, with vertical bars of $\pm1.96$ Monte Carlo standard errors; rows: MCAR and MAR. RMSE and $|$Bias$|$ are on a logarithmic scale; a cross marks a design point at which an estimator could not be computed (for DML-CC, fewer than $60$ complete cases in more than half of the replicates).}
\label{fig:v14-equal-5000}
\end{figure}

\begin{figure}[!ht]
\centering
\includegraphics[width=\textwidth]{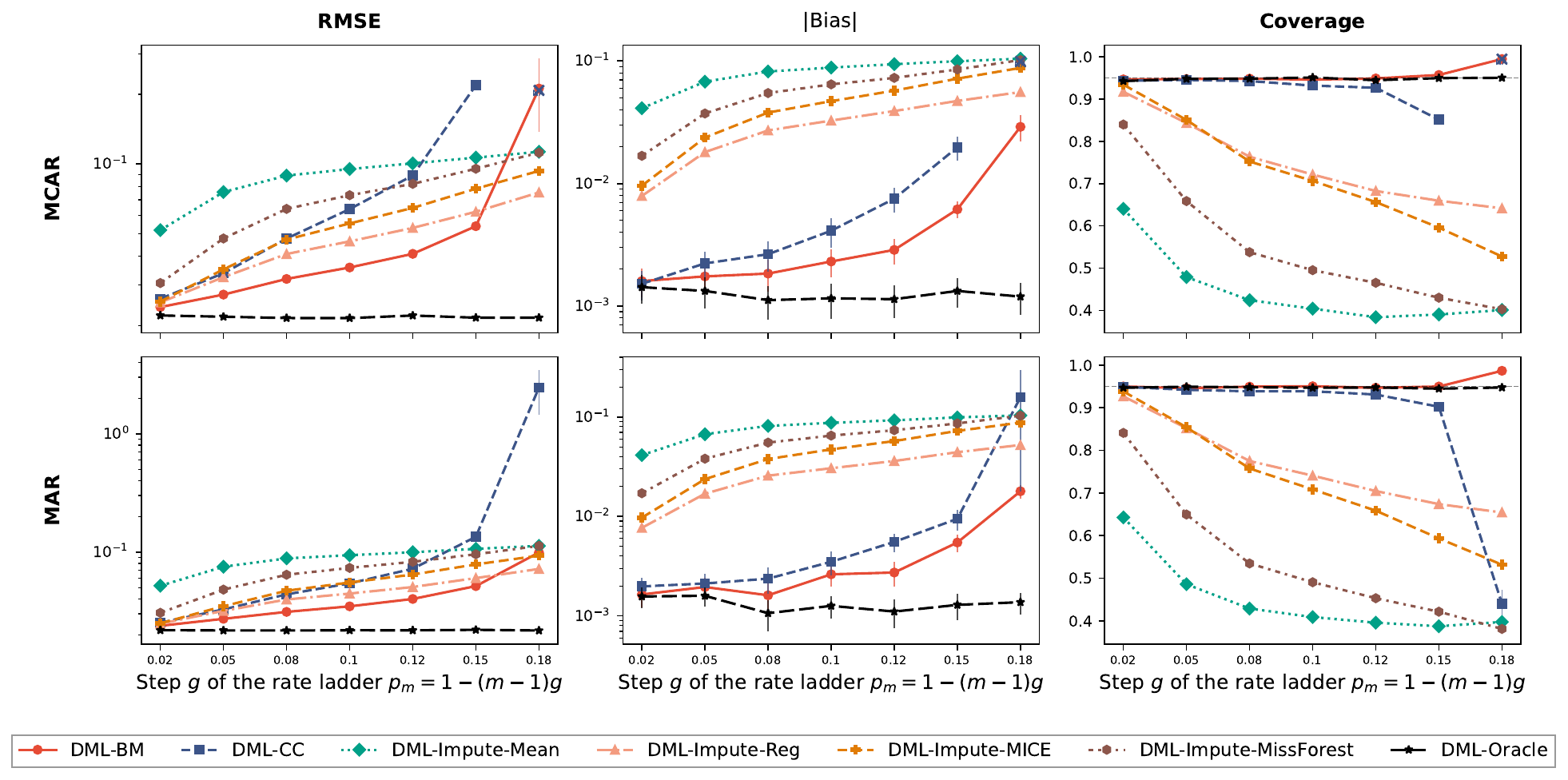}
\caption{Rates declining in equal steps, $p_m=1-(m-1)g$, $n=5{,}000$. Layout as in Figure~\ref{fig:v14-equal-5000}.}
\label{fig:v14-steps-5000}
\end{figure}

\begin{figure}[!ht]
\centering
\includegraphics[width=\textwidth]{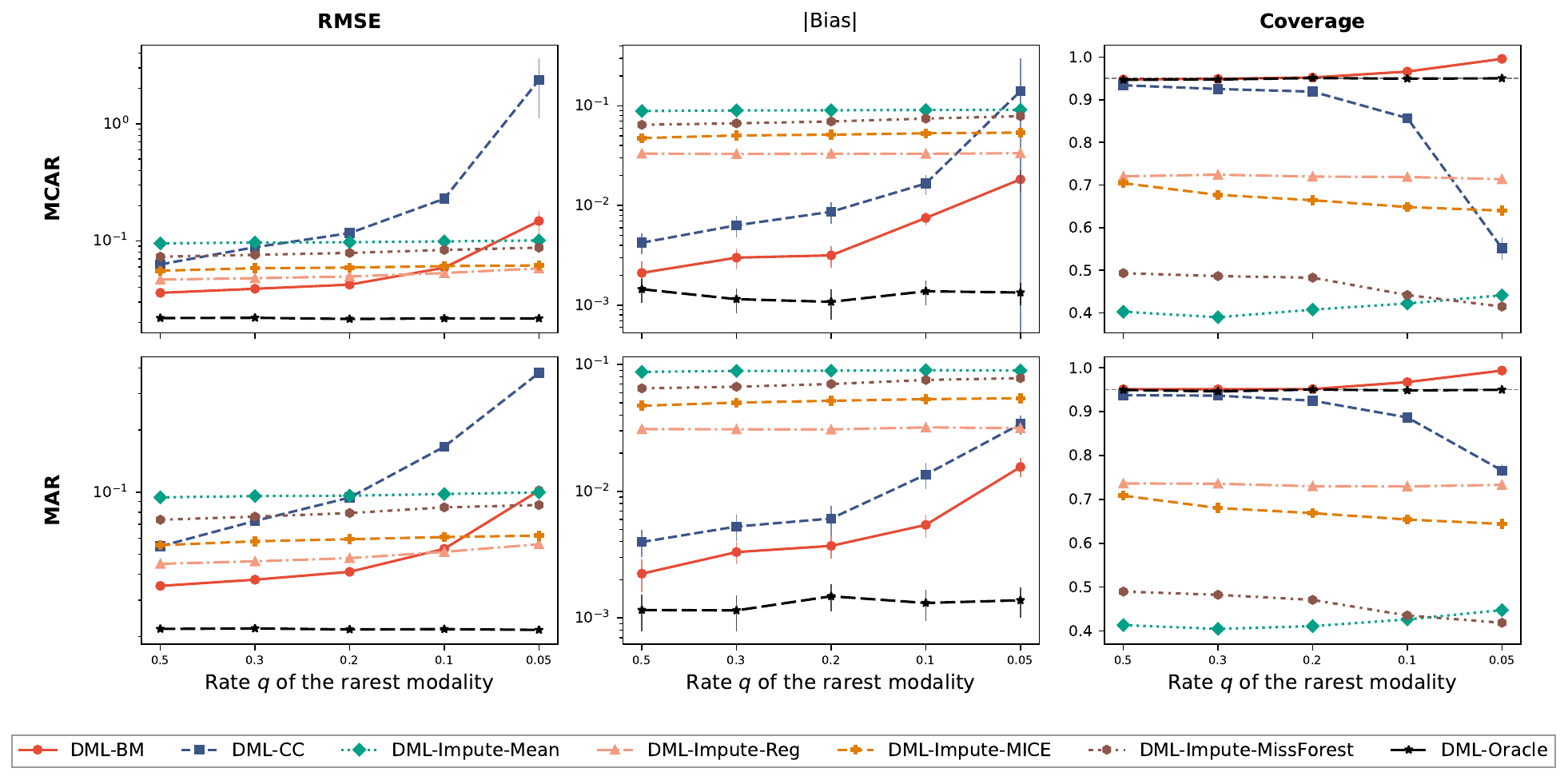}
\caption{One rare modality: rates $(1,0.9,0.8,0.7,0.6,q)$, $n=5{,}000$. Layout as in Figure~\ref{fig:v14-equal-5000}.}
\label{fig:v14-rare-5000}
\end{figure}

\begin{figure}[!ht]
\centering
\includegraphics[width=\textwidth]{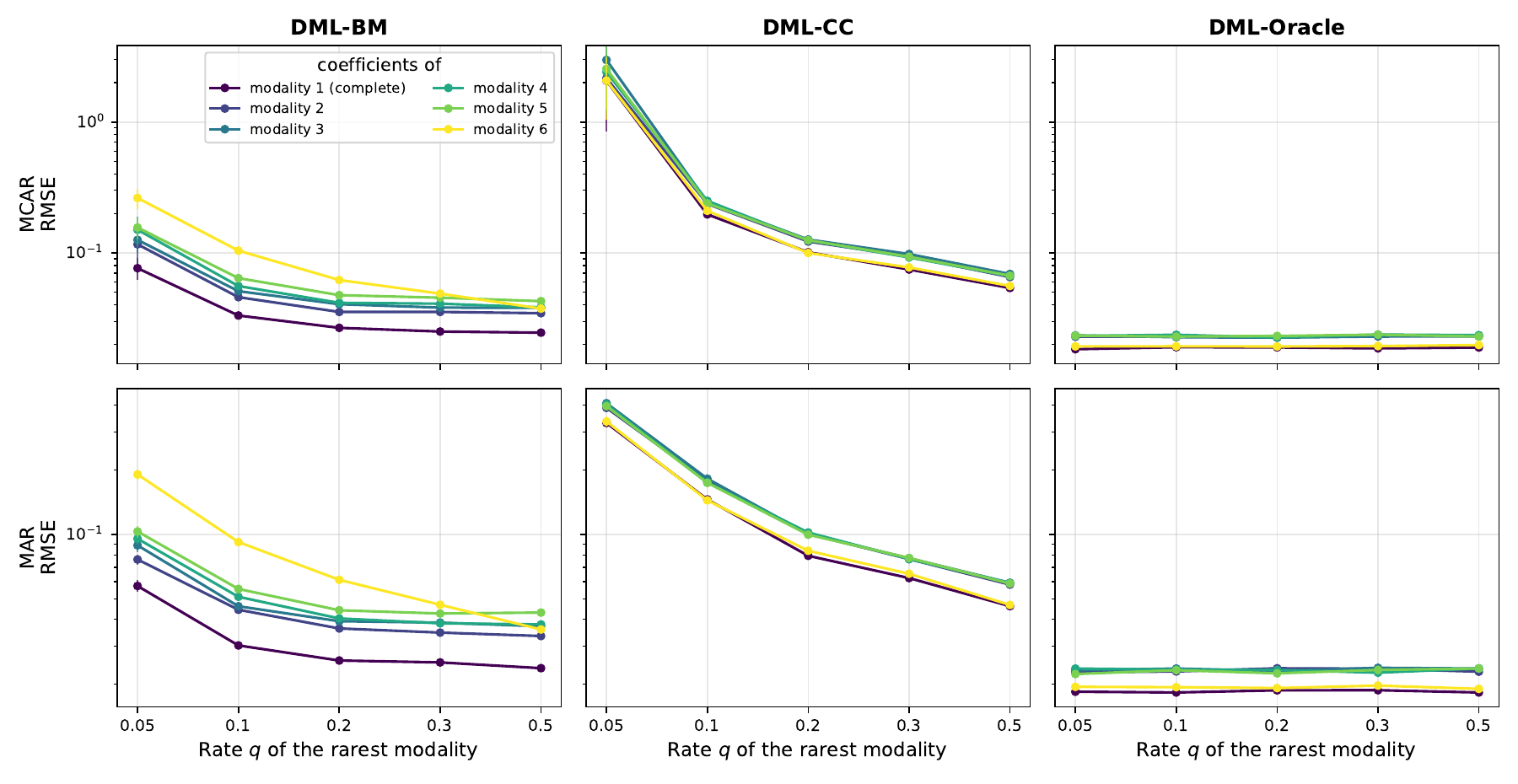}
\caption{One rare modality, $n=5{,}000$: RMSE of the ten coefficients of each modality, averaged over the coefficients, with vertical bars of $\pm1.96$ Monte Carlo standard errors against the rate $q$ of modality~6, for DML-BM, DML-CC and DML-Oracle; rows: MCAR and MAR. RMSE is on a logarithmic scale.}
\label{fig:v14-bymod-rare}
\end{figure}

{Figures~\ref{fig:v14-equal-5000}--\ref{fig:v14-rare-5000} report the three observation-rate patterns of Table~\ref{tab:supp-designs} at $n=5{,}000$, and Figure~\ref{fig:v14-bymod-rare} breaks the one-rare-modality pattern down by modality. DML-Oracle, which observes every exposure, has RMSE about $0.02$ and is the benchmark throughout.}

{\textbf{Equal rates.} This pattern is the least favorable to complete-case analysis, because the complete-case set shrinks like $p^5$ while each pairwise overlap shrinks only like $p^2$. DML-BM degrades gradually as $p$ decreases: its RMSE rises from $0.026$ at $p=0.9$ to about $0.06$ at $p=0.5$, and its coverage stays at $0.94$--$0.96$ as long as the thinnest overlap exceeds about $800$ participants ($p\ge0.4$), beyond which its intervals become conservative. At $p=0.2$, where the thinnest overlap is about $200$ participants, its moment matrix is nearly singular in some replicates, and the resulting very large errors dominate its RMSE while its coverage is $1.00$. DML-CC is comparable to DML-BM only at $p=0.9$; {at $p=0.5$ its RMSE is $2.1$--$3.6$ times that of DML-BM, and it} breaks down at $p=0.4$ under MCAR, where $51$ participants are complete. The imputation estimators are biased at every $p$, and their coverage is at most $0.60$ for $p\le0.5$. DML-Impute-Reg, the least biased of them, has a smaller RMSE than DML-BM only for $p\le0.3$, where the variance of the thin overlaps outweighs its bias.}

{\textbf{Equal steps.} This is {a simplified version of} the pattern of the application, in which each additional panel is measured on a smaller subsample, and the conclusions are similar. DML-BM's RMSE rises from $0.024$ at $g=0.02$ to about $0.05$ at $g=0.15$ with coverage $0.95$--$0.96$. {DML-CC's RMSE is $1.6$--$1.8$ times that of DML-BM at the reference step $g=0.10$, and DML-CC} {cannot be computed under MCAR and has coverage $0.44$ under MAR} at $g=0.18$, where $34$--$69$ participants are complete, and the imputation estimators lose coverage steadily as $g$ grows, DML-Impute-Reg from $0.92$--$0.93$ to $0.64$--$0.65$ and the others further.}

{\textbf{One rare modality.} When a single modality becomes scarce, the cost to DML-BM falls mainly on the coefficients of that modality (Figure~\ref{fig:v14-bymod-rare}): as $q$ falls from $0.5$ to $0.1$, their RMSE rises from about $0.037$ to about $0.10$, while that of the always-observed modality rises only from about $0.025$ to $0.03$. DML-CC, which discards every participant without the rare modality, instead loses accuracy on {the coefficients of every modality, and at $q=0.1$ its RMSE is three to four times that of DML-BM}. The imputation estimators remain biased, with coverage at most $0.74$.}

\subsection[Experiment 2: sample size]{{Experiment 2: sample size}}\label{sec:v14-samplesize}

\begin{figure}[!ht]
\centering
\includegraphics[width=0.95\textwidth]{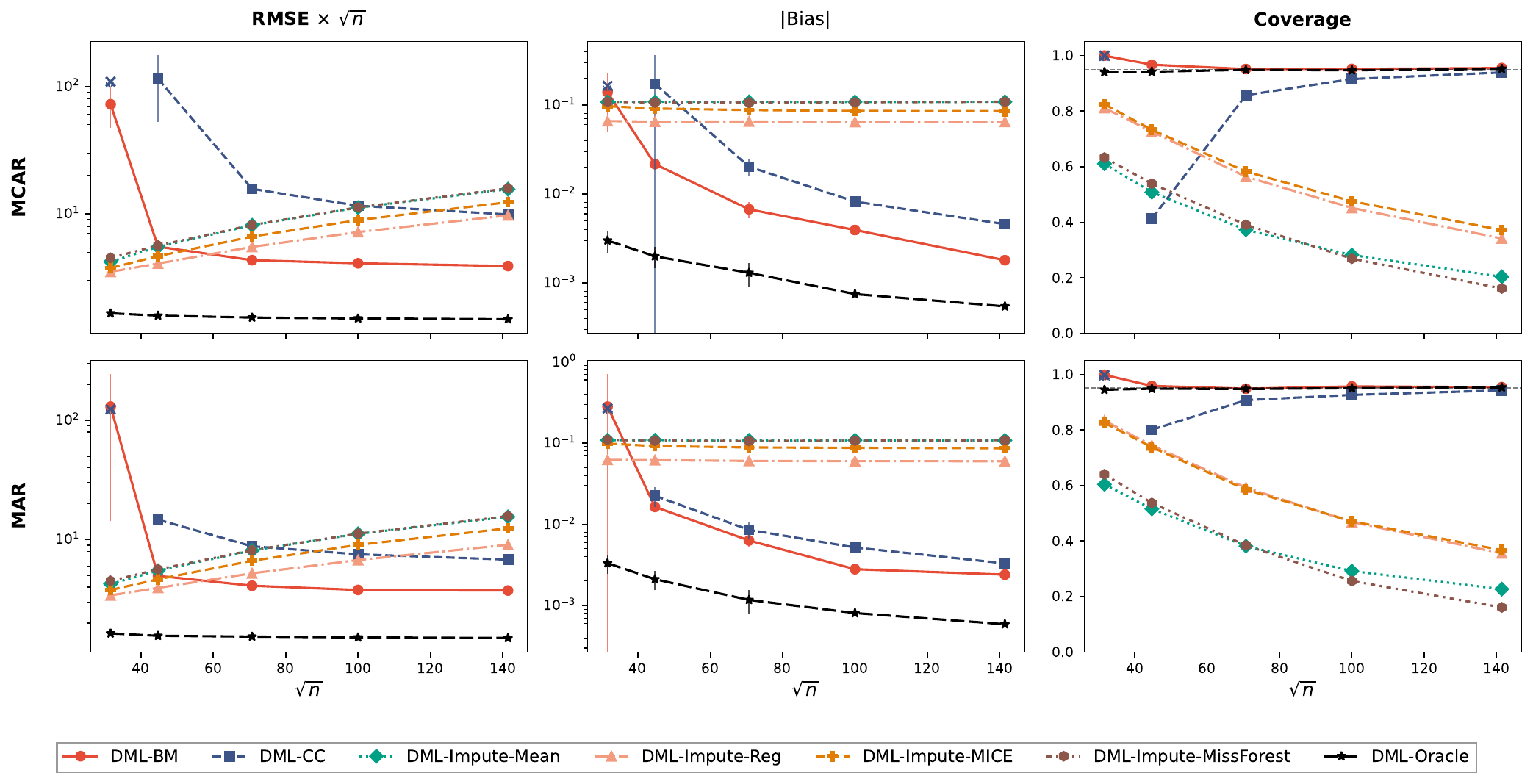}
\caption{Sample size at equal rates $p=0.5$. Columns: $\sqrt n\cdot$RMSE, $|$Bias$|$ and coverage, per coordinate over the $200$ replicates and averaged over the $60$ coordinates, with vertical bars of $\pm1.96$ Monte Carlo standard errors; rows: MCAR and MAR. The first two columns are on a logarithmic scale.}
\label{fig:v14-n-equal}
\end{figure}

\begin{figure}[!ht]
\centering
\includegraphics[width=0.95\textwidth]{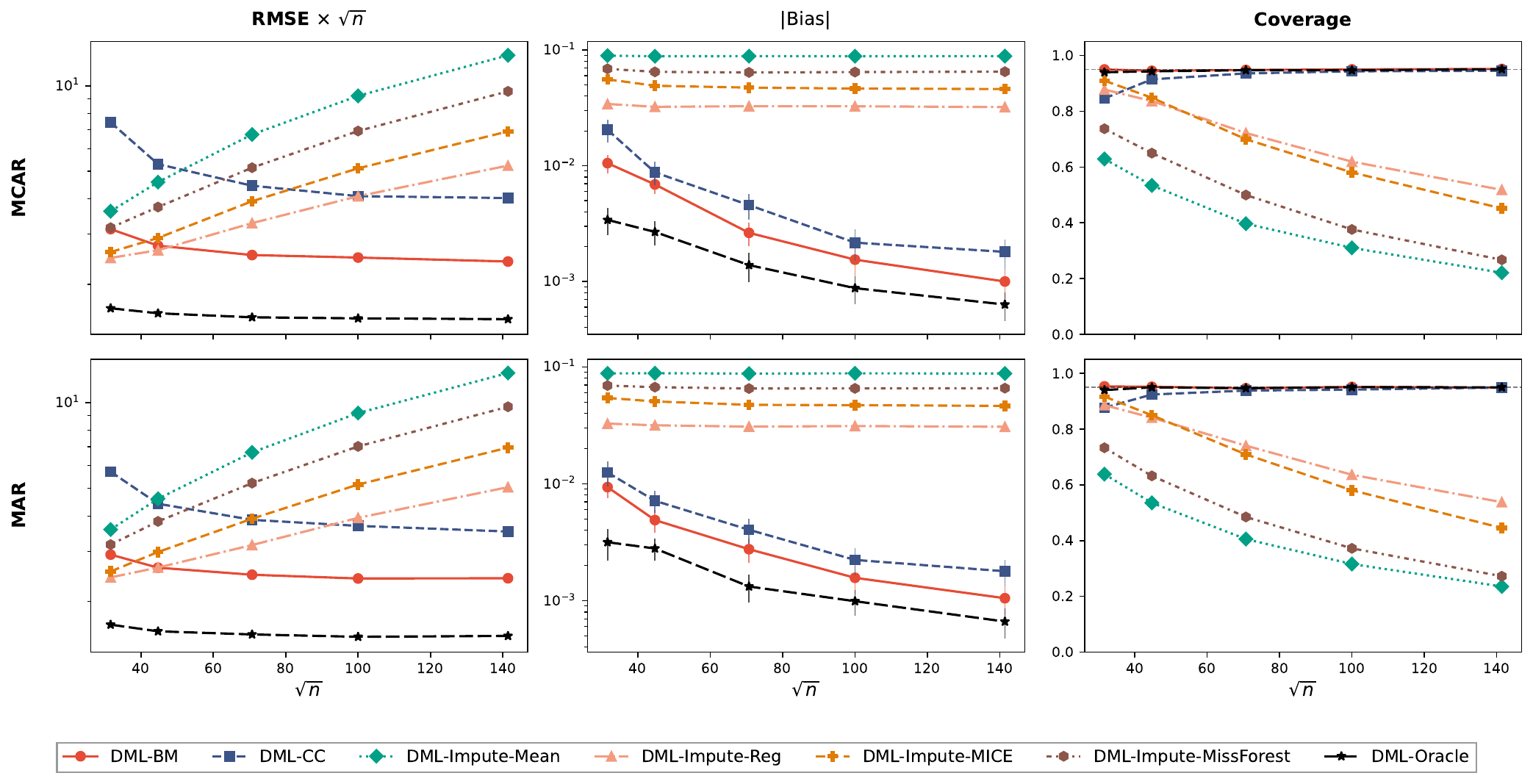}
\caption{Sample size at rates declining in equal steps, $g=0.10$. Layout as in Figure~\ref{fig:v14-n-equal}.}
\label{fig:v14-n-steps}
\end{figure}

Figures~\ref{fig:v14-n-equal} and~\ref{fig:v14-n-steps} examine increasing sample sizes from $n=1{,}000$ to $20{,}000$ under equal observation rates ($p=0.5$) and stepwise rates ($g=0.10$), respectively. The smallest expected overlap is $0.25n$--$0.27n$ under equal rates and $0.30n$--$0.32n$ under stepwise rates, while complete cases account for $3$--$6\%$ and $15$--$19\%$ of the sample, respectively (Table~\ref{tab:supp-designs}). Performance is summarized as in Section~\ref{sec:supp-six-design}. The RMSE is multiplied by $\sqrt n$, so a $\sqrt n$-consistent estimator is expected to produce a flat curve.

{\textbf{Equal steps.} This experiment examines the $\sqrt n$-convergence rate established in Theorem~2 of the main text and the performance of imputation-based estimators as sample size increases. The scaled RMSE of DML-BM stabilizes near $2.5$ once the smallest overlap reaches approximately {$1{,}500$} participants, consistent with $\sqrt n$-consistency. In comparison, DML-Oracle achieves a scaled RMSE of $1.5$--$1.7$, reflecting the efficiency loss due to missing data. DML-CC has a larger asymptotic variance, with an RMSE $1.5$--$1.9$ times that of DML-BM for $n\ge2{,}000$. In contrast, the scaled RMSE of all imputation-based estimators increases with $n$, as their bias persists even as sampling variability decreases. Their coverage also declines with sample size, reaching approximately $0.5$ for DML-Impute-Reg and below $0.5$ for the other imputation estimators at $n=20{,}000$.}

{\textbf{Equal rates.} The results follow a similar pattern, although convergence occurs later due to smaller overlaps. At $n=1{,}000$, where the smallest overlap is about $240$ participants, the moment matrix of DML-BM is nearly singular in some replicates, and its RMSE is very large while its coverage is about $1.00$. DML-BM's scaled RMSE stabilizes once the smallest overlap exceeds approximately {$2{,}500$} participants, with coverage between $0.95$ and $0.97$ for $n\ge2{,}000$. {Although the imputation-based estimators have a smaller RMSE than DML-BM at $n=1{,}000$, by $n=20{,}000$ their RMSE is $2.4$--$4.2$ times that of DML-BM.} DML-CC has only $30$--$58$ complete cases at $n=1{,}000$ and achieves near-nominal coverage only at $n=20{,}000$.}

\subsection[Experiment 3: cross-modality dependence]{{Experiment 3: cross-modality dependence}}\label{sec:v14-dependence}

\begin{figure}[!ht]
\centering
\includegraphics[width=\textwidth]{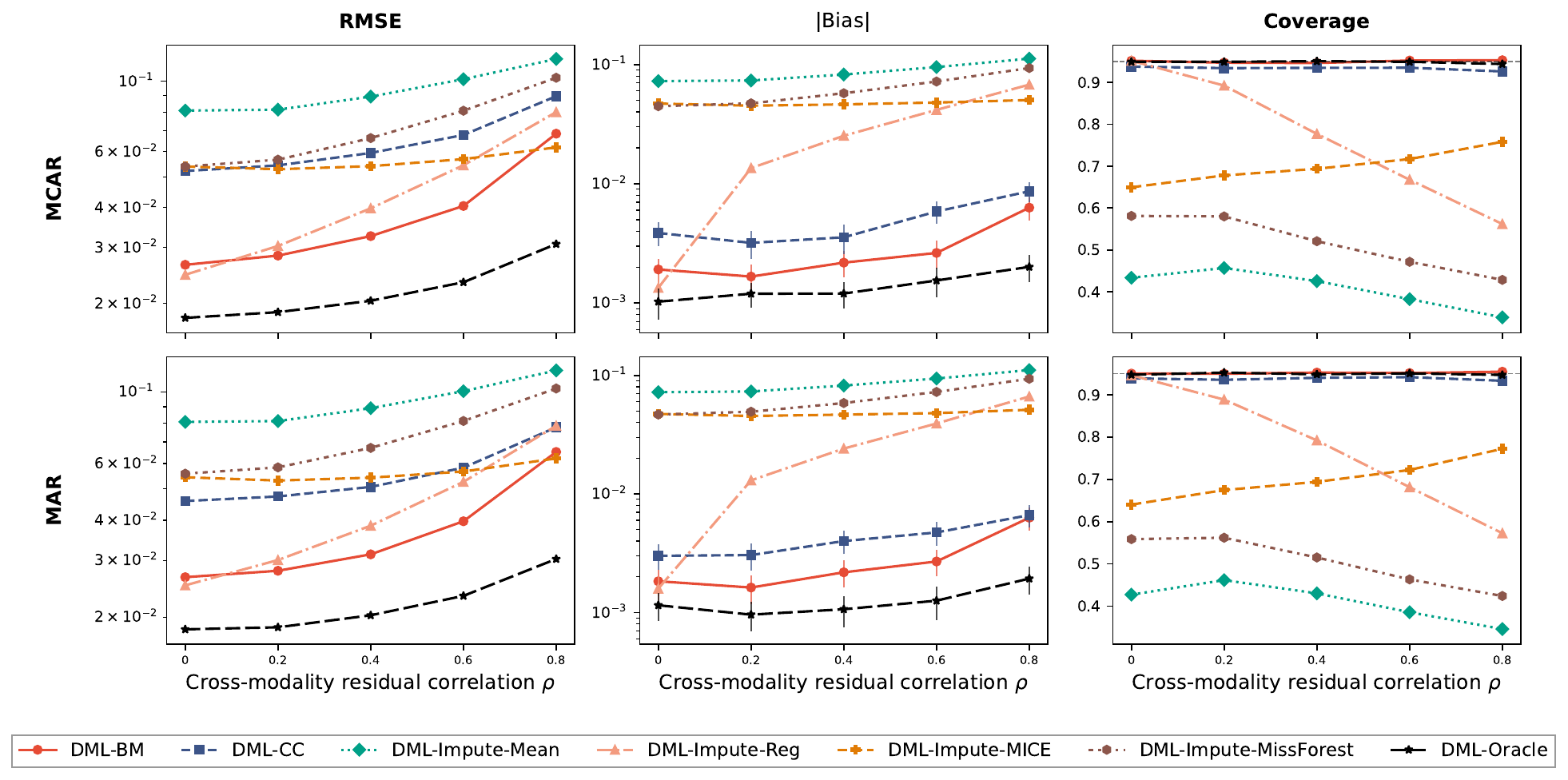}
\caption{Strength $\rho$ of the cross-modality residual correlation, rates declining in equal steps $g=0.10$, $n=5{,}000$. Layout as in Figure~\ref{fig:v14-equal-5000}.}
\label{fig:v14-rho}
\end{figure}

{Figure~\ref{fig:v14-rho} examines the effect of cross-modality residual dependence by varying $\rho$ from $0$ (uncorrelated residuals) to $0.8$, with stepwise observation rates ($g=0.10$) and $n=5{,}000$. This experiment highlights the importance of the cross-modality independence assumption for regression imputation. At $\rho=0$, DML-Impute-Reg achieves valid inference and { has a slightly smaller RMSE than DML-BM ($0.025$ versus $0.026$)}. As $\rho$ increases, however, its bias increases and coverage declines, reaching $0.56$--$0.57$ at $\rho=0.8$. In contrast, DML-BM maintains coverage of $0.95$--$0.96$ across all values of $\rho$, without requiring cross-modality residual independence. Strong dependence ($\rho\ge0.6$) also reduces the accuracy of all estimators, including DML-Oracle, as $\bar\Sigma_\zeta$ becomes increasingly ill-conditioned. DML-Impute-MICE and DML-Impute-MissForest remain biased even at $\rho=0$, as their imputation models do not incorporate the outcome. Across all values of $\rho$, DML-CC has an RMSE $1.2$--$2.0$ times that of DML-BM.}

\subsection[Experiment 4: correlated covariates]{{Experiment 4: correlated covariates}}\label{sec:v14-ar1}

\begin{figure}[!ht]
\centering
\includegraphics[width=\textwidth]{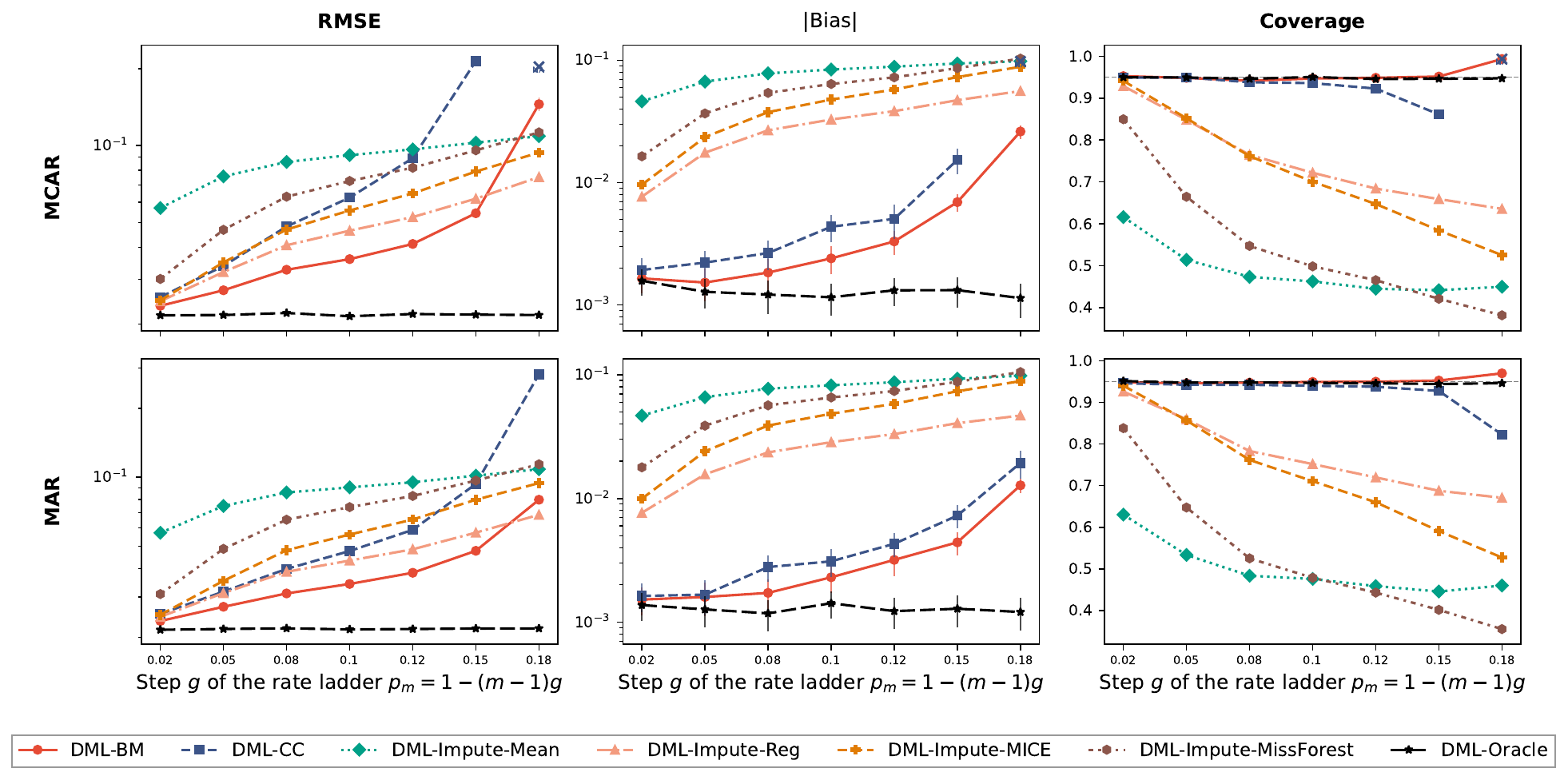}
\caption{Rates declining in equal steps with AR(1) covariates ($\Sigma_{jk}=0.5^{|j-k|}$), $n=5{,}000$. Layout as in Figure~\ref{fig:v14-equal-5000}.}
\label{fig:v14-ar1}
\end{figure}

{Figure~\ref{fig:v14-ar1} repeats the equal-steps setting of Experiment~1 at $n=5{,}000$, now with correlated covariates, $X_i\sim N(0,\Sigma)$ with $\Sigma_{jk}=0.5^{|j-k|}$. The observation probabilities also depend more strongly on the covariates, with a logit-scale standard deviation of $1.0$ rather than $0.6$. The performance of DML-BM and the imputation estimators remains largely unchanged. For $g\le0.15$, DML-BM's RMSE differs by at most $0.005$ from Experiment~1, with coverage between $0.94$ and $0.95$. The main difference is in DML-CC. Because the observation indicators share a covariate index, stronger dependence on the covariates makes them more concordant under MAR, increasing the number of complete cases from $69$ to $129$ at $g=0.18$. As a result, DML-CC no longer fails at $g=0.18$, although its RMSE is $3.5$ times that of DML-BM. Under MCAR, DML-CC still fails as in Experiment~1.}

\subsection[Summary of findings]{{Summary of findings}}\label{sec:v14-summary}

{In summary, the four experiments lead to several conclusions. First, DML-BM maintains coverage close to or above the nominal level, at least $0.94$, across all designs. Even when {the smallest pairwise} overlap falls to a few hundred participants, its confidence intervals become conservative rather than too narrow, although its errors can then be very large (Experiments~1 and~2). Second, DML-CC loses precision rapidly as the number of complete cases decreases and fails when fewer than approximately $100$ complete cases remain, while DML-BM continues to provide valid inference (Experiments~1 and~4). Third, the imputation-based estimators exhibit bias when residuals are dependent across modalities (Experiment~3). This bias persists as $n$ increases, leading to declining coverage despite larger sample sizes (Experiment~2). These estimators achieve lower RMSE than DML-BM only when pairwise overlaps are at most a few hundred participants, at the cost of poor coverage, when cross-modality residuals are uncorrelated, in which case regression imputation is valid, or, for DML-Impute-MICE, when they are strongly correlated, again with poor coverage. Finally, the loss of precision caused by a rare modality is concentrated mainly in its own coefficients (Experiment~1), and the overall findings remain similar when missingness depends more strongly on the covariates (Experiment~4).}

\section{{Proportion of variance explained metrics}}\label{sec:supp-variance-metric}

{For each outcome $y$ in the joint DML-BM analysis of Section~4 of the main text, let $\widetilde{y} = y - \widehat{g}$ denote the outcome residualized against the cross-fitted covariate contribution $\widehat{g} = \widehat{\mathbb{E}}[y\mid X] = X^\top\widehat\gamma$, let $\widetilde{Z}_m = Z_m - \widehat{m}_m$ denote modality $m$ residualized against $\widehat{m}_m = \widehat{\mathbb{E}}[Z_m\mid X] = \widehat\Phi_m^\top X$}, and let $\widehat{\bm\theta} = (\widehat{\theta}_1^\top, \dots, \widehat{\theta}_M^\top)^\top$ denote the DML-BM coefficient, with $d_m$ entries for modality $m$. With $\Sigma=\mathbb E[\widetilde Z\widetilde Z^\top]$, $\Sigma_{mm}$ its diagonal block for modality $m$, and $\sigma_u^2=\mathrm{Var}(\widetilde y)$, Figure~5 of the main text reports
\[
R^2_{\mathrm{bio}}=\frac{\bm\theta^\top\Sigma\bm\theta}{\sigma_u^2},\qquad
R^2_m=\frac{\theta_m^\top\Sigma_{mm}\theta_m}{\sigma_u^2},\qquad
R^2_{\mathrm{full}}=R^2_X+(1-R^2_X)\,R^2_{\mathrm{bio}},
\]
the proportions of the covariate-adjusted variance explained by all biomarkers (panel~A) and by modality $m$ alone (panel~B), and the proportion of the raw outcome variance explained by the covariates and the biomarkers together (panel~A), where $R^2_X=\mathrm{Var}(g)/\mathrm{Var}(y)$. The per-modality shares need not add up to $R^2_{\mathrm{bio}}$, which also contains the products {$\theta_m^\top\Sigma_{mm'}\theta_{m'}$} between modalities.

\textbf{Correction for estimation error.} For a fixed matrix $A$ and an unbiased $\widehat{\bm\theta}$ with covariance $W$, $\mathbb E[\widehat{\bm\theta}^\top A\widehat{\bm\theta}]=\bm\theta^\top A\bm\theta+\mathrm{tr}(AW)$, so the plug-in proportions $\widehat{\bm\theta}^\top\widehat S\widehat{\bm\theta}/\widehat\sigma_u^2$ and $\widehat\theta_m^\top\widehat S_{mm}\widehat\theta_m/\widehat\sigma_u^2$ are biased upward. We therefore report
\[
\widehat R^2_m=\frac{\widehat\theta_m^\top\widehat S_{mm}\widehat\theta_m-\mathrm{tr}\bigl(\widehat S_{mm}\widehat W_{mm}\bigr)}{\widehat\sigma_u^2},
\qquad
\widehat R^2_{\mathrm{bio}}=\frac{\widehat{\bm\theta}^\top\widehat S\widehat{\bm\theta}-\mathrm{tr}\bigl(\widehat S\widehat W\bigr)}{\widehat\sigma_u^2}
\]
and $\widehat R^2_{\mathrm{full}}=\widehat R^2_X+(1-\widehat R^2_X)\,\widehat R^2_{\mathrm{bio}}$. Here $\widehat S$ is the pooled second-moment matrix of the DML-BM estimator, so that every participant contributes, and $\widehat S_{mm}$ is its diagonal block for modality $m$. Further, $\widehat\sigma_u^2$ is the variance of $\widetilde y$ over all participants, $\widehat R^2_X=1-\sum_i\widetilde y_i^2/\sum_i(y_i-\bar y)^2$ uses the out-of-fold $\widehat g$ and needs no correction, and $\widehat W=D^{1/2}(\widehat V/n)D^{1/2}$, where $\widehat V$ is the covariance estimator of Theorem~2 of the main text and $D$ is diagonal with entry $c_{m(j)}=n_{m(j)}/(n_{m(j)}-d_{m(j)})$ for feature $j$. The factor $c_m$ is a degrees-of-freedom correction, because $\widehat V$ is built from fitted residuals, which understate the error variance by a factor of about $1-d_m/n_m$. 

\textbf{Inference.} By Theorem~2 of the main text, $\widehat{\bm\theta}$ is approximately $N(\bm\theta,W)$ with $W=V/n$. Under this approximation, $\mathrm{Var}(\widehat{\bm\theta}^\top A\widehat{\bm\theta})=4\,\bm\theta^\top AWA\bm\theta+2\,\mathrm{tr}\{(AW)^2\}$, and $4\,\widehat{\bm\theta}^\top A\widehat WA\widehat{\bm\theta}-2\,\mathrm{tr}\{(A\widehat W)^2\}$ is an unbiased estimate of it. When this estimate is not positive, we use $2\,\mathrm{tr}\{(A\widehat W)^2\}$, the variance at a zero share. Its square root divided by $\widehat\sigma_u^2$ is the standard error, which gives the $95\%$ confidence intervals of Figure~5(A). To test whether a share is zero we use the one-sided statistic $\widehat R^2/\mathrm{SE}$ and apply the Benjamini--Hochberg procedure separately to the $12$ biomarker shares of Figure~5(A) and to the $72$ outcome-by-modality cells of Figure~5(B).

\section{Model checking and sensitivity analysis}\label{sec:supp-checks}

\subsection{Residual diagnostics for linearity}\label{sec:supp-resid}

The fitted model is the regression of the outcome residual on the exposure residuals, $\widehat u_i=\widehat\zeta_i^\top\bm\theta+\xi_i$. {As in the standard diagnostics of linear regression, we examined its functional form with a plot of the residuals against the fitted values (Figure~\ref{fig:supp-resid-fitted}) and a RESET-type test.}

On the complete cases, for whom the fitted value $\widehat\zeta_i^\top\widehat{\bm\theta}$ is defined, we regressed the residual $\widehat\xi_i=\widehat u_i-\widehat\zeta_i^\top\widehat{\bm\theta}$ by least squares on an intercept and the fitted value with its square and cube. Following the RESET test of \citet{ramsey_tests_1969}, we tested whether the coefficients of the square and the cube are zero with a heteroskedasticity-robust Wald test.  The test rejects linearity for $2$ of the $12$ outcomes, trail making (alphanumeric) and symbol digit substitution, with $p<0.01$ only for trail making (alphanumeric), and not for the AD-proxy ($p=0.07$) or fluid intelligence ($p=0.14$). The squares and cubes explain less than $1\%$ of the residual variance for every outcome (Figure~\ref{fig:supp-resid-fitted}), so these departures from linearity are small. Overall, a linear specification is adequate for all $12$ outcomes.

\subsection{Sensitivity analysis for conditional homoskedasticity}\label{sec:supp-ipw}

As a sensitivity analysis for Assumption~2, we re-estimated the coefficients with an inverse-probability-weighted estimator. The weighted estimator is $\widehat{\bm\theta}_{\mathrm w}=\widehat S_{\mathrm w}^{-1}\widehat b_{\mathrm w}$, where the averages defining $\widehat b$ and $\widehat S$ after equation~(6) of the main text are replaced by inverse-probability-weighted averages,
\begin{align*}
\widehat b_{\mathrm w,j}&=\frac{\sum_{i:\,I_{i,m(j)}=1}\widehat\zeta_{ij}\,\widehat u_i/\widehat\pi_{m(j)}(X_i)}{\sum_{i:\,I_{i,m(j)}=1}1/\widehat\pi_{m(j)}(X_i)},\\
\widehat S_{\mathrm w,jk}&=\frac{\sum_{i:\,I_{i,m(j)}I_{i,m(k)}=1}\widehat\zeta_{ij}\widehat\zeta_{ik}/\widehat\pi_{m(j)m(k)}(X_i)}{\sum_{i:\,I_{i,m(j)}I_{i,m(k)}=1}1/\widehat\pi_{m(j)m(k)}(X_i)},
\end{align*}
with $\widehat\pi_{mm}=\widehat\pi_m$. Under Assumption~3, with observation probabilities that are bounded away from zero and correctly modeled, it is consistent without Assumption~2, because the weighted moments average over the covariate distribution of the whole sample rather than over that of the participants who observe the modalities involved. The probabilities $\pi_m(X)=\P(I_m=1\mid X)$ and $\pi_{mm'}(X)=\P(I_m=I_{m'}=1\mid X)$ were estimated by logistic regressions on covariates, cross-fitted on the folds of the nuisance regressions. To limit the influence of extreme weights, the weights were truncated at their $1$st and $99$th percentiles among the participants who supply each moment \citep{cole_constructing_2008}, which affects about $2\%$ of the weights. Approximate standard errors are those of Theorem~2 with the weights held fixed.

{
The coefficients of the two estimators correlate $0.954$--$0.990$ across the $12$ outcomes, and the standard errors of the weighted estimator are larger than those of DML-BM by a median of $1\%$ (proteomics) to $6\%$ (hippocampal subfields). Table~\ref{tab:supp-ipw} lists the $24$ discoveries. All remain nominally significant with the weighted estimator, and $23$ remain significant after BH adjustment. The one exception is FABP4 for reaction time, with $q=0.0502$, while TIMP4 ($q=0.025$) for trail making (alphanumeric) and CDCP1, CNTN5 and right pars orbitalis ($q$ between $0.040$ and $0.042$) for fluid intelligence become significant. Relaxing Assumption~2 thus leaves the discoveries largely unchanged {in significance}, which supports the reliability of the DML-BM discoveries.
}

\subsection{Conditioning prune of the exposure set}\label{sec:supp-prune}

The prune of Section~4.1 of the main text is needed for a stable inversion of $\widehat S$. Without it, several of the $423$ screened features are nearly linear combinations of others, and $\widehat S$ is ill-conditioned, with condition numbers of $7.9$--$11.6\times10^{5}$ across the $12$ outcomes and smallest eigenvalues between $2.0\times10^{-5}$ and $2.9\times10^{-5}$. After the prune, $\widehat S$ is positive definite for every outcome, with smallest eigenvalue between $0.016$ and $0.018$ and condition number between $1{,}291$ and $1{,}466$ (Table~\ref{tab:supp-cond}).

\section{Software and implementation details}\label{sec:supp-software}

Unless stated otherwise, computations used Python~3.11.11 with NumPy~2.2.2, SciPy~1.15.1, scikit-learn~1.6.1 \citep{pedregosa2011scikit}, pandas~2.2.3 and statsmodels~0.14.4, and matplotlib~3.10.0 and seaborn~0.13.2 for the figures, on Linux with OpenBLAS~0.3.28. Each nuisance regression is a lasso whose penalty is chosen by an inner five-fold cross-validation that minimizes the cross-validated squared error (scikit-learn \texttt{LassoCV}).

{\textbf{AD-proxy score.} The AD-proxy is the AD-by-proxy phenotype of \citet{jansen_genome-wide_2019}, built from the answers given at the baseline visit to the UK Biobank questions on the illnesses of the father and the mother (fields 20107 and 20110, answer ``Alzheimer's disease/dementia'') and on the parents' ages (fields 2946 and 1807 for the father and 1845 and 3526 for the mother, current age or age at death). Each parent reported to have had the illness contributes 1, and each parent without such a report contributes $\min\{0.32,(100-a)/100\}$, where $a$ is the parent's age, so that an unaffected parent contributes less the older the parent is and never more than $0.32$, the maximum population prevalence of Alzheimer's disease. The score is the sum of the two contributions and ranges from $0$ to $2$ in the analyzed sample. Participants with a diagnosis of Alzheimer's disease of their own (ICD-10 G30 or F00 in a hospital record or as a cause of death) receive the maximum score $2$ regardless of their parents, and participants who did not know or preferred not to answer the questions on either parent's illness or age, or did not answer them, are excluded.}

\textbf{Genetic data.} The genome-wide association studies of the AD-proxy, the cognitive traits, the screened plasma proteins and the volumetric, diffusion and functional imaging features were run with REGENIE~v3.2.9 \citep{mbatchou2021computationally} (step~1 on the genotyped array variants with block size $1{,}000$ and five-fold cross-validation; step~2 on the imputed variants), with age, sex, age$^2$, age$\times$sex, age$^2\times$sex, genotyping array and batch, assessment center and $40$ genetic principal components as covariates, together with total brain volume for the volumetric features and head motion for the functional-connectivity features, the protein levels being rank-inverse-normal transformed; those of the cardiac and hippocampal-subfield features come from the published genome-wide analyses cited in Section~4.2 of the main text. Lead variants were clumped with PLINK~2.00a6LM \citep{chang2015second} (\texttt{-{}-clump-p1 5e-8 -{}-clump-p2 1e-3 -{}-clump-r2 0.1 -{}-clump-kb 500}), with the imputed genotypes of the $458{,}493$ participants of European ancestry as the linkage-disequilibrium reference, and the $21{,}002$ lead variants enter the nuisance regressions as additive hard calls ($0$, $1$, $2$), a missing call being set to the most frequent value of its variant. Genetic correlations were estimated with LDSC~v1.0.1 \citep{bulik2015ld} on the European LD scores and the HapMap~3 variants.

\textbf{Educational attainment.} Educational attainment is the number of years of education implied by the highest qualification reported at the baseline visit (UK Biobank field 6138), coded as in \citet{okbay2016genome} and \citet{mostafavi2020variable}: $20$ for a college or university degree, $19$ for NVQ, HND, HNC or equivalent, $15$ for other professional qualifications, $13$ for A or AS levels, $10$ for O levels, GCSEs or CSEs, and $7$ for none of these. The $0.7\%$ of participants who did not answer are assigned the median, $19$ years, and flagged by an indicator that also enters the covariate set.

\textbf{Age at measurement.} The imaging features were measured at the imaging visit and the cognitive traits are taken at that visit, whereas the age in the covariate set is the age at the baseline visit. For the AD-proxy and for each cognitive trait, the covariate set therefore also contains the age at the imaging visit and its square.

\textbf{Marginal and joint AD-proxy associations.} The DML-BM fits without the other features in Section~4.3 of the main text use the cross-fitted residuals of the joint analysis. The least-squares check uses the $35{,}723$ participants with plasma APOE measured, the AD-proxy standardized as in the fits, plasma APOE standardized, and age, sex, age$^2$, age$\times$sex and $10$ genetic principal components as covariates. Adding the $\varepsilon4$ and $\varepsilon2$ allele counts (rs429358 and rs7412) changes the plasma APOE coefficient from $-0.079$ to $-0.012$, and adding plasma APOE changes the $\varepsilon4$ coefficient from $0.322$ to $0.314$. If the alleles, which explain $R^2=0.172$ of the variance of plasma APOE, acted only through its concentration, measured with reliability $\rho$, these coefficients would keep the fractions $(\rho-R^2)/\{\rho(1-R^2)\}$ and $(1-\rho)/(1-R^2)$, $0.79$ and $0.60$ at $\rho=0.5$, and the observed fractions, $0.155$ and $0.975$, imply $\rho\approx0.2$, near $R^2$.

\textbf{Simulations.} DML-Impute-MICE uses scikit-learn \texttt{IterativeImputer} with Bayesian ridge regression, posterior sampling and five iterations for each of the five imputations, and DML-Impute-MissForest uses \texttt{IterativeImputer} with random-forest regression (ten trees of depth six, five iterations).

\textbf{Random seeds.} The cross-fitting folds of Algorithm~1 of the main text are formed by scikit-learn \texttt{KFold} with $K=5$, shuffling and seed $42$, the only random step of the algorithm. In the simulations of Section~S2, each replicate uses a fixed seed determined by its experiment, design point and replicate number, and the imputations of DML-Impute-MICE and DML-Impute-MissForest use seeds derived from it, so that all estimators see the same data. 

\clearpage
\section{Supplementary Tables and Figures}\label{supp}

\begin{table}[!ht]
	\centering
	\spacingset{1}
	\begin{tabular}{lccr}
		\hline
		\textbf{Cognitive trait} & \textbf{UKB field} & \textbf{Transformation} & $\bm{N}$ \\
		\hline
		Pairs matching errors            & 399   & $\log(1+x)$ & $54{,}319$ \\
		Pairs matching time              & 400   & $\log x$ & $54{,}319$ \\
		Numeric memory                  & 4282  & none & $34{,}753$ \\
		Trail making, numeric path & 6348  & $\log x$ & $44{,}157$ \\
		Trail making, alphanumeric path & 6350 & $\log x$ & $43{,}089$ \\
		Fluid intelligence score         & 20016 & none & $54{,}247$ \\
		Reaction time                    & 20023 & $\log x$ & $54{,}766$ \\
		Paired associate learning        & 20197 & none & $44{,}588$ \\
		Tower rearranging                & 21004 & none & $33{,}877$ \\
		Matrix pattern completion        & 6373  & none & $44{,}185$ \\
		Symbol digit substitution        & 23324 & none & $44{,}189$ \\
		\hline
	\end{tabular}
	\caption{{Cognitive traits analyzed in Section~4 of the main text with their UK Biobank field IDs. {Pairs matching errors (field 399) and pairs matching time (field 400) are recorded for up to three rounds. We use the second round, with six pairs of cards, as \citet{lyall2016cognitive} do. Each trait is then taken at the first imaging visit of a participant, and the third column gives the transformation applied to this value, which reduces the right skew of the completion times and error counts.} The final column gives the number of participants in each trait's analysis sample. The traits are listed in the order used in every figure.}}
	\label{tab:cognitive-traits}
\end{table}

\begin{table}[p]
	\centering
	\spacingset{1}\small
	\begin{tabular}{lrrrl}
		\hline
		\textbf{Feature Name}  & \textbf{Coef} & \textbf{$\bm{t}$-value} & \textbf{$\bm{p}$-value} & \textbf{Modality}  \\
		\hline
		APOE & -0.0223 & -13.909 & 6.98e-44 & Proteomics \\
		GFAP & 0.0205 & 11.804 & 4.18e-32 & Proteomics \\
		MENT & 0.0156 & 9.274 & 1.87e-20 & Proteomics \\
		SNAP25 & 0.0143 & 8.890 & 6.36e-19 & Proteomics \\
		NEFL & 0.0135 & 7.384 & 1.56e-13 & Proteomics \\
		FXST.MO & -0.0085 & -5.877 & 4.19e-09 & DTI \\
		BRK1 & 0.0093 & 5.725 & 1.04e-08 & Proteomics \\
		PVR & 0.0091 & 5.679 & 1.36e-08 & Proteomics \\
		PLA2G7 & 0.0093 & 5.631 & 1.80e-08 & Proteomics \\
		FX.FA & -0.0083 & -5.409 & 6.37e-08 & DTI \\
		right.accumbens.area & -0.0072 & -5.140 & 2.76e-07 & Volume \\
		BCC.MO & -0.0069 & -5.035 & 4.78e-07 & DTI \\
		FX.RD & 0.0072 & 4.977 & 6.47e-07 & DTI \\
		left.inferior.lateral.ventricle & 0.0069 & 4.815 & 1.48e-06 & Volume \\
		FXST.L1 & -0.0065 & -4.770 & 1.84e-06 & DTI \\
		FX.MD & 0.0069 & 4.723 & 2.33e-06 & DTI \\
		HippSubfields\_45 & -0.0089 & -4.688 & 2.77e-06 & Hippocampus \\
		HippSubfields\_73 & -0.0088 & -4.559 & 5.16e-06 & Hippocampus \\
		HippSubfields\_87 & -0.0089 & -4.558 & 5.20e-06 & Hippocampus \\
		HippSubfields\_71 & -0.0091 & -4.518 & 6.27e-06 & Hippocampus \\
		\hline
	\end{tabular}
	\caption{Top 20 marginal associations with the AD-proxy, from the screen of Section~4.1 of the main text, ordered by $|t|$. Coef: change in the AD-proxy score per standard deviation of the feature, from the regression of the AD-proxy on the standardized feature and the screening covariates; $t$-value and $p$-value: the $t$-statistic of that coefficient and its two-sided $p$-value. FX, fornix. FXST, fornix (cres) and stria terminalis. BCC, body of the corpus callosum. FA, MD, RD and L1, fractional anisotropy, mean, radial and axial diffusivity. MO, mode of anisotropy. HippSubfields\_$k$, the $k$th of the $88$ hippocampal shape measures of Section~2.1 of the main text.}
	\label{tab:top20_associations}
\end{table}

\begin{figure}[!ht]
	\centering
	\includegraphics[width=0.72\linewidth]{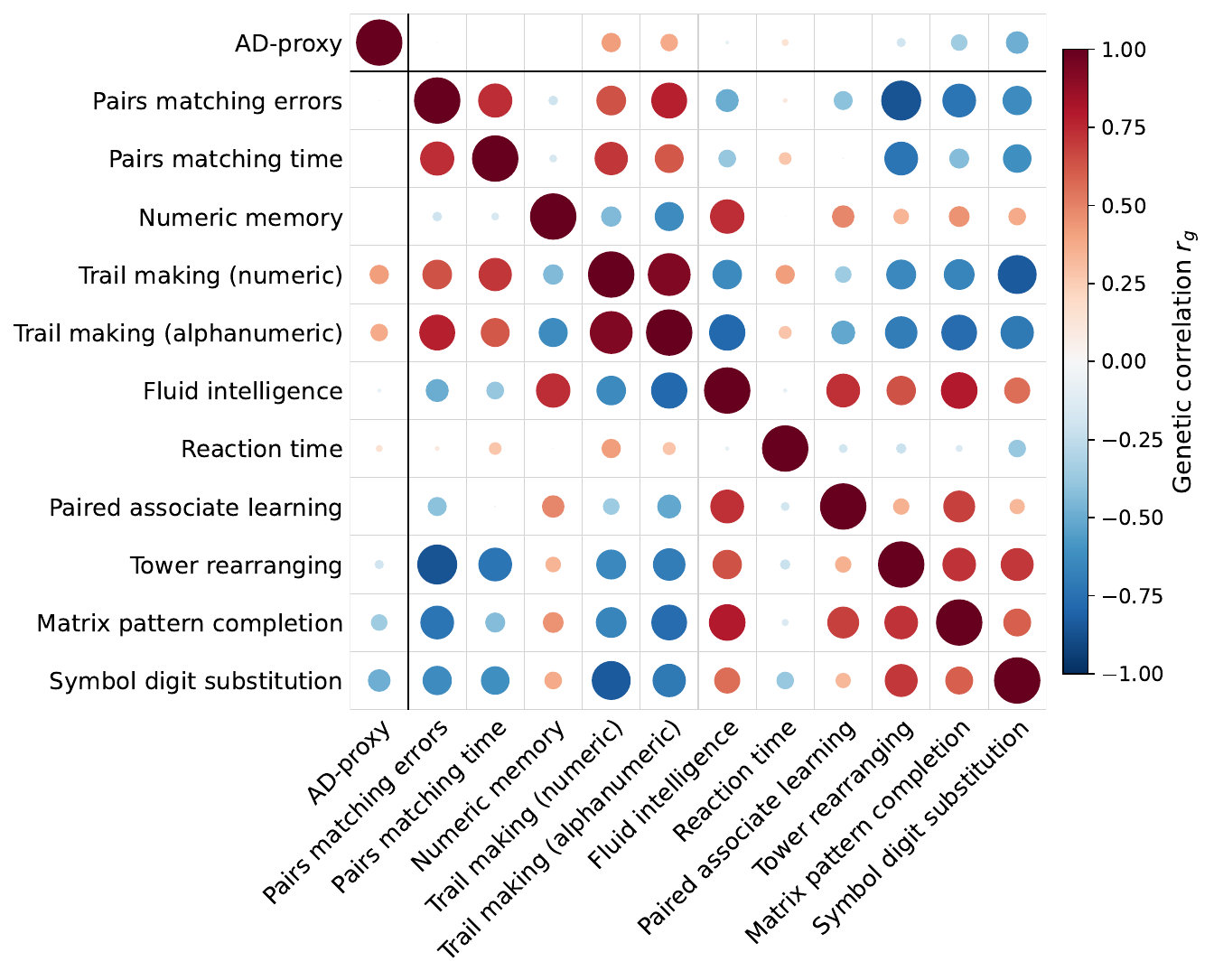}
	\caption{Pairwise genetic correlations among the AD-proxy and the 11 cognitive traits, estimated with LDSC \citep{bulik2015ld} from the GWAS summary statistics of Section~4 of the main text; the radius of each dot is proportional to $\lvert r_g\rvert$ and its color to the value. {The genetic correlation between the two trail-making times is estimated at $0.92$ (SE $0.05$).}}
	\label{fig:supp-gencorr}
\end{figure}

\begin{figure}[p]
	\centering
	\includegraphics[width=0.96\linewidth,height=0.9\textheight,keepaspectratio]{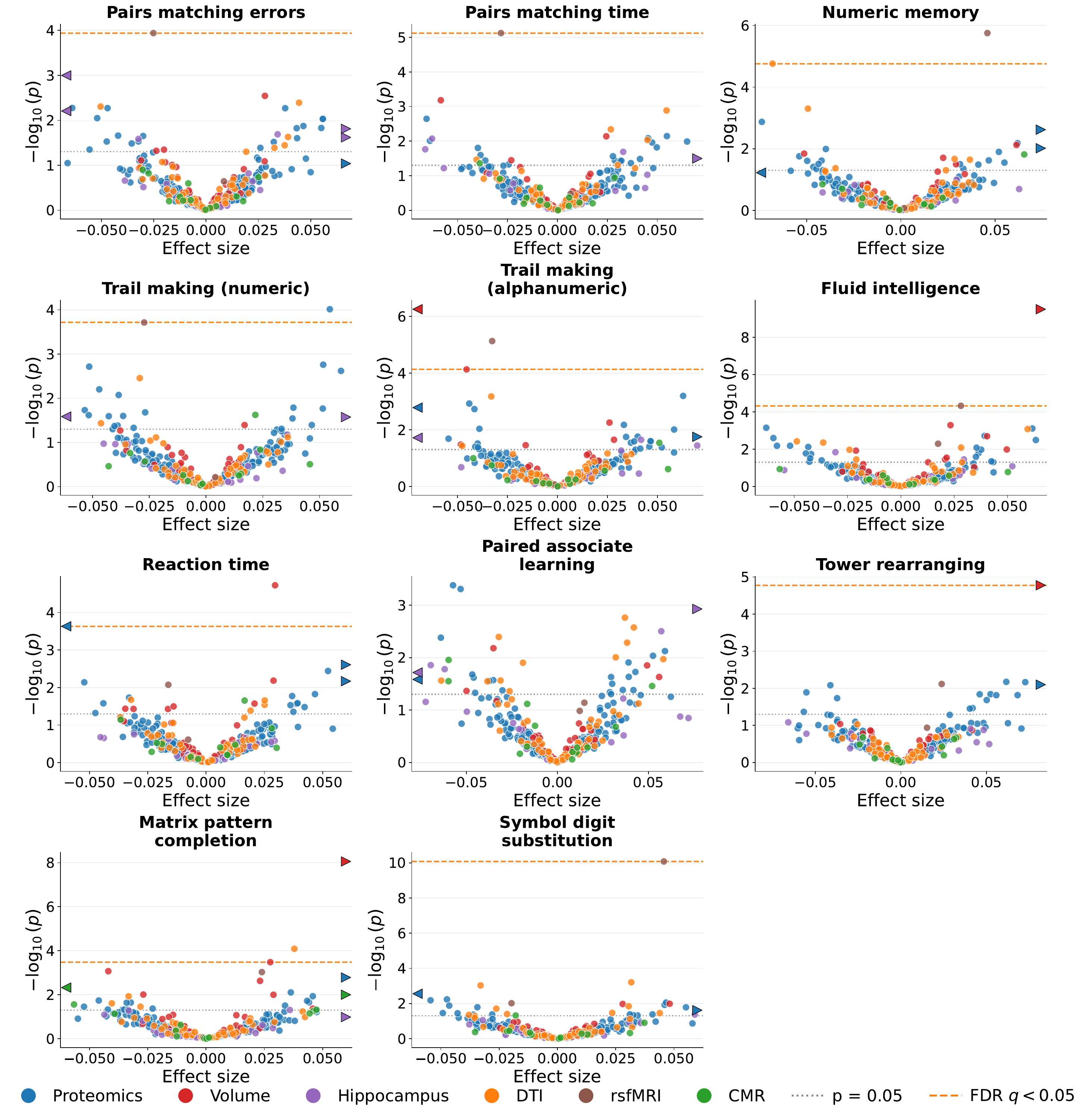}
	\caption{Volcano plots of the DML-BM results across the 11 cognitive phenotypes, with points colored by modality and dotted and dashed lines marking the nominal $p=0.05$ threshold and the per-outcome Benjamini--Hochberg FDR ($q<0.05$) cutoff, respectively. Features with estimates beyond the plotted range are drawn as triangles at the edge of the panel, at their own $-\log_{10}(p)$.}
	\label{fig:supp-cognitive-grid}
\end{figure}

\begin{table}[p]
\centering
\caption{{The $24$ discoveries of Section~4 re-estimated with the inverse-probability-weighted estimator. The outcomes and the features are standardized, and standard errors are given in parentheses. The $q$-values are the per-outcome Benjamini--Hochberg adjusted $q$-values of each estimator, as in Table~2 of the main text. $^{1}$Total gray-matter volume. $^{2}$EC, external capsule. MO, mode of anisotropy. SCR, superior corona radiata.}}
\label{tab:supp-ipw}
\spacingset{1}\scriptsize
\setlength{\tabcolsep}{3pt}
\resizebox{\textwidth}{!}{%
\begin{tabular}{@{}lllrrrr@{}}
\hline
Outcome & Feature & Modality & DML-BM & Weighted & $q$ DML-BM & $q$ weighted \\
\hline
AD-proxy & GFAP & Proteomics & $0.073$ (0.008) & $0.063$ (0.008) & $<0.001$ & $<0.001$ \\
 & NEFL & Proteomics & $0.038$ (0.007) & $0.034$ (0.007) & $<0.001$ & $<0.001$ \\
 & SYT1 & Proteomics & $0.031$ (0.007) & $0.027$ (0.006) & $<0.001$ & $0.002$ \\
 & SOWAHA & Proteomics & $0.023$ (0.006) & $0.021$ (0.006) & $0.021$ & $0.033$ \\
 & VGF & Proteomics & $-0.032$ (0.009) & $-0.030$ (0.008) & $0.026$ & $0.033$ \\
 & XPNPEP2 & Proteomics & $0.020$ (0.006) & $0.020$ (0.006) & $0.041$ & $0.037$ \\
\hline
Pairs matching errors & Visual 2--Visual 2 & rsfMRI & $-0.025$ (0.007) & $-0.026$ (0.007) & $0.046$ & $0.042$ \\
\hline
Pairs matching time & Visual 2--Visual 2 & rsfMRI & $-0.028$ (0.006) & $-0.029$ (0.006) & $0.003$ & $0.003$ \\
\hline
Numeric memory & Auditory--Auditory & rsfMRI & $0.046$ (0.010) & $0.048$ (0.010) & $<0.001$ & $<0.001$ \\
 & SCR (MO)$^{2}$ & DTI & $-0.068$ (0.016) & $-0.067$ (0.017) & $0.003$ & $0.010$ \\
\hline
Trail making (numeric) & DNAJA1 & Proteomics & $0.055$ (0.014) & $0.055$ (0.014) & $0.039$ & $0.029$ \\
 & Visual 2--Visual 2 & rsfMRI & $-0.027$ (0.007) & $-0.028$ (0.007) & $0.039$ & $0.029$ \\
\hline
Trail making (alphanumeric) & GVol$^{1}$ & Volume & $-0.099$ (0.020) & $-0.098$ (0.020) & $<0.001$ & $<0.001$ \\
 & Visual 2--Visual 2 & rsfMRI & $-0.033$ (0.007) & $-0.035$ (0.007) & $0.001$ & $<0.001$ \\
 & Left precuneus & Volume & $-0.045$ (0.011) & $-0.043$ (0.012) & $0.010$ & $0.025$ \\
\hline
Fluid intelligence & GVol$^{1}$ & Volume & $0.107$ (0.017) & $0.107$ (0.017) & $<0.001$ & $<0.001$ \\
 & Auditory--Auditory & rsfMRI & $0.028$ (0.007) & $0.029$ (0.007) & $0.009$ & $0.006$ \\
\hline
Reaction time & Right rostral anterior cingulate & Volume & $0.030$ (0.007) & $0.031$ (0.007) & $0.008$ & $0.005$ \\
 & FABP4 & Proteomics & $-0.087$ (0.024) & $-0.087$ (0.024) & $0.047$ & $0.0502$ \\
\hline
Tower rearranging & GVol$^{1}$ & Volume & $0.097$ (0.023) & $0.097$ (0.023) & $0.007$ & $0.008$ \\
\hline
Matrix pattern completion & GVol$^{1}$ & Volume & $0.111$ (0.019) & $0.111$ (0.020) & $<0.001$ & $<0.001$ \\
 & EC (MO)$^{2}$ & DTI & $0.038$ (0.010) & $0.040$ (0.010) & $0.017$ & $0.015$ \\
 & Right pars orbitalis & Volume & $0.028$ (0.008) & $0.029$ (0.008) & $0.045$ & $0.035$ \\
\hline
Symbol digit substitution & Visual 2--Visual 2 & rsfMRI & $0.046$ (0.007) & $0.046$ (0.007) & $<0.001$ & $<0.001$ \\
\hline
\end{tabular}}
\end{table}

\begin{figure}[p]
	\centering
	\includegraphics[width=0.96\linewidth,height=0.9\textheight,keepaspectratio]{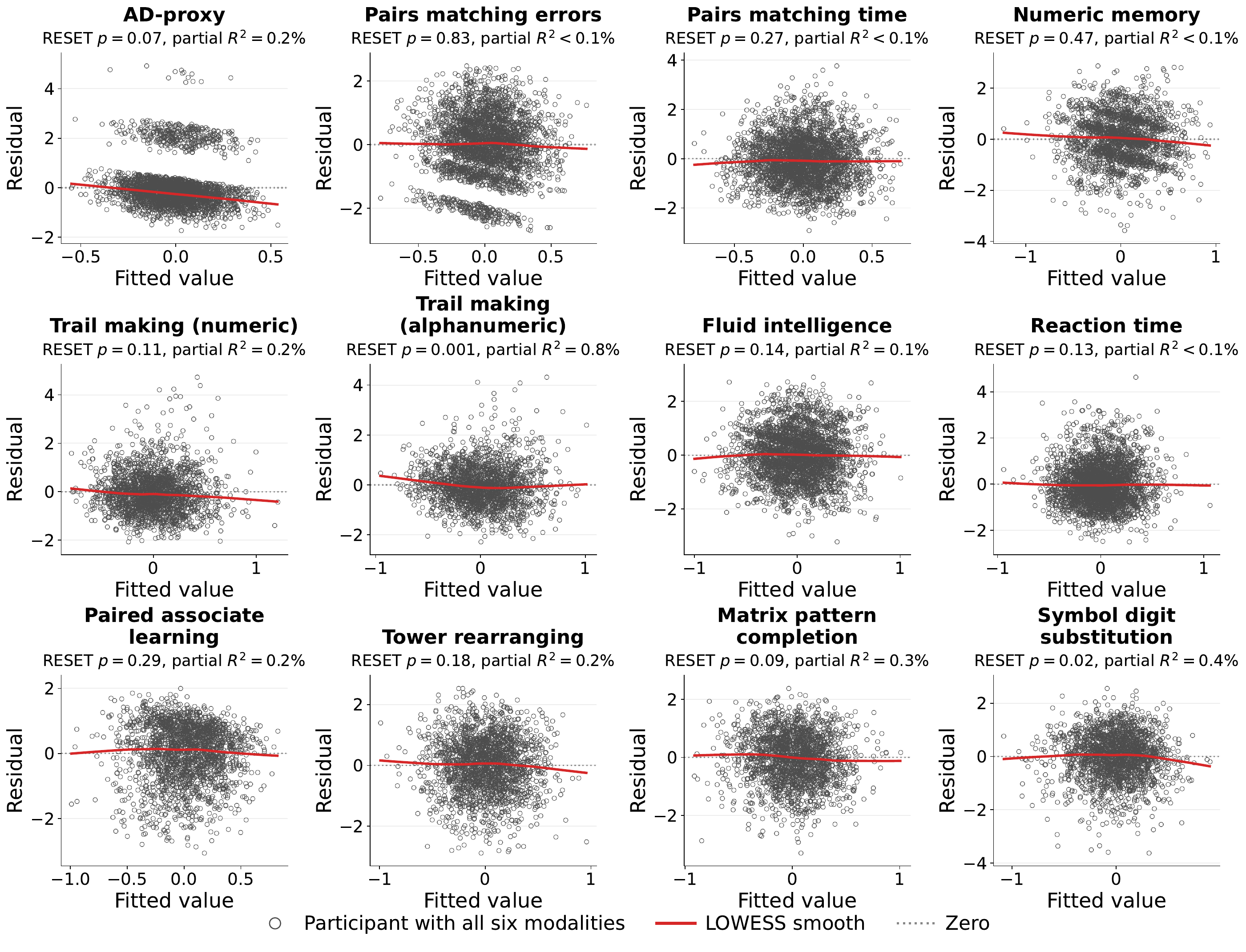}
	\caption{{Residuals against fitted values for the AD-proxy and the 11 cognitive traits (Section~\ref{sec:supp-resid}), on the participants with all six modalities. The fitted value is $\widehat\zeta_i^\top\widehat{\bm\theta}$ and the residual is $\widehat u_i-\widehat\zeta_i^\top\widehat{\bm\theta}$. The red curve is a LOWESS smooth (statsmodels \texttt{lowess} with span $2/3$ and three robustifying iterations, the defaults of \texttt{plot.lm} in R). Each panel gives the $p$-value of the RESET-type test and the partial $R^2$ of the squares and cubes of the fitted value, the share of the residual variance they explain.}}
	\label{fig:supp-resid-fitted}
\end{figure}

\begin{table}[p]
\centering
\spacingset{1}\small
\caption{{Conditioning of $\widehat S$ after the prune ($d=402$) for each outcome (Section~\ref{sec:supp-prune}). $n$: sample size; $\min n_{mm'}$: smallest number of participants observed on a pair of modalities; $\lambda_{\min}(\widehat S)$ and $\mathrm{cond}(\widehat S)$: smallest eigenvalue and condition number of $\widehat S$.}}
\label{tab:supp-cond}
\begin{tabular}{@{}lrrcc@{}}
\hline
Outcome & $n$ & $\min n_{mm'}$ & $\lambda_{\min}(\widehat S)$ & $\mathrm{cond}(\widehat S)$ \\
\hline
AD-proxy & $91{,}683$ & $3{,}837$ & $0.0178$ & $1{,}466$ \\
Pairs matching errors & $54{,}319$ & $3{,}955$ & $0.0175$ & $1{,}305$ \\
Pairs matching time & $54{,}319$ & $3{,}955$ & $0.0175$ & $1{,}305$ \\
Numeric memory & $34{,}753$ & $2{,}784$ & $0.0165$ & $1{,}383$ \\
Trail making (numeric) & $44{,}157$ & $2{,}702$ & $0.0164$ & $1{,}394$ \\
Trail making (alphanumeric) & $43{,}089$ & $2{,}642$ & $0.0165$ & $1{,}388$ \\
Fluid intelligence & $54{,}247$ & $3{,}954$ & $0.0176$ & $1{,}291$ \\
Reaction time & $54{,}766$ & $4{,}011$ & $0.0176$ & $1{,}295$ \\
Paired associate learning & $44{,}588$ & $2{,}723$ & $0.0163$ & $1{,}398$ \\
Tower rearranging & $33{,}877$ & $2{,}689$ & $0.0166$ & $1{,}365$ \\
Matrix pattern completion & $44{,}185$ & $2{,}705$ & $0.0163$ & $1{,}400$ \\
Symbol digit substitution & $44{,}189$ & $2{,}702$ & $0.0167$ & $1{,}370$ \\
\hline
\end{tabular}
\end{table}

\end{document}